\documentclass[10pt,a4paper]{amsart}

\pdfoutput=1

\usepackage[a4paper,left=0.8in,right=0.8in,top=0.9in,bottom=0.9in]{geometry}
\usepackage[T1]{fontenc}
\usepackage{amsmath,amssymb}
\usepackage{graphicx}
\usepackage{booktabs,longtable,array}
\usepackage[table]{xcolor}
\usepackage{placeins}
\usepackage{enumitem}
\usepackage{url}
\usepackage{cite}
\usepackage[colorlinks,linkcolor=black,citecolor=black,urlcolor=black,filecolor=black]{hyperref}
\graphicspath{{figures/}}

\newif\ifshowfigs
\showfigstrue

\makeatletter
\def\LT@makecaption#1#2#3{\LT@mcol\LT@cols c{\hbox to\z@{\hss\parbox[t]\LTcapwidth{\textsc{#2}. #3\par\vskip 4pt}\hss}}}
\makeatother

\newlength\savedwidth
\newcommand\thickhline{\noalign{\global\savedwidth\arrayrulewidth\global\arrayrulewidth 2pt}%
\hline
\noalign{\global\arrayrulewidth\savedwidth}}

\newcounter{question}
\newenvironment{question}[1]{\refstepcounter{question}%
  \begin{list}{}{\setlength{\leftmargin}{1.6em}\setlength{\rightmargin}{1.6em}%
    \setlength{\topsep}{7pt}\setlength{\partopsep}{0pt}\setlength{\parsep}{0pt}}%
  \item[]\textbf{Question~\thequestion\ (#1).}\ \itshape\ignorespaces}%
  {\end{list}}

\begin{document}

\title[Activity space segregation of immigrant and native neighborhoods]{Beyond the immigrant enclave: Activity space segregation between immigrant and native neighborhoods in King County, Washington}
\thanks{CONTACT A. Dobra. Email: adobra@uw.edu}

\author[Marquez, Curran and Dobra]{Neal Marquez\textsuperscript{a},
        Sara Curran\textsuperscript{b,c,d} and Adrian Dobra\textsuperscript{e}}
\address{\textsuperscript{a}State Demography Office, Colorado Department of Local Affairs, Denver, CO, USA}
\address{\textsuperscript{b}Henry M. Jackson School of International Studies, University of Washington, Seattle, WA, USA}
\address{\textsuperscript{c}Department of Sociology, University of Washington, Seattle, WA, USA}
\address{\textsuperscript{d}Center for Studies in Demography and Ecology, University of Washington, Seattle, WA, USA}
\address{\textsuperscript{e}Department of Statistics, University of Washington, Seattle, WA, USA}

\begin{abstract}
Research on the segregation of immigrants in the US focuses on where people live, but people spend much of the day elsewhere. We examine whether daily mobility connects immigrant enclaves with native neighborhoods in King County, Washington. From the smartphone locations of about 75,000 residents, November 2018 to January 2019, we measure the connection from one census tract to another by the share of their time that its residents spend there. We compare enclave and native tracts, the top and bottom quartiles by foreign-born share, with network regressions, gravity models, and exposure measures. With distance and commuting held fixed, connections between enclave and native tracts are weaker than within each type, and the difference is statistically significant at the 5\% level with 95\% intervals that allow for spatial dependence. In point estimates, holding the tracts' racial and ethnic dissimilarity fixed removes a third to all of this difference. These data cannot separate nativity from race: neither the part related to the dissimilarity nor the remainder is statistically significant at the 5\% level. Foreign-born residents live in tracts where 28.7\% of residents are foreign-born, and native-born residents in tracts where 21.4\% are. In the places that their tracts' residents visit away from home, these shares are 26.1\% and 24.2\%, a gap a quarter as large. In point estimates, this gap is a fifth to a third larger than a gravity benchmark based on distance, population, and jobs predicts, and the excess is statistically significant at the 5\% level in the main analysis. The gap is smaller during weekday working hours than in evenings and on weekends. These results describe the residents of tracts, most of whom are native-born, not immigrants and natives as individuals. These data cannot tell whether residents of enclave or of native tracts produce the weaker connections.

\end{abstract}

\maketitle

\tableofcontents

\section{Introduction}\label{sec:introduction}

The segregation of immigrants from the native-born is a central concern of research on immigrant assimilation and incorporation in the United States~\cite{drouhot_assimilation_2024}. On arrival, immigrants tend to settle among other immigrants, in \textit{ethnic enclaves}~\cite{logan_immigrant_2002}. Spatial assimilation theory holds that this segregation lessens with time in the US and with gains in social and economic capital~\cite{allen_spatial_1996}. Immigrants have dispersed into a growing number of US metropolitan areas~\cite{singer_rise_2004,lichter_immigrant_2009}. Their residential segregation from the native-born has nevertheless persisted, and it increased in the late 20th century~\cite{cutler_is_2008}.

This research describes where immigrants live, and residence is only one dimension of the separation of populations~\cite{massey_dimensions_1988}. School, work, and social and community gatherings bring people into contact with the groups found there~\cite{cagney_urban_2020}, and with these groups people can form ties that residence alone would not allow. The places where people spend their time in their daily routines are their \textit{activity space}~\cite{hagerstrand_what_1970,schonfelder_activity_2003}. We call the separation of the places where residents of different types of neighborhoods spend their time \textit{activity space segregation}. Studies of segregation in schools and workplaces~\cite{hanselman_school_2017,schachner_racial_2021,hellerstein_workplace_2008,stromgren_factors_2014} examine one setting at a time. Segregation across the whole activity space was long difficult to measure, because the places that people visit were hard to observe, and its study is a recent undertaking~\cite{kwan_beyond_2013}.

Mobile devices that record global positioning system (GPS) locations, and the widely adopted services that rely on them, now allow researchers to observe individual mobility in fine detail and on a large scale~\cite{wang_urban_2018}. People are regularly active outside their residential neighborhood~\cite{jones_redefining_2014}, and their activities connect neighborhoods with one another~\cite{phillips_social_2021}. US research on activity space segregation has mostly examined race, often Black--White segregation, and recently Black--White--Hispanic segregation~\cite{candipan_residence_2021,wang_urban_2018,sampson_beyond_2020,jones_redefining_2014,krivo_social_2013,cai_social_2026}. Studies in Estonia have compared the activity spaces of ethnic and linguistic groups~\cite{silm_ethnic_2014,jarv_ethnic_2015,toomet_where_2015}. In the US, the activity spaces of immigrants and of the residents of immigrant enclaves remain little explored, and it is unclear whether theories and evidence about racial segregation carry over to immigrants and natives. Researchers have called for a deeper investigation of how mobility beyond the place of residence isolates populations~\cite{sampson_neighbourhood_2019}.

The aim of this paper is to determine whether daily mobility connects immigrant enclaves with native neighborhoods. Time away from home may reduce the separation that residential segregation produces. We study King County, Washington. It is the 12th most populous county in the US and includes 39 cities~\cite{king_county_demographics_2026,king_county_statistical_2018}. Census tracts stand for neighborhoods: we write tract for what is measured and neighborhood for concepts.

\subsection{Background}\label{sec:background}

\subsubsection{Measuring activity space}\label{sec:measuring-activity-space}

Early studies measured activity spaces with travel diaries, in which respondents record the places they visit~\cite{bricka_comparative_2006}, and with surveys of the places of routine activities. They found that racial segregation persists in activity space in Miami~\cite{wong_measuring_2011} and in Los Angeles~\cite{krivo_social_2013}, and that those who are isolated by race and income where they live tend to be isolated in their activity space~\cite{jones_redefining_2014}. Diaries, however, are costly to collect at scale, and respondents may omit places they cannot recall.

Smartphones record their owners' mobility as digital trace data~\cite{hughes_inferring_2016}, which are cheaper to collect at scale. These data cover only people who carry such devices and share their location, which raises concerns about their representativeness~\cite{zagheni_demographic_2015,coston_leveraging_2021,li_understanding_2024}. Their scale nevertheless allows comparisons between neighborhoods and between metropolitan areas. In large US metropolitan areas, Twitter data show that residents of predominantly Black and Hispanic neighborhoods visit predominantly White ones less than residents of White neighborhoods do~\cite{wang_urban_2018}. The difference persists after adjustment for neighborhood wealth.

\subsubsection{Neighborhood connections and exposure}\label{sec:neighborhood-connections-and-exposure}

Two lines of work measure activity space segregation, and we draw on both. The first treats a city as a network of neighborhoods~\cite{neal_connected_2012,browning_socioeconomic_2017} and measures how strongly the residents of one neighborhood are connected to others through their activity spaces. Phillips et al.~\cite{phillips_social_2021} define measures of the evenness and concentration of activity spaces in such networks, and Candipan et al.~\cite{candipan_residence_2021} extend them to a city-level measure of racial segregation. This measure correlates with residential segregation across metropolitan areas but captures a distinct dimension of racial and ethnic separation.

The other line, on experienced segregation, measures the composition of the people whom individuals are likely to encounter in the places they visit. Experienced racial isolation in US cities is substantially lower than residential isolation, although the two are highly correlated across cities~\cite{athey_estimating_2021}. Experienced income segregation varies greatly among residents of nearby areas~\cite{moro_mobility_2021} and is higher in larger cities~\cite{nilforoshan_human_2023}. Zhang and Cheng~\cite{zhang_mobility-based_2025} replace the distance weights of spatial exposure measures~\cite{reardon_measures_2004} with observed mobility and find strong own-group isolation by race, ethnicity, and income. Experienced segregation changes over the day~\cite{le_roux_social_2017,kwan_beyond_2013}.

\subsubsection{Immigrant enclaves and accounts of segregation}\label{sec:immigrant-enclaves-and-accounts-of-segregation}

Much research on the residential segregation of immigrants focuses on the immigrant enclave~\cite{cutler_is_2008}, a neighborhood in which immigrants, often from the same country, are over-represented. In enclaves, a shared language and culture ease the transition of new arrivals, and social capital may be turned into material resources unavailable elsewhere~\cite{portes_whats_1987,logan_immigrant_2002}. Enclaves sustain the networks that allow continued migration~\cite{massey_theories_1993} and tie their residents to their countries of origin~\cite{waldinger_immigrant_2013}. We use a coarser definition. \textit{Enclave tracts} are the quarter of the county's tracts with the highest foreign-born shares, whatever their residents' countries of birth, and \textit{native tracts} are the quarter with the lowest. This definition does not observe a shared language or culture, or whether residents are recent arrivals.

Enclaves concentrate immigrants spatially, in residence and possibly in activity space. Jones and Pebley~\cite{jones_redefining_2014} hypothesize, without testing it, that immigrants in enclaves are less likely to leave their neighborhoods because of limited ability or opportunity outside them. In place stratification models, places form a hierarchy maintained in part by the exclusion of some groups~\cite{pais_metropolitan_2012}, so that segregation results from the behavior of natives as well as of immigrants~\cite{logan_locational_1993}. Cross-sectional studies of residential segregation capture this process poorly.

Few quantitative studies have examined activity space segregation between immigrants and natives. Workplace segregation is often lower than residential segregation~\cite{ellis_work_2004} but well documented in the US~\cite{hellerstein_workplace_2008}. Immigrants are more likely to have immigrant than native-born co-workers~\cite{andersson_workplace_2014}, partly because immigrants and natives work largely in different sectors of a dual labor market~\cite{wilson_immigrant_1980,hudson_new_2007}. Because residence and commuting are easier to observe than activity spaces, it matters whether activity space segregation adds anything beyond them.

\subsection{The present study}\label{sec:the-present-study}

We analyze mobile phone location data from the residents of King County. About 23\% of its residents, far more than in the US as a whole, were born abroad, in many countries~\cite{balk_new_2019}. From the locations recorded by each resident's mobile device, we estimate how much time the resident spends in each census tract~\cite{dong_statistical_2021,wu_estimation_2025}. By the \textit{connection} from one tract to another, we mean how much time the residents of the first spend in the second. We measure it by the relational strength, the average share of their time that the residents of the first tract spend in the second (see Section~\ref{sec:relational-strengths}).

The network of tracts that these connections form is that of Phillips et al.~\cite{phillips_social_2021}, with shares of time in place of shares of visits. Where they compare cities by indices of evenness and concentration, we examine the characteristics of tracts, and of pairs of tracts, that are associated with stronger connections within one county.

We apply both lines of work described above to the same relational strengths. Bayesian network regressions and gravity models compare connections within and between enclave tracts, native tracts, and the remaining \textit{mixed tracts}. In US metropolitan areas, the foreign-born share of a neighborhood is closely tied to its racial and ethnic composition, which is associated with mobility in its own right~\cite{candipan_residence_2021,athey_estimating_2021}. For this reason, we repeat these comparisons with the racial and ethnic dissimilarity of each pair of tracts held fixed. Following Zhang and Cheng~\cite{zhang_mobility-based_2025}, we combine the relational strengths with the foreign-born shares of tracts into exposure measures. These measures give the foreign-born share of the tracts where residents spend their time, averaged over foreign-born residents and over native-born residents.

Foreign-born residents live in tracts with higher foreign-born shares than native-born residents do, and we call this difference the residential gap. Residents spend more time near home, and nearby tracts have similar foreign-born shares, so part of the gap that remains away from home is expected from geography alone. We compare the gap away from home with benchmarks in which time declines with distance and grows with the population and jobs of destinations. To determine whether daily mobility connects immigrant enclaves with native neighborhoods, we ask three questions:

\begin{question}{Connections}\label{q:1}
Are connections between enclave and native tracts weaker than connections within each type, once distance and commuting are held fixed and once we allow for how much time each type of tract sends and receives overall?
\end{question}

\begin{question}{Race and ethnicity}\label{q:2}
How much of this difference remains once we hold fixed how much the tracts differ in racial and ethnic composition, their racial and ethnic dissimilarity?
\end{question}

\begin{question}{Exposure}\label{q:3}
How much of the residential gap between foreign-born and native-born residents remains in the places where the residents of their tracts spend their time away from home, and is it larger than benchmarks fitted to distance, population, and jobs predict?
\end{question}

The three questions concern how much weaker the connections between enclave and native tracts are, not which group's time use weakens them. Two accounts, \textit{enclave concentration} and \textit{native avoidance}, attribute the weaker connections to different groups. Under enclave concentration, residents of enclaves spend less time in native neighborhoods than geography predicts, as limited opportunities or restricted access would produce in place stratification models~\cite{logan_locational_1993,pais_metropolitan_2012}. Under native avoidance, residents of native neighborhoods spend less time in enclaves than geography predicts, as studies of native out-migration from immigrant neighborhoods suggest for residence~\cite{crowder_neighborhood_2011}. Both labels describe patterns of time use, not motives. The two accounts predict the same weaker connections, so after answering the three questions we examine whether our data can tell them apart. Limited mobility, as Jones and Pebley~\cite{jones_redefining_2014} propose it, predicts instead that residents of enclaves spend less of their time outside their home neighborhood.

More briefly, we report three additional analyses that go beyond the three questions. They describe how widely residents range, including the activity spaces of individual residents~\cite{wu_estimation_2025,williams_measures_2015}, the isolation of people born in the same country, and enclave tracts with higher incomes, where spatial assimilation theory would lead us to expect more contact with native neighborhoods. We describe how segregation varies with the time of day and week~\cite{le_roux_social_2017} as part of Question~\ref{q:3}.

The main contribution of this paper is to apply network models and exposure measures to the same relational strengths, so that the association that the models estimate can be read on the scale of residential segregation.

\section{Materials and methods}\label{sec:materials-and-methods}

\subsection{Ethics statement}\label{sec:ethics-statement}

This study is a secondary analysis of de-identified mobile device locations and of public data. SafeGraph Inc. provided the location data under a SafeGraph Data Access Agreement with the University of Washington, whose terms we followed. These data contain no direct identifiers, and although location traces can be re-identified~\cite{de_montjoye_unique_2013}, we made no attempt to identify anyone. The device-level data were stored separately, analyzed only by the authors, and reported only as aggregates over census tracts or thousands of devices. Each tract pools at least 34 devices, at least 20 for a period of the day and week, or at least 10 in the sensitivity analyses of estimated homes. A second source of mobility data, Advan's Neighborhood Patterns Plus (see Section~\ref{sec:data}), is licensed and contains only device counts for census block groups. The University of Washington Human Subjects Division determined that the study does not involve human subjects as defined by federal and state regulations (study ID STUDY00027253). Review by its Institutional Review Board and informed consent were not required.

\subsection{Data}\label{sec:data}

Table~\ref{tab:data} lists our data. The SafeGraph location data, November 2018 to January 2019, set our study period, and we take each other source as close to it as the data allow.

\begin{table}[!htbp]
\centering
\small
\caption{\textbf{Data sources.}
The mobile phone and visit data are licensed, and the other data are public. Tracts, block groups, and blocks are census areas, from largest to smallest. LODES: Longitudinal Employer-Household Dynamics Origin-Destination Employment Statistics. EPA: Environmental Protection Agency.}
\begin{tabular}{|>{\raggedright\arraybackslash}p{1.75in}|>{\raggedright\arraybackslash}p{1.05in}|>{\raggedright\arraybackslash}p{0.95in}|>{\raggedright\arraybackslash}p{2.05in}|}
\hline
\textbf{Source} & \textbf{Period} & \textbf{Areas} & \textbf{Used for} \\ \thickhline
Mobile phone locations (SafeGraph) & Nov 2018--Jan 2019 & GPS points and home block group & Time that residents spend in each tract and in each cell of a 250 m grid \\ \hline
American Community Survey, five-year estimates & 2015--2019 & Tracts & Population, foreign-born population, countries of birth, race and ethnicity, median household income \\ \hline
Census Bureau tract and water boundaries, centers of population & 2019 and 2010 (2010 tracts) & Tracts & Land area, distances between tracts, maps \\ \hline
Road network (OpenStreetMap) & January 2019 & Road segments & Distances along roads between tracts \\ \hline
Commuting (Census Bureau, LODES) & 2018 & Blocks & Workers commuting between each pair of tracts, and jobs in each tract \\ \hline
Transit service (EPA Smart Location Database) & Schedules of early 2020 & Block groups & Frequency of transit service near each tract \\ \hline
Visits to neighborhoods (Advan Neighborhood Patterns Plus) & 2019 & Block groups & Second source on where residents go \\ \hline
\end{tabular}
\label{tab:data}
\end{table}

\textit{Census data.} Tract characteristics come from the 2015--2019 five-year estimates of the American Community Survey (ACS), for the tracts defined for 2010, as SafeGraph's home locations are. Centers of population come from the 2010 Census~\cite{us_census_bureau_centers_2021} and enter only sensitivity analyses. Tracts are the smallest areas for which the ACS estimates the foreign-born share with acceptable error, so they are our spatial units. Of the county's 398 tracts, one is open water in Puget Sound, without land or residents, so our analyses cover the 397 populated tracts.

\textit{Types of tracts.} We classify the populated tracts by the foreign-born share of their residents. Enclave tracts are those in the top quartile (more than 29.8\% foreign-born), native tracts those in the bottom quartile (13.4\% or less), and mixed tracts the rest. Quartiles give 99 enclave and 100 native tracts, enough to compare the two extremes. The labels are relative: in a county that is 23.1\% foreign-born, the native-born are the majority of the residents of each type of tract, 62\% in enclave tracts.

\textit{Commuting.} The number of workers who live in one tract and work in another comes from the 2018 Origin-Destination Employment Statistics (LODES) of the Census Bureau~\cite{us_census_bureau_longitudinal_2022}. Summing over the workers who live in King County gives the number of jobs in each tract held by county residents.

\textit{Transit service.} For each census block group, the Smart Location Database of the Environmental Protection Agency~\cite{chapman_smart_2021} gives the transit trips per hour during the weekday evening peak (4 to 7 p.m.) on routes stopping within a quarter mile, from schedules for early 2020. We average it over the block groups of each tract, weighted by land area.

\textit{Road network.} Distances along roads between the tracts' centers of population, computed from OpenStreetMap~\cite{openstreetmap_washington_2019} with the dodgr package for R~\cite{padgham_dodgr_2019}, enter only sensitivity analyses (Appendix~\ref{app:S2}, Section~\ref{S2:sec:how-distance-is-measured}).

\textit{Visits to neighborhoods.} Our second mobility source is Advan's Neighborhood Patterns Plus~\cite{advan_neighborhood_2025}. For every block group and month of 2019, it reports how many devices from each home block group stopped there, scaled up to the adult population. In the analyses that we repeat with this source, each home tract's shares of stopping devices take the place of the relational strengths defined below. Advan acquired SafeGraph's Patterns business in 2022~\cite{advan_advan_2022}, so the 2019 data of the second source may come from the same panel of devices as our location data. The second source can test our processing and our study period, but not the selection of devices.

\textit{Matching across sources.} We assume that the patterns we compare were stable over the periods of the sources. Each 2020 block group of the second source is assigned to the 2010 tract that contains the largest share of the land of its 2020 tract.

\subsection{Time spent in places}\label{sec:time-spent-in-places}

Our main source is the smartphone locations that SafeGraph collected through apps from November 2018 to January 2019. Each record, a \textit{ping}, holds a GPS location, a time stamp, its reported accuracy, and an anonymized device identifier. We treat each device as an individual, an assumption supported by the number of smartphones in US households~\cite{olmstead_third_2017}.

\textit{Homes and pings kept.} SafeGraph estimates each device's home block group from all its pings, including those outside Washington and outside our three months. We adopt this estimate, which draws on more data than we have, and we examine it against each device's \textit{night-time tract}, the tract to which the estimator below assigns most of its time from 10 p.m. to 9 a.m. We analyze the data collected from the devices with an estimated home in King County. We keep all their pings in Washington, 201.6 million, not only those in the county, so that we can identify when a device leaves the county.

\textit{Filters.} We drop two kinds of pings that would assign time to the wrong tract or discard it (Appendix~\ref{app:S2}, Section~\ref{S2:sec:pings-devices-and-coverage}). The median tract covers 2.8 km\textsuperscript{2}, so a ping whose reported horizontal accuracy is worse than 100 m may lie in a neighboring tract. These pings are 1.5\% of the total. We drop isolated jumps, pings that the device reaches from the previous ping and leaves toward the next at more than 50 m per second (180 km/h), which are 0.11\% of the total and mark location errors or flights.

\textit{Estimator.} Pings come at irregular intervals that depend partly on phone use, so ping counts would measure phone use, not time spent in a place. We estimate where each device's owner spends time with the conservative proportional-time estimator of Dong et al.~\cite{dong_statistical_2021}. A place is a census tract or, for the individual activity spaces defined below, a cell of a 250 m grid. The time between two consecutive pings is assigned to a place only if both pings are in that place and the interval is no longer than a gap threshold $\tau$. Longer intervals (gaps), and intervals within the threshold whose two pings are in different places (transitions), are discarded. Let device $i$ have $M_i$ pings at times $t_{i,1} < t_{i,2} < \cdots < t_{i,M_i}$ in places $G_i(t_{i,1}), \ldots, G_i(t_{i,M_i})$. The time that the device spends in place $k$ is
\begin{equation}
T_i(k) = \sum_{m=1}^{M_i-1} (t_{i,m+1} - t_{i,m})\; \mathbf{1}\left(t_{i,m+1} - t_{i,m} \le \tau\right) \mathbf{1}\left(G_i(t_{i,m}) = G_i(t_{i,m+1}) = k\right),
\label{eq:cpt}
\end{equation}
where $\mathbf{1}(\cdot)$ equals 1 when its condition holds and 0 otherwise. The \textit{assigned time} of a device is the time assigned to places, $\sum_{l} T_i(l)$. The \textit{individual proportional time} of device $i$ in place $k$, $\mu_{i,k} = T_i(k)/\sum_{l} T_i(l)$, is the share of its assigned time spent there. Pings outside the county stay in the sequence, so an interval that leaves the county is a transition. Time between two pings outside the county is not assigned (Appendix~\ref{app:S2}, Section~\ref{S2:sec:allocating-the-time-between-pings}), so the individual proportional times are shares of the time in the county.

\textit{Gap threshold.} We set $\tau$ at 60 minutes, beyond which two consecutive pings are much less often in the same tract (Appendix~\ref{app:S2}, Fig~\ref{S2:fig:A}).

\textit{Devices analyzed.} We use the location data collected from the 75,314 devices with an estimated home in a populated tract and at least one hour of assigned time in the county (median 9.1 hours over the three months). With less than an hour, a device's shares of time rest on one or a few intervals. The average over residents defined below would nevertheless weight it as heavily as a device observed for hundreds of hours. The minimum removes 42\% of the 130,352 devices with any assigned time but less than 0.6\% of the assigned time.

\textit{Individual activity spaces.} The tract-level measures below treat the residents of a tract as a group. To describe single residents, we analyze the data collected from the 73,145 devices with at least one hour of assigned time in the 250 m cells of the populated tracts. Following Wu et al.~\cite{wu_estimation_2025}, the level-$\gamma$ \textit{individual activity space} of a device is the smallest set of cells that holds $\gamma$\% of its assigned time~\cite{chen_measuring_2020}. We compare the number of cells in the activity spaces of residents of the three types of tracts with a log-linear model, whose exponentiated coefficients are rate ratios (Appendix~\ref{app:S2}, Section~\ref{S2:sec:activity-spaces-of-individual-residents}).

\subsection{Relational strengths}\label{sec:relational-strengths}

\begin{figure}[!htbp]
\ifshowfigs\centering\includegraphics[width=\linewidth]{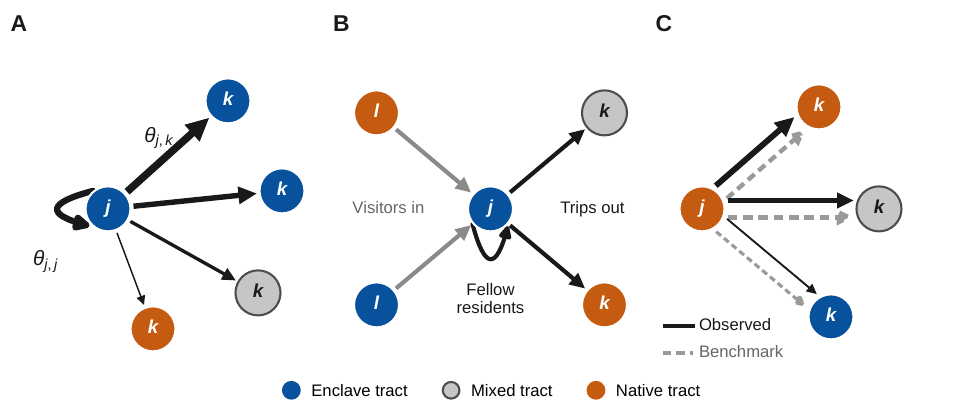}\fi
\caption{\textbf{How we measure activity space segregation between tracts.}
A: Where residents spend their time. Relational strengths, the shares of their assigned time that the residents of tract $j$ spend in their home tract ($\theta_{j,j}$) and in other tracts ($\theta_{j,k}$), shown by arrow widths. B: Sources of exposure, after Zhang and Cheng~\cite{zhang_mobility-based_2025}: fellow residents in the home tract, the residents of the tracts $k$ visited (trips out), and visitors from other tracts $l$ (visitors in, gray arrows), each weighted by time. C: Comparison with the gravity benchmark, which allocates time away from home by distance, population, and jobs. In the example, residents of a native tract spend less time in an enclave tract than the gravity benchmark predicts (dashed). Their departure is the foreign-born share of the tracts visited minus that under the benchmark. Tracts and arrows are illustrative.}
\label{fig:schematic}
\end{figure}

The relational strengths follow Phillips et al.~\cite{phillips_social_2021} and Candipan et al.~\cite{candipan_residence_2021}. The tract of a device's estimated home is its origin, and the tracts where it spends time are its destinations. Let $\mathcal{D}_j$ be the set of devices analyzed whose estimated home is in tract $j$, and $|\mathcal{D}_j|$ their number. The \textit{relational strength} from tract $j$ to tract $k$ is the average share of their assigned time that the residents of $j$ spend in $k$ (Fig~\ref{fig:schematic}A),

\begin{equation}
\underbrace{\theta_{j,k}}_{\substack{\text{Relational} \\ \text{strength}}} = \frac{1}{|\mathcal{D}_j|}\sum_{i \in \mathcal{D}_j}
\underbrace{\mu_{i,k}}_{\substack{\text{Individual} \\ \text{proportional} \\ \text{time}}}.
\label{eq:theta}
\end{equation}

Time, unlike counts of visits or pings, measures how long residents are present in a place, and so their opportunity for contact there. Shares of each resident's assigned time make residents observed for a few hours comparable with those observed for many, and averaging the shares counts every resident equally. The two relational strengths of a pair, $\theta_{j,k}$ and $\theta_{k,j}$, come from different residents, so neither determines the other, although they are correlated.

Unlike Phillips et al.~\cite{phillips_social_2021}, who analyze only visits outside the home neighborhood, we include time in the home tract, $\theta_{j,j}$. Each device's individual proportional times sum to 1 over the 398 tracts of the county, so the relational strengths of each origin do too, and they are shares of all the assigned time of its residents. Phones record time at home poorly, however, so our comparisons with benchmarks rest on time away from home, from which the share at home drops out.

Two versions of the relational strengths enter the analyses, and from here on tract indices run over the 397 populated tracts. The network regressions and gravity models use $\theta_{j,k}$ for the ordered pairs of different populated tracts. The exposure measures need shares that sum to 1 over the tracts they cover. For them, we drop the time in the tract without residents, which is spent on ferries or boats, and rescale the relational strengths of each origin, $\tilde{\theta}_{j,k} = \theta_{j,k} / \sum_{l} \theta_{j,l}$.

The \textit{out-degree} of tract $j$, $\sum_{k \neq j} \theta_{j,k}$, is the share of its residents' assigned time spent in other tracts. The \textit{in-degree} of tract $k$, $\sum_{j \neq k} \theta_{j,k}$, is the sum of the relational strengths of all other tracts to it. The \textit{coverage} of a tract is the number of devices analyzed per 1,000 residents. Limited mobility predicts lower out-degrees in enclave tracts, so we compare the out-degrees of the types of tracts by linear regression, with and without the logarithms of land area and coverage. Enclave tracts are denser, and residents of dense tracts may find more destinations within their own tract, so we relate the out-degree to the population density of the home tract with land area held fixed.

Segregation may differ between the hours of work and of leisure~\cite{le_roux_social_2017}, so we compute the relational strengths for four periods (Appendix~\ref{app:S2}, Table~\ref{S2:tab:T}). In Pacific time, they are weekday working hours (9 a.m. to 5 p.m.), weekday evenings (5 to 10 p.m.), weekends and holidays (9 a.m. to 10 p.m.), and nights (10 p.m. to 9 a.m.).

\subsection{Activity space segregation and the network regression}\label{sec:activity-space-segregation-and-the-network-regression}

In the network regression described below, we measure activity space segregation by the tendency for connections between tracts of the same type to be stronger than those between tracts of different types. Ordered pairs of tracts fall into nine types by the types of their origin and destination. We write E, M, and N for enclave, mixed, and native tracts, and E2N, for example, for a pair from an enclave to a native tract. Pairs of native tracts (N2N) are the baseline. Let $\mathcal{P}$ be the set of ordered pairs of different populated tracts, which has 157,212 members.

\textit{Model.} Relational strengths that share an origin tract come from the same residents, and those that share a destination tract depend on how much it attracts visitors. To account for this dependence, we use a tobit social relations regression model, which we call the \textit{network regression}. It is a special case of the additive and multiplicative effects network models of Hoff~\cite{hoff_dyadic_2015,hoff_additive_2021} and corresponds to the social relations model in the form of Li and Loken~\cite{li_unified_2002}. It has additive sender and receiver effects for each tract and a correlation between the two directions of each pair. The main fits have no multiplicative effects, which we add in a sensitivity analysis.

\textit{Censoring floor.} Relational strengths are concentrated near zero: 20.3\% of the pairs in $\mathcal{P}$ have no assigned time, and another 8.5\% have a relational strength below $10^{-6}$ (Appendix~\ref{app:S1}, Table~\ref{S1:tab:G}). A pair without time shows only that none of the origin's devices was recorded in the destination, not that its residents never go there, and the logarithm of zero is undefined. For both reasons, we treat relational strengths below a floor as censored. We set the floor at $10^{-6}$, which is what one resident of the origin with the median assigned time adds by spending about 6 seconds in the destination. The outcome is the logarithm of the relational strength relative to the floor, censored at zero, $y_{j,k} = \max\{\log(\theta_{j,k}/10^{-6}),\, 0\}$.

The network regression is
\begin{align}
y_{j,k} &= \max(z_{j,k},\, 0), \qquad j \neq k, \label{eq:tobit} \\
\left((z_{j,k}, z_{k,j})^{\top} \mid \boldsymbol{\beta}, \boldsymbol{a}, \boldsymbol{b}, \sigma^2, \rho\right) &\sim \mathcal{N}_2\left( \begin{pmatrix}
\boldsymbol{\beta}^{\top} \boldsymbol{x}_{j,k} + a_j + b_k \\
\boldsymbol{\beta}^{\top} \boldsymbol{x}_{k,j} + a_k + b_j
\end{pmatrix}, \sigma^2 \begin{pmatrix}
1 & \rho \\
\rho & 1
\end{pmatrix} \right), \quad j < k, \label{eq:ame1} \\
\left((a_j, b_j)^{\top} \mid \Sigma\right) &\sim \mathcal{N}_2(\boldsymbol{0},\, \Sigma), \qquad j = 1, \ldots, 397, \label{eq:ame2}
\end{align}
where $z_{j,k}$ is a latent variable. It equals $\log(\theta_{j,k}/10^{-6})$ when $\theta_{j,k}$ is above the floor and, as in a tobit regression, is known only to be negative when $\theta_{j,k}$ is below it. The vector $\boldsymbol{x}_{j,k}$ holds the covariates of the pair from tract $j$ to tract $k$: a constant, the indicators of the eight types of pairs other than native to native, and the controls described below. The vector $\boldsymbol{\beta}$ holds their regression coefficients. The vectors $\boldsymbol{a} = (a_1, \ldots, a_{397})$ and $\boldsymbol{b} = (b_1, \ldots, b_{397})$ hold the sender and receiver effects of the tracts, $\sigma^2$ is the residual variance, $\rho$ is the dyadic correlation, and $\Sigma$ is the covariance matrix of the sender and receiver effects.

The sender effect $a_j$ describes how much time the residents of tract $j$ spend in other tracts beyond what the covariates predict. The receiver effect $b_k$ describes how much time tract $k$ receives from other tracts beyond what the covariates predict. The sender effects absorb most differences between tracts in the share of time at home. The \textit{typical relational strength} from tract $j$ to tract $k$ is $10^{-6}\exp(\boldsymbol{\beta}^{\top}\boldsymbol{x}_{j,k} + a_j + b_k)$, the median of $10^{-6}\exp(z_{j,k})$ given the covariates and tract effects. The exponential of a coefficient is the factor by which a one-unit change in its covariate multiplies the typical relational strength.

\textit{Contrasts.} The type of a pair is fixed by the types of its two tracts. For this reason, the coefficients of the eight indicators are identified only together with the average sender and receiver effects of each type of tract. Moving a constant between them leaves the likelihood unchanged, and only the normal distribution of the tract effects separates them, weakly. We compare types of pairs with \textit{contrasts} that combine both,
\begin{equation}
\delta_{s} = \beta_{s} + \bar a_{u(s)} + \bar b_{v(s)} - \left(\bar a_{\text{N}} + \bar b_{\text{N}}\right), \label{eq:contrast}
\end{equation}
where $s$ runs over the nine types of pairs and $\beta_s$ is the coefficient of the indicator of type $s$, zero for native-to-native pairs. The types of the origin and destination tracts of pairs of type $s$ are $u(s)$ and $v(s)$. The averages of the sender and receiver effects over the enclave tracts are $\bar a_{\text{E}}$ and $\bar b_{\text{E}}$, and those over the mixed and native tracts are defined in the same way. The contrast $\delta_s$ compares a typical pair of type $s$, whose origin and destination have the average sender and receiver effects of their types, with a typical pair of native tracts, with the controls held fixed. It is the difference between their expected latent variables, and its exponential is the ratio of their typical relational strengths. The contrasts describe the 397 tracts of King County, over which the effects are averaged.

\textit{Log odds ratios.} The \textit{sending level} of a tract, or of a type of tract, is how much time its residents spend in other tracts. Its \textit{receiving level} is how much time it receives from the residents of other tracts. The sender and receiver effects of the network regression capture these levels, as do the fixed effects of the gravity models defined below. Besides the association between the types of origin and destination, the enclave-to-native contrast reflects the sending level of enclave tracts, and the native-to-enclave contrast their receiving level, each relative to native tracts. Summaries that depend on neither level are the \textit{log odds ratios} of connections within types to connections between them,
\begin{equation}
\begin{aligned}
\psi_{\text{EN}} &= \delta_{\text{E2E}} - \delta_{\text{E2N}} - \delta_{\text{N2E}},\\
\psi_{\text{MN}} &= \delta_{\text{M2M}} - \delta_{\text{M2N}} - \delta_{\text{N2M}},\\
\psi_{\text{EM}} &= \delta_{\text{E2E}} + \delta_{\text{M2M}} - \delta_{\text{E2M}} - \delta_{\text{M2E}},
\end{aligned}
\label{eq:psi}
\end{equation}
whose exponentials are odds ratios~\cite{agresti_categorical_2013}. They depend only on the coefficients of the types of pairs. The odds ratio $\exp(\psi_{\text{EN}})$ is the product of the typical relational strengths of enclave-to-enclave and native-to-native pairs divided by that of enclave-to-native and native-to-enclave pairs. A positive $\psi_{\text{EN}}$ means that connections within types are stronger, relative to connections between them, than the sending and receiving levels of the two types imply. It is our measure of activity space segregation between enclave and native tracts.

The \textit{cyclic asymmetry}, $[(\delta_{\text{E2M}} - \delta_{\text{M2E}}) + (\delta_{\text{M2N}} - \delta_{\text{N2M}}) + (\delta_{\text{N2E}} - \delta_{\text{E2N}})]/6$, is the only difference between the two directions of travel that the sending and receiving levels cannot produce. It is zero when the association between the types of origin and destination tracts is the same in both directions~\cite{agresti_categorical_2013}.

\textit{What the model cannot show.} The network regression cannot show whose behavior weakens the connections between enclave and native tracts. Its log odds ratio is the same whichever group produces the association, and its directional contrasts include the sending and receiving levels. Enclave concentration and native avoidance both predict a positive log odds ratio and negative enclave-to-native and native-to-enclave contrasts. Only the foreign-born share of the tracts that residents visit, compared with the right benchmark, could tell them apart. The right benchmark is not known, so we report this comparison under each of the benchmarks defined below.

\subsection{Priors and posterior inference}\label{sec:priors-and-posterior-inference}

\textit{Priors.} The priors follow Hoff~\cite{hoff_dyadic_2015,hoff_additive_2021} (Appendix~\ref{app:S1}). The coefficients have the g-prior of Zellner~\cite{zellner_assessing_1986}, scaled so that it holds less information than a single pair of tracts. The prior of the residual variance has the weight of one pair, and that of the covariance matrix of the tract effects the weight of four tracts. The dyadic correlation has an arc-sine prior, which has little influence because its posterior distribution is concentrated (Appendix~\ref{app:S1}, Table~\ref{S1:tab:A}). We refit the adjusted model (Table~\ref{tab:models}) with other priors.

\textit{Sampler.} We sample from the joint posterior distribution of the parameters and of the latent variables with the Gibbs sampler of Hoff~\cite{hoff_dyadic_2015,hoff_additive_2021}, as implemented in the amen package (version 1.4.5) for R (version 4.6.1)~\cite{hoff_amen_2024}. The tobit sampler of the package keeps the latent variables of the tracts paired with themselves, which have no outcome, at their starting values. We changed it to draw them at every iteration, so that the posterior distribution is that given the outcomes of the pairs in $\mathcal{P}$ (Appendix~\ref{app:S1}). Each model ran in one chain of 11,000 iterations. We discarded the first 1,000 iterations, saved every 10th of the next 10,000, and discarded the first 100 saved samples, which leaves 900 samples. To verify convergence, we ran the unadjusted, adjusted, and race-adjusted models and the three intermediate fits (Table~\ref{tab:models}) in three more chains with different random seeds and compared the four chains of each with the potential scale reduction factor~\cite{gelman_inference_1992}. Appendix~\ref{app:S1} gives the convergence diagnostics, the trace plots, and posterior predictive checks.

\textit{Posterior summaries.} Posterior samples of the contrasts, Eq~(\ref{eq:contrast}), and of the log odds ratios, Eq~(\ref{eq:psi}), are computed from the joint posterior samples of the coefficients and of the sender and receiver effects. We summarize the posterior distribution of each parameter and of each of these quantities by its posterior mean and its equal-tailed 95\% credible interval (CI)~\cite{hespanhol_understanding_2019}.

\textit{Bayes factors.} For each log odds ratio $\psi$, we test $H_0: \psi \le 0$ against $H_1: \psi > 0$, and for the enclave-to-native and native-to-enclave contrasts $H_0: \delta_s \ge 0$ against $H_1: \delta_s < 0$. The priors are symmetric about zero, so the two hypotheses have equal prior probabilities, and the Bayes factor $B_{1,0}$ equals the posterior odds of $H_1$. We estimate it as the ratio of the number of posterior samples that satisfy $H_1$ to the number that satisfy $H_0$ (Appendix~\ref{app:S1}). Following Kass and Raftery~\cite{kass_bayes_1995}, values of $B_{1,0}$ from 1 to 3.2 are not worth more than a bare mention, values from 3.2 to 10 give substantial evidence against $H_0$, values from 10 to 100 strong evidence, and values above 100 decisive evidence. Values below 1 favor $H_0$ on the same scale applied to $1/B_{1,0}$. We report estimates above 100 as $B_{1,0} > 100$ and estimates below 0.01 as $B_{1,0} < 0.01$, because 900 samples cannot estimate more extreme values.

\subsection{Controls and models}\label{sec:controls-and-models}

\textit{Distance.} Enclave neighborhoods are spatially clustered~\cite{vicino_typology_2011}, and adjacent tracts may form a single neighborhood in how residents interact and use space~\cite{jones_redefining_2014}. Enclave tracts may be more connected to one another than to native tracts because they are closer. We control for the straight-line distance $d_{j,k}$ in kilometers between the geographic centers of tracts $j$ and $k$, with a floor of 0.1 km, and expect connections to weaken with distance.

\textit{Commuting.} Immigrants and natives may work in geographically separate sectors of a dual labor market. We do not observe the sectors in which the residents of a tract work, so we control for all commuting, the number of workers who live in tract $j$ and work in tract $k$, and expect connections to strengthen with it. The commuting data count only jobs covered by unemployment insurance or federal employment records~\cite{us_census_bureau_longitudinal_2022}, so they miss self-employment and informal work. If the weaker connections between enclave and native tracts merely reflected distance and commuting, holding distance and commuting fixed would remove the difference (Question~\ref{q:1}).

\textit{Characteristics of destinations.} We control for four characteristics of the destination tract. Public transit can connect neighborhoods that are otherwise hard to reach, so we include its transit service and expect it to be associated with stronger connections. We include its population density, the number of residents per square kilometer of land, and its land area, because larger tracts hold more places to visit. High-income neighborhoods tend to be isolated from the activity spaces of other residents of their metropolitan area~\cite{wang_urban_2018}, and barriers to mobility keep groups with historically lower incomes out of higher-income areas~\cite{pais_metropolitan_2012,jones_redefining_2014}. We include its median household income and expect high-income tracts to receive less time.

In the network regression, characteristics of the destination shift only the receiving levels, so they leave the log odds ratios unchanged and serve only the contrasts of pairs that end in enclave or mixed tracts. In the gravity models defined below, the destination fixed effects absorb every characteristic of the destination. Their adjusted model includes instead the differences in income and density between the two tracts of a pair, which we add to the network regression in a sensitivity analysis.

\textit{Racial and ethnic dissimilarity.} To answer Question~\ref{q:2}, we add the \textit{racial and ethnic dissimilarity} of the two tracts of a pair. It is half the sum of the absolute differences between their shares of five groups: non-Hispanic White, non-Hispanic Black, and non-Hispanic Asian residents, Hispanic residents, and all others. Unlike the index of dissimilarity, this measure compares two tracts. It enters the models as a single linear term. Holding it fixed shows how the log odds ratio changes under this adjustment, not a unique share of the association that racial and ethnic composition accounts for.

\textit{Scale of the covariates.} Distance, commuting, and the characteristics of destinations have skewed distributions, so we log them, after adding 1 to transit service and commuters. The racial and ethnic dissimilarity and the difference between foreign-born shares, which enters the foreign-born difference model (Table~\ref{tab:models}), are not logged. We standardize all covariates over tracts or pairs, so that coefficients are per standard deviation.

\textit{Models.} Table~\ref{tab:models} lists the network regressions and gravity models, their covariates, and the purpose of each. The unadjusted, adjusted, and race-adjusted models answer Questions~\ref{q:1} and~\ref{q:2}. The gravity models, defined next, are named like the network regressions.

\begin{table}[!htbp]
\centering
\caption{\textbf{Network regressions and gravity models.}
Every network regression has sender and receiver effects for each tract, and every gravity model has fixed effects for origin and destination tracts. Types of pairs: indicators of the eight types of ordered pairs other than native to native in the network regressions, and of the four types E2E, E2M, M2E, and M2M in the gravity models.}
\footnotesize
\begin{tabular}{|>{\raggedright\arraybackslash}p{1.45in}|>{\raggedright\arraybackslash}p{2.18in}|>{\raggedright\arraybackslash}p{1.1in}|>{\raggedright\arraybackslash}p{1.05in}|}
\hline
\textbf{Model} & \textbf{Covariates} & \textbf{Purpose} & \textbf{Estimates reported in} \\ \thickhline
\multicolumn{4}{|l|}{\textbf{Network regressions}} \\ \hline
Unadjusted model & Types of pairs & Question~\ref{q:1}, before any control & Table~\ref{tab:psi}, Appendix~\ref{app:S1}, Tables~\ref{S1:tab:B} and \ref{S1:tab:C} \\ \hline
Three intermediate fits & Types of pairs and distance, then commuting, then the destination's median household income, added in that order & How much each control reduces the log odds ratio & Table~\ref{tab:psi} (the first two), Appendix~\ref{app:S1}, Table~\ref{S1:tab:C} \\ \hline
Adjusted model & Types of pairs, distance, commuting, and the destination's median household income, transit service, population density, and land area & Question~\ref{q:1} & Table~\ref{tab:psi}, Appendix~\ref{app:S1}, Tables~\ref{S1:tab:B} and \ref{S1:tab:C} \\ \hline
Race-adjusted model & Adjusted model and the racial and ethnic dissimilarity of the two tracts & Question~\ref{q:2} & Table~\ref{tab:psi}, Appendix~\ref{app:S1}, Tables~\ref{S1:tab:B} and \ref{S1:tab:C} \\ \hline
Distance model & Distance and the destination's land area and population density & Signs of the controls & Appendix~\ref{app:S1}, Table~\ref{S1:tab:A} \\ \hline
Commuting model & Commuting and the destination's median household income & Signs of the controls & Appendix~\ref{app:S1}, Table~\ref{S1:tab:A} \\ \hline
Transit model & The destination's transit service & Signs of the controls & Appendix~\ref{app:S1}, Table~\ref{S1:tab:A} \\ \hline
Controls-only model & All controls of the adjusted model & Signs of the controls & Appendix~\ref{app:S1}, Table~\ref{S1:tab:A} \\ \hline
\multicolumn{4}{|l|}{\textbf{Gravity models}} \\ \hline
Unadjusted gravity model & Types of pairs & Question~\ref{q:1}, before any control & Table~\ref{tab:psi} \\ \hline
Gravity model with distance & Types of pairs and a spline in log distance & Question~\ref{q:1} & Table~\ref{tab:psi} \\ \hline
Gravity model with distance and commuting & Types of pairs, a spline in log distance, and commuting & Question~\ref{q:1} & Table~\ref{tab:psi} \\ \hline
Adjusted gravity model & Gravity model with distance and commuting, and the absolute differences in log income and log density between the two tracts & Question~\ref{q:1} & Table~\ref{tab:psi} \\ \hline
Race-adjusted gravity model & Adjusted gravity model and the racial and ethnic dissimilarity of the two tracts & Question~\ref{q:2} & Table~\ref{tab:psi} \\ \hline
Foreign-born difference model & Adjusted gravity model with the absolute difference between the foreign-born shares of the two tracts in place of the types of pairs & Question~\ref{q:1}, without cut-offs & Appendix~\ref{app:S2}, Tables~\ref{S2:tab:G} and \ref{S2:tab:H} \\ \hline
Joint model of nativity and race & Foreign-born difference model and the racial and ethnic dissimilarity of the two tracts & Question~\ref{q:2} & Appendix~\ref{app:S2}, Tables~\ref{S2:tab:G} and \ref{S2:tab:H} \\ \hline
\end{tabular}
\label{tab:models}
\end{table}

\subsection{Gravity models}\label{sec:gravity-models}

To complement the network regression, we fit Poisson pseudo-maximum-likelihood (PPML) gravity models~\cite{santos_silva_log_2006} to the relational strengths of the pairs in $\mathcal{P}$:
\begin{equation}
\mathbb{E}(\theta_{j,k}) = \exp\Big(\alpha_j + \kappa_k + \sum_{s} \lambda_s\, \mathbf{1}\big(\text{type}(j,k) = s\big) + \boldsymbol{\phi}^{\top}\boldsymbol{x}^{\text{grav}}_{j,k}\Big), \qquad j \neq k,
\label{eq:ppml}
\end{equation}
where $\mathbb{E}(\cdot)$ denotes an expectation and $\alpha_j$ and $\kappa_k$ are origin and destination fixed effects. The type of the pair from $j$ to $k$ is $\text{type}(j,k)$, and the sum runs over the four types E2E, E2M, M2E, and M2M. The vector $\boldsymbol{x}^{\text{grav}}_{j,k}$ holds the covariates of the pair in each model of Table~\ref{tab:models}, without a constant or the types of pairs, and $\boldsymbol{\phi}$ holds their coefficients. The fixed effects absorb the sending and receiving levels of all tracts, so only the coefficients of the four types of pairs remain identified, with native tracts as the reference. Their coefficients give the log odds ratios of the gravity models, $\psi^{\text{grav}}_{\text{EN}} = \lambda_{\text{E2E}}$, $\psi^{\text{grav}}_{\text{MN}} = \lambda_{\text{M2M}}$, and $\psi^{\text{grav}}_{\text{EM}} = \lambda_{\text{E2E}} + \lambda_{\text{M2M}} - \lambda_{\text{E2M}} - \lambda_{\text{M2E}}$, the counterparts of Eq~(\ref{eq:psi}). The log odds ratios of the two kinds of model need not agree in size: the network regression compares typical relational strengths with every pair weighted equally, whereas the gravity models compare expected relational strengths, so that pairs with more time weigh more.

We report both because the gravity models need no floor and because the spatial block bootstrap defined below refits them in every replicate. The credible intervals of the network regression are likely too narrow (see Section~\ref{sec:uncertainty-and-spatial-dependence}), so we treat the gravity models as the more cautious guide. The \textit{foreign-born difference model} needs no cut-offs between types of tracts, and the \textit{joint model of nativity and race} asks whether the data can separate the difference between foreign-born shares from the racial and ethnic dissimilarity (Table~\ref{tab:models}). To compare the periods of the day and week, we refit the gravity model with distance to the relational strengths of each period.

\subsection{Exposure measures and benchmarks}\label{sec:exposure-measures-and-benchmarks}

We adapt the mobility-based exposure measures of Zhang and Cheng~\cite{zhang_mobility-based_2025}. Let $\pi_k$ be the foreign-born share of tract $k$, $r_k$ its number of residents, and $\bar{\pi}$ the foreign-born share of the county (23.1\%). In the formulas, shares are fractions. We report them in percent and their differences in percentage points.

\textit{Exposure measures.} An \textit{exposure measure} of tract $j$ is the foreign-born share of its residents' surroundings, the tracts where they live or spend time, under one way of weighting those tracts. We compute five:
\begin{align}
S^{\text{res}}_j &= \pi_j, \label{eq:res}\\
S^{\text{act}}_j &= \sum_{k} \tilde{\theta}_{j,k}\, \pi_k, \label{eq:act}\\
S^{\text{away}}_j &= \frac{\sum_{k \neq j} \tilde{\theta}_{j,k}\, \pi_k}{\sum_{k \neq j} \tilde{\theta}_{j,k}}, \label{eq:away}\\
S^{\text{dist}}_j &= \frac{\sum_{k \neq j} r_k\, d_{j,k}^{-1}\, \pi_k}{\sum_{k \neq j} r_k\, d_{j,k}^{-1}}, \label{eq:dist}\\
S^{\text{grav}}_j &= \sum_{k \neq j} \hat{q}_{j,k}\, \pi_k. \label{eq:grav}
\end{align}
Eqs~(\ref{eq:res}), (\ref{eq:act}), and (\ref{eq:away}) are the observed measures for residence, for all time in the county, and for time away from home, that is, outside the home tract. Eqs~(\ref{eq:dist}) and (\ref{eq:grav}) are benchmarks for Eq~(\ref{eq:away}), defined below.

\textit{County averages and gaps.} For any exposure measure $S_j$, we average over the foreign-born and over the native-born residents of the county,
\begin{equation}
\bar{S}_{\text{FB}} = \frac{\sum_j f_j S_j}{\sum_j f_j}, \qquad \bar{S}_{\text{NB}} = \frac{\sum_j n_j S_j}{\sum_j n_j},
\label{eq:county}
\end{equation}
where $f_j$ and $n_j$ are the foreign-born and native-born populations of tract $j$, so that $r_j = f_j + n_j$ and $\pi_j = f_j / r_j$. The average $\bar{S}_{\text{FB}}$ is the \textit{isolation of foreign-born residents}, and $\bar{S}_{\text{NB}}$ is the \textit{exposure of native-born residents} to the foreign-born. We summarize segregation by the \textit{county gap} $\bar{S}_{\text{FB}} - \bar{S}_{\text{NB}}$, the difference between the foreign-born shares of the surroundings of the average foreign-born and native-born residents. The \textit{residential gap} is the county gap of the measure for residence, and the \textit{gap away from home} that of the measure for time away from home. The residential gap equals the normalized isolation index, $(\bar{S}_{\text{FB}} - \bar{\pi})/(1 - \bar{\pi})$ computed for residence, known as the correlation ratio~\cite{massey_dimensions_1988}. The \textit{relative gap} of any other measure, its county gap divided by the residential gap, can be read as a fraction of residential segregation.

\textit{Benchmarks.} A gap away from home would arise from geography alone (see Section~\ref{sec:the-present-study}). A benchmark replaces the observed shares of time away from home with the shares that geography alone predicts. The \textit{excess} over a benchmark is the gap away from home minus the county gap under that benchmark.

The \textit{distance-based benchmark} of Zhang and Cheng~\cite{zhang_mobility-based_2025}, Eq~(\ref{eq:dist}), weights each destination by its population divided by its distance. The \textit{gravity benchmark}, Eq~(\ref{eq:grav}), is our main benchmark. Instead of fixing the decline of time with distance, it estimates it from a PPML model, with origin fixed effects, of the relational strengths away from home. The share of their time away from home that residents of $j$ would spend in $k$ under this benchmark is
\begin{equation}
\hat{q}_{j,k} = \frac{\exp\big(\zeta(\log d_{j,k}) + \omega_1 \log r_k + \omega_2 \log(1 + J_k)\big)}{\sum_{l \neq j} \exp\big(\zeta(\log d_{j,l}) + \omega_1 \log r_l + \omega_2 \log(1 + J_l)\big)},
\label{eq:qhat}
\end{equation}
where $\zeta$ is a natural cubic spline with 4 degrees of freedom. The number of jobs in tract $k$ held by county residents is $J_k$. The coefficients $\omega_1$ and $\omega_2$ are the elasticities of the time spent in a destination with respect to its population and to 1 plus its number of jobs. The origin fixed effects cancel in the ratio. Unlike the gravity models of Eq~(\ref{eq:ppml}), this model holds no information on the composition of tracts.

Because the right benchmark is not known, we compare the gap away from home with other benchmarks too. Variants of the gravity benchmark drop jobs, keep distance alone, or let the decline with distance differ by the population density of the origin tract. Variants of the distance-based benchmark use exponents of distance from 0.5 to 3. The \textit{margin-preserving benchmark} removes only the association between the compositions of origins and destinations. It sets the coefficients of the four types of pairs in Eq~(\ref{eq:ppml}), fitted with the distance spline, to zero and restores the time that each tract sends and receives away from home by iterative proportional fitting~\cite{agresti_categorical_2013} (Appendix~\ref{app:S2}, Table~\ref{S2:tab:N}). The gravity benchmark, its variants without jobs and with distance alone, and the margin-preserving benchmark are the four \textit{fitted benchmarks}. \textit{Augmented benchmarks} add to the gravity benchmark the commuting between the two tracts, their racial and ethnic dissimilarity, or both (Appendix~\ref{app:S2}, Table~\ref{S2:tab:K}).

\textit{Trips out and visitors in.} Zhang and Cheng~\cite{zhang_mobility-based_2025} distinguish three sources of exposure for the residents of a tract: fellow residents in the home tract, the residents of the tracts they visit, and visitors from other tracts (Fig~\ref{fig:schematic}B). We call the second source \textit{trips out} and the third \textit{visitors in}, although the data record time, not trips. Appendix~\ref{app:S2}, Section~\ref{S2:sec:sources-of-exposure}, gives the contribution of each source.

\textit{Departures.} For trips out and visitors in alike, the \textit{departure} from a benchmark is the observed foreign-born share minus the same share under that benchmark (Fig~\ref{fig:schematic}C). For the trips out, the observed share is the measure for time away from home, Eq~(\ref{eq:away}). For the visitors in, it is the foreign-born share of the visitors' home tracts (Appendix~\ref{app:S2}, Section~\ref{S2:sec:sources-of-exposure}). The departures of the trips out are what could tell enclave concentration from native avoidance if the right benchmark were known.

We report the departures as means over the tracts of each type. For enclave tracts, we report them by quartile of tract median household income too. We compare the share of their time away from home that the residents of each type of tract spend in tracts of each type with the same share under the gravity benchmark, with and without jobs. A \textit{shortfall} is the percentage by which an observed share falls below the benchmark share.

\textit{Co-national isolation.} For each of the 15 most common countries of birth, which together hold 71\% of the county's foreign-born residents, we compute the isolation of the people born there, relative to the country's share of the county population (Appendix~\ref{app:S2}, Section~\ref{S2:sec:people-born-in-the-same-country}).

\textit{Assumptions.} The measures assume, with Zhang and Cheng~\cite{zhang_mobility-based_2025}, that residents whose devices are observed move like other residents of their tract (nonselective mobility) and that the people encountered in a tract resemble its residents (nonselective exposure) (see Section~\ref{sec:limitations}).

\subsection{Uncertainty and spatial dependence}\label{sec:uncertainty-and-spatial-dependence}

Nearby tracts are alike, so the 397 tracts are not independent observations.

\textit{Network regressions.} The 95\% credible intervals and Bayes factors defined above treat the effects of different tracts as independent. To allow for spatial dependence, a delete-one-cluster jackknife~\cite{efron_introduction_1993} refits the adjusted and race-adjusted models 40 times, each time without the tracts of one of the 40 clusters of neighboring tracts defined below. The \textit{jackknife interval} is the posterior mean of the full fit plus or minus 2.02 times the jackknife standard error, where 2.02 is the 97.5th percentile of a $t$ distribution with 39 degrees of freedom. The jackknife standard errors of the log odds ratios are 2 to 5 times their posterior standard deviations, and that of the enclave-to-native contrast is 8 times, so the credible intervals are likely too narrow (Appendix~\ref{app:S1}, Table~\ref{S1:tab:I}). The Bayes factors are posterior odds computed under the same independence, so we report them as descriptions of the fits and do not base conclusions on them. The credible intervals describe the 397 tracts as a fixed set, whereas the jackknife treats them as a sample of tracts. Our conclusions take the second view, because we ask whether the association would hold for other tracts like these.

\textit{Gravity models and measures.} The gravity models and our other analyses are not Bayesian. For them, we report 95\% confidence intervals, which we do not abbreviate as CI. Those of the gravity models rest on dyad-robust standard errors~\cite{aronow_cluster-robust_2015}, which allow for the dependence among pairs that share a tract. Regressions over tracts have heteroskedasticity-robust standard errors. A bootstrap over devices with Poisson weights~\cite{hanley_creating_2006}, which treats the 397 tracts as fixed and describes the sampling of devices only, is in Appendix~\ref{app:S2}, Table~\ref{S2:tab:E}. A spatial block bootstrap~\cite{lahiri_resampling_2003} treats the tracts as a sample. Its 95\% percentile intervals are \textit{spatial-bootstrap intervals} (Appendix~\ref{app:S2}, Table~\ref{S2:tab:H}). Each of its 1,000 replicates draws 40 clusters of neighboring tracts with replacement, refits the gravity models and benchmarks, and recomputes the measures over the tracts drawn.

\textit{Clusters.} We group the tracts into the 40 clusters by $k$-means clustering of their coordinates. Forty clusters hold about 10 neighboring tracts each, which keeps nearby tracts together and leaves enough clusters to resample. As a sensitivity analysis, we repeat the bootstrap with 20 and 80 clusters, with 500 replicates each.

\textit{Statistical significance.} The jackknife intervals of the network regressions and the spatial-bootstrap intervals of the gravity models and measures are the \textit{95\% intervals that allow for spatial dependence}. We call an estimate statistically significant at the 5\% level when its 95\% interval excludes zero, or one for a ratio. Where a 95\% interval that allows for spatial dependence is available, we base conclusions on it.

\textit{Census error.} Sampling error in the tract estimates of the ACS inflates measures of segregation~\cite{carrington_measuring_1997}. The gaps that we report are not corrected for it. In sensitivity analyses, we correct the residential gap and the co-national isolation for this error and redraw each tract's populations from their margins of error (Appendix~\ref{app:S2}, Section~\ref{S2:sec:error-of-the-acs-estimates}, and Tables~\ref{S2:tab:F} and \ref{S2:tab:U}).

\subsection{Sensitivity analyses}\label{sec:sensitivity-analyses}

Our answers to the three questions rest on choices for which reasonable alternatives exist. In a \textit{sensitivity analysis}, we repeat an analysis after replacing one choice with an alternative and keep everything else as in the main analysis. Appendix~\ref{app:S2}, Table~\ref{S2:tab:X} lists every sensitivity analysis, with its main setting, the alternatives, the reason for trying them, and the table that reports the results. One alternative changes two settings together: distances between centers of population come with indicators for pairs that cross Lake Washington or need the ferry.

\subsection{Data and code availability}\label{sec:data-and-code-availability}

Our data access agreement does not allow us to share the SafeGraph location data, which other researchers can obtain only from SafeGraph Inc. The Advan Neighborhood Patterns Plus data are licensed, and other researchers can obtain them from Dewey Data~\cite{advan_neighborhood_2025}. The authors had no special access privileges to these data that other researchers would not have. The other data are public (Table~\ref{tab:data} and, for the Social Connectedness Index, Appendix~\ref{app:S2}, Section~\ref{S2:sec:ties-to-countries-of-origin}). The relational strengths between tracts, overall and for each period of the day and week, the typology of tracts, the covariates, the tract-level measures, the aggregate results behind the tables and figures, and the code for every analysis are available from Zenodo at \url{https://doi.org/10.5281/zenodo.25219197}~\cite{marquez_data_2026}. The code is in Python (version 3.10), NumPy (version 2.2), and pandas (version 2.3), and in R for the network regressions. The spatial block bootstrap refits most of the gravity models and benchmarks with the fixest package (version 0.14.2) for R~\cite{berge_efficient_2018}.

\section{Results}\label{sec:results}

\subsection{Tract types and coverage}\label{sec:tract-types-and-coverage}

\begin{figure}[!htbp]
\ifshowfigs\centering\includegraphics[width=\linewidth]{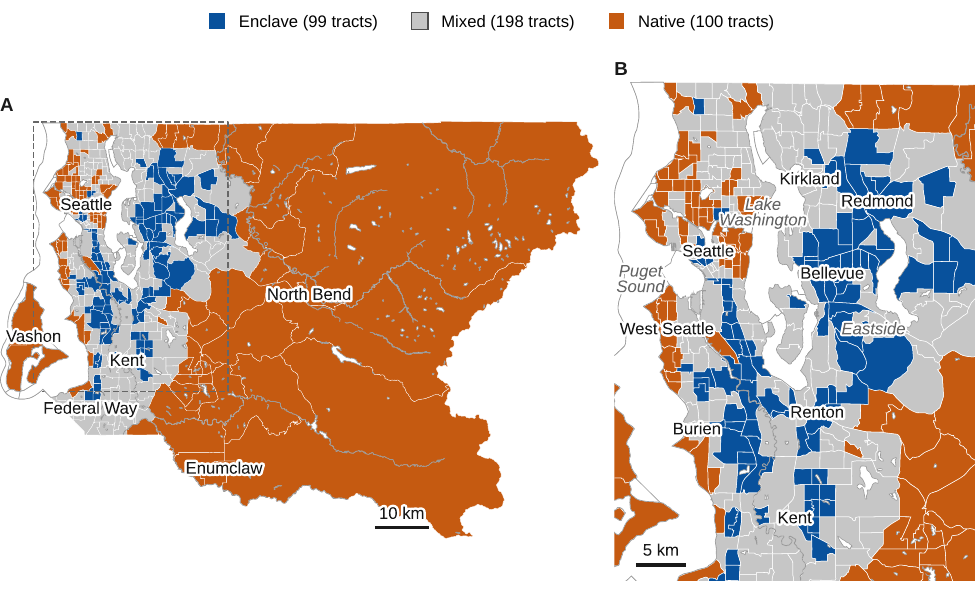}\fi
\caption{\textbf{Tract types in King County.}
Enclave tracts are the top quartile of the foreign-born share of residents (more than 29.8\%), native tracts the bottom quartile (13.4\% or less), and mixed tracts the rest. A: The county, with the area of B dashed. B: Seattle, the inner Eastside, and south King County. Lakes are white, and rivers are gray lines.}
\label{fig:map}
\end{figure}

Enclave tracts tend to be urban and central, concentrated in the cities of Bellevue, Renton, and Seattle (Fig~\ref{fig:map}). Native tracts lie mostly in the easternmost and westernmost parts of the county, which include its rural areas. Enclave tracts typically have more transit service and jobs, higher population density, and lower median household incomes than mixed or native tracts, and they receive the most time from other tracts (in-degree, Table~\ref{tab:desc}).

\begin{table}[!htbp]
\centering
\caption{\textbf{Tract characteristics by type.}
Second to fifth rows: means over the tracts of each type. Last six rows: medians over the tracts of each type, whose distributions are skewed. Out-degree: share of residents' assigned time spent in other populated tracts. In-degree: sum of the relational strengths of all other tracts to the tract. Transit service: transit trips per hour in the weekday evening peak on routes stopping within a quarter mile. Coverage: devices analyzed per 1,000 residents.}
\begin{tabular}{|l|r|r|r|}
\hline
 & \textbf{Enclave} & \textbf{Mixed} & \textbf{Native} \\ \thickhline
Tracts & 99 & 198 & 100 \\ \hline
Foreign-born share (\%) & 38.1 & 21.6 & 9.3 \\ \hline
Non-Hispanic White share (\%) & 40.7 & 60.3 & 79.7 \\ \hline
Out-degree (\%) & 59.8 & 56.1 & 54.1 \\ \hline
In-degree & 0.669 & 0.570 & 0.453 \\ \hline
Land area (km\textsuperscript{2}) & 2.4 & 3.0 & 2.6 \\ \hline
Population density (per km\textsuperscript{2}) & 2,142 & 1,844 & 1,923 \\ \hline
Median household income & \$84,917 & \$93,583 & \$111,898 \\ \hline
Transit service (trips per hour) & 31.3 & 24.4 & 21.6 \\ \hline
Jobs held by county residents & 773 & 579 & 515 \\ \hline
Coverage (devices per 1,000 residents) & 30 & 25 & 23 \\ \hline
\end{tabular}
\label{tab:desc}
\end{table}

The number of devices whose estimated home is in a tract rises with its population, roughly in proportion on average (Appendix~\ref{app:S2}, Fig~\ref{S2:fig:C}). Coverage is somewhat higher in enclave than in native tracts (Table~\ref{tab:desc}). Its association with the foreign-born share is no longer statistically significant at the 5\% level once the median household income, density, and land area of tracts are held fixed (Appendix~\ref{app:S2}, Section~\ref{S2:sec:pings-devices-and-coverage}). Because our measures average over the devices of each tract, these differences do not bias the comparison between tracts if each tract's devices represent its residents (see Section~\ref{sec:limitations}).

Some estimated homes are likely wrong. Of the 51,904 devices with at least one hour of assigned time at night, 46.1\% have their night-time tract as their estimated home tract. The share is 42.7\% for devices with an estimated home in an enclave tract and 53.7\% in a native tract (Appendix~\ref{app:S2}, Section~\ref{S2:sec:estimated-homes-and-night-time-tracts}). We repeat the main analyses for the 23,914 devices whose two tracts agree (see Section~\ref{sec:results-of-the-sensitivity-analyses}).

\subsection{Question 1: Connections between enclave and native tracts}\label{sec:question-1-connections-between-enclave-and-native-tracts}

\begin{figure}[!htb]
\ifshowfigs\centering\includegraphics[width=\linewidth]{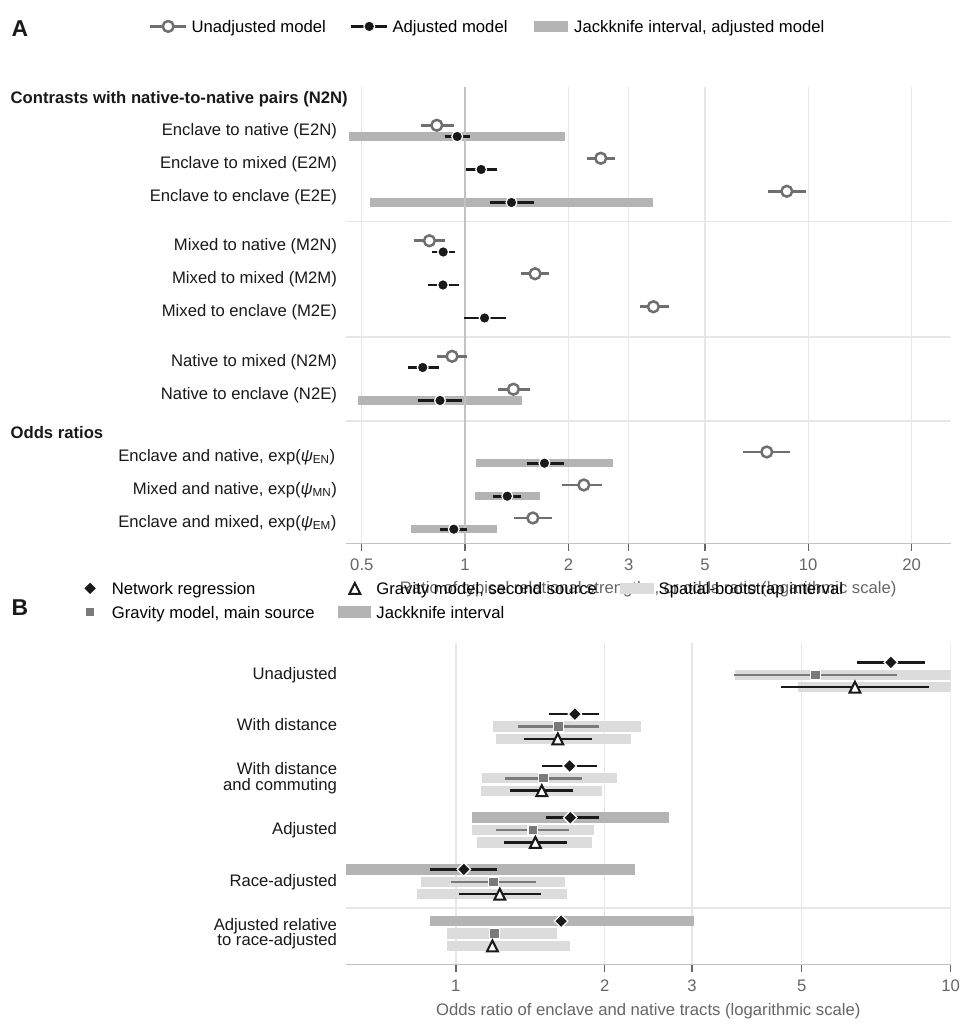}\fi
\caption{\textbf{Connections between types of tracts, before and after controls.}
A: Posterior means and 95\% credible intervals of the contrasts with native-to-native pairs (N2N), Eq~(\ref{eq:contrast}), and of the odds ratios, the exponentials of the log odds ratios of Eq~(\ref{eq:psi}), in the unadjusted model (open circles) and the adjusted model (filled circles), as ratios of typical relational strengths. Gray bands: jackknife 95\% intervals of the adjusted model, for the rows of Appendix~\ref{app:S1}, Table~\ref{S1:tab:I}. B: Odds ratio of enclave and native tracts as controls are added, in the network regressions (diamonds, Appendix~\ref{app:S1}, Table~\ref{S1:tab:C}) and in the gravity models of the main source (squares) and of the second source (triangles, Appendix~\ref{app:S2}, Table~\ref{S2:tab:G}), with 95\% credible or confidence intervals. Gray bands: jackknife 95\% intervals (dark) and spatial-bootstrap 95\% intervals (light, Appendix~\ref{app:S2}, Table~\ref{S2:tab:H}). Last row: the odds ratio of the adjusted model divided by that of the race-adjusted model. The credible and confidence intervals do not allow for spatial dependence. Bands that reach the edge of a panel continue beyond it. Both scales are logarithmic.}
\label{fig:ame}
\end{figure}

Table~\ref{tab:psi} gives the log odds ratio of enclave and native tracts in the main models, with both kinds of interval, and Fig~\ref{fig:ame} displays the contrasts and odds ratios. The credible intervals, confidence intervals, and Bayes factors do not allow for spatial dependence. Wherever a jackknife or spatial-bootstrap interval is available, we give it, and our conclusions rest on it.

\begin{table}[!htbp]
\centering
\caption{\textbf{Log odds ratio of enclave and native tracts, by model.}
Network regressions: posterior means and 95\% credible intervals of $\psi_{\text{EN}}$, with jackknife 95\% intervals (Appendix~\ref{app:S1}, Tables~\ref{S1:tab:C} and \ref{S1:tab:I}). Gravity models: estimates and dyad-robust 95\% confidence intervals of $\psi^{\text{grav}}_{\text{EN}}$, with spatial-bootstrap 95\% intervals for 40 clusters (Appendix~\ref{app:S2}, Tables~\ref{S2:tab:G} and \ref{S2:tab:H}). Reduction: the estimate of the adjusted model minus that of the race-adjusted model. The intervals of the last column allow for spatial dependence, and our conclusions rest on them. --: not available. Fig~\ref{fig:ame}B shows the other gravity models of the second source (Appendix~\ref{app:S2}, Table~\ref{S2:tab:H}). In the network regressions, $B_{1,0} > 100$ (decisive evidence) for $H_1: \psi_{\text{EN}} > 0$ in every model but the race-adjusted model, where it is 2.10, not worth more than a bare mention (Appendix~\ref{app:S1}, Tables~\ref{S1:tab:B} and \ref{S1:tab:C}). All network regressions: 157,212 ordered pairs of tracts, of which 45,238 are censored (relational strength below $10^{-6}$).}
\small
\begin{tabular}{|>{\raggedright\arraybackslash}p{2.35in}|>{\centering\arraybackslash}p{0.6in}|>{\centering\arraybackslash}p{1.35in}|>{\centering\arraybackslash}p{1.45in}|}
\hline
\textbf{Model} & \textbf{Estimate} & \textbf{95\% credible or confidence interval} & \textbf{Jackknife or spatial-bootstrap interval} \\ \thickhline
\multicolumn{4}{|l|}{\textbf{Network regressions}} \\ \hline
Unadjusted model & 2.02 & [1.86, 2.18] & -- \\ \hline
With distance & 0.55 & [0.43, 0.67] & -- \\ \hline
With distance and commuting & 0.53 & [0.40, 0.66] & -- \\ \hline
Adjusted model & 0.53 & [0.42, 0.67] & 0.07 to 0.99 \\ \hline
Race-adjusted model & 0.04 & [$-$0.12, 0.19] & $-$0.76 to 0.83 \\ \hline
Reduction by the dissimilarity & 0.49 & -- & $-$0.12 to 1.11 \\ \hline
\multicolumn{4}{|l|}{\textbf{Gravity models, main source}} \\ \hline
Unadjusted gravity model & 1.67 & 1.29 to 2.05 & 1.30 to 3.12 \\ \hline
Gravity model with distance & 0.48 & 0.29 to 0.67 & 0.17 to 0.86 \\ \hline
Gravity model with distance and commuting & 0.41 & 0.23 to 0.59 & 0.12 to 0.75 \\ \hline
Adjusted gravity model & 0.36 & 0.19 to 0.53 & 0.07 to 0.64 \\ \hline
Race-adjusted gravity model & 0.18 & $-$0.02 to 0.38 & $-$0.16 to 0.51 \\ \hline
Reduction by the dissimilarity & 0.18 & -- & $-$0.04 to 0.47 \\ \hline
\multicolumn{4}{|l|}{\textbf{Gravity models, second source}} \\ \hline
Adjusted gravity model & 0.37 & 0.22 to 0.52 & 0.10 to 0.63 \\ \hline
Race-adjusted gravity model & 0.20 & 0.01 to 0.40 & $-$0.18 to 0.52 \\ \hline
Reduction by the dissimilarity & 0.17 & -- & $-$0.04 to 0.53 \\ \hline
\end{tabular}
\label{tab:psi}
\end{table}

\textit{Log odds ratio.} Relative to what the sending and receiving levels of the two types imply, connections between enclave and native tracts are weaker than connections within each type (Table~\ref{tab:psi}). In the unadjusted model, the posterior mean of the log odds ratio is $\psi_{\text{EN}} = 2.02$, an odds ratio of 7.6 (95\% CI [6.5, 8.9], computed before rounding). In the adjusted model, it is 0.53 (95\% CI [0.42, 0.67], jackknife interval 0.07 to 0.99), an odds ratio of 1.7 (95\% CI [1.5, 1.9], jackknife interval 1.07 to 2.7, computed before rounding). The geometric mean of the typical relational strengths of the two kinds of pairs within types is then about 1.3 times that of the two kinds of pairs between types. Under independent tract effects, the evidence for $H_1: \psi_{\text{EN}} > 0$ is decisive in both models ($B_{1,0} > 100$). Our conclusion rests on the jackknife interval, whose lower limit is close to zero.

\textit{Role of the controls.} Holding the controls fixed reduces the log odds ratio by 74\% (Table~\ref{tab:psi}). Entered first, distance accounts for almost all of this reduction, although commuting, which declines with distance, would take part of it if it were entered first. The characteristics of destinations leave the log odds ratio unchanged, because they shift only the receiving levels.

\begin{figure}[!htbp]
\ifshowfigs\centering\includegraphics[width=\linewidth]{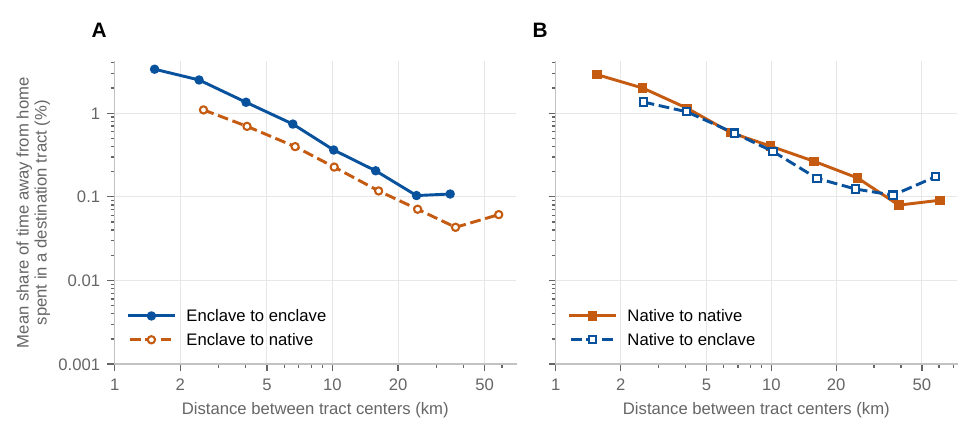}\fi
\caption{\textbf{Time away from home against distance, by type of origin and destination.}
Mean over ordered pairs of tracts of the share of their time away from home that the residents of the origin spend in the destination, by the distance between the geographic centers of tracts (logarithmic scales). A: Residents of enclave tracts, in enclave tracts (solid) and in native tracts (dashed). B: Residents of native tracts, in native tracts (solid) and in enclave tracts (dashed). Points are means over the pairs in each of ten distance classes, plotted at their mean distance. Classes with fewer than 50 pairs are not shown. The means are descriptive and hold nothing fixed but distance.}
\label{fig:distance}
\end{figure}

Fig~\ref{fig:distance} displays the data behind this reduction, without any model. The share of their time away from home that residents spend in a destination tract falls steeply with distance, and few pairs of an enclave and a native tract lie within a few kilometers of each other. At every distance, residents of enclave tracts spend a larger share of this time in an enclave tract than in a native tract. For residents of native tracts, the two shares are closer.

\textit{Gravity models.} The log odds ratio of enclave and native tracts is positive in every gravity model without the racial and ethnic dissimilarity, and the spatial-bootstrap intervals of all four estimates exclude zero (Table~\ref{tab:psi}). It is 1.67 in the unadjusted gravity model and 0.36 in the adjusted gravity model (spatial-bootstrap interval 0.07 to 0.64), a geometric-mean ratio of about 1.2.

\textit{Mixed tracts.} In the adjusted model, connections between mixed and native tracts are weaker than connections within each type ($\psi_{\text{MN}} = 0.28$, jackknife interval 0.07 to 0.50). Connections between enclave and mixed tracts are not ($\psi_{\text{EM}} = -0.08$, jackknife interval $-$0.36 to 0.21, Appendix~\ref{app:S1}, Table~\ref{S1:tab:I}). In the adjusted gravity model, the two log odds ratios are 0.21 (95\% confidence interval 0.09 to 0.34) and 0.05 ($-$0.06 to 0.16, Appendix~\ref{app:S2}, Table~\ref{S2:tab:G}). In point estimates, the divide lies between native tracts and the others, although the jackknife intervals of the two log odds ratios overlap.

\textit{Directional contrasts.} The contrasts of enclave-to-native and native-to-enclave pairs do not show which direction of travel produces the weaker connections (Fig~\ref{fig:ame}A and Appendix~\ref{app:S1}, Tables~\ref{S1:tab:I} and \ref{S1:tab:L}). In the adjusted model, the enclave-to-native contrast is $-0.05$ (jackknife interval $-$0.78 to 0.67) and the native-to-enclave contrast is $-0.17$ ($-$0.72 to 0.38), so neither is statistically significant at the 5\% level once spatial dependence is allowed for. Under independent tract effects only, the Bayes factors of $H_1: \delta_{\text{E2N}} < 0$ and $H_1: \delta_{\text{N2E}} < 0$ are 8.18 and 99, substantial and strong evidence (Appendix~\ref{app:S1}, Table~\ref{S1:tab:L}). The sign of the native-to-enclave contrast depends on which characteristics of destinations are held fixed, and both contrasts change with the censoring floor (Appendix~\ref{app:S1}, Tables~\ref{S1:tab:C} and \ref{S1:tab:F}). The posterior mean of the cyclic asymmetry is 0.00 (95\% CI [$-0.02$, 0.02], jackknife interval $-$0.04 to 0.04), so the association between the types of origin and destination tracts is nearly the same in the two directions of travel.

\textit{Coefficients of the controls.} The controls have their expected signs (Appendix~\ref{app:S1}, Tables~\ref{S1:tab:A} and \ref{S1:tab:C}). Relational strengths decline with distance, rise with commuting and with transit service at the destination, and fall with its median household income, although the 95\% CI of the coefficient of income includes zero in the adjusted model (posterior mean $-0.12$, 95\% CI [$-0.26$, 0.02]). Characteristics of the destination cannot change the log odds ratios, so these models cannot show whether transit links between tracts bear on the weaker connections.

The answer to Question~\ref{q:1} is yes in both kinds of model with distance and commuting held fixed. The difference is statistically significant at the 5\% level with 95\% intervals that allow for spatial dependence, although the lower limits of these intervals are close to zero.

\subsection{Question 2: Racial and ethnic composition}\label{sec:question-2-racial-and-ethnic-composition}

\textit{Main estimates.} In point estimates, holding the racial and ethnic dissimilarity of the two tracts fixed reduces the log odds ratio of enclave and native tracts. The reduction is nearly complete in the network regression and about half in the gravity models (Table~\ref{tab:psi} and Fig~\ref{fig:ame}B). In the race-adjusted model, the posterior mean of $\psi_{\text{EN}}$ falls from 0.53 to 0.04 (jackknife interval $-$0.76 to 0.83), and the coefficient of the dissimilarity is $-0.15$ (95\% CI [$-0.18$, $-0.13$], jackknife interval $-$0.34 to 0.04). In the race-adjusted gravity model, the log odds ratio is half that of the adjusted gravity model, 0.18 against 0.36, and in the second source it falls from 0.37 to 0.20. In both sources, the spatial-bootstrap interval of the race-adjusted gravity model includes zero. The two kinds of model differ less than these estimates suggest: with the controls of the gravity models, the network regression's log odds ratio falls by about half, from 0.41 to 0.20 (Appendix~\ref{app:S1}, Table~\ref{S1:tab:F}).

\textit{Size of the reduction.} With the jackknife and with the spatial block bootstrap of 40 clusters, the reduction is not statistically significant at the 5\% level (Table~\ref{tab:psi}). It is 0.49 in the network regression (jackknife interval $-$0.12 to 1.11), 0.18 in the gravity models of the main source (spatial-bootstrap interval $-$0.04 to 0.47), and 0.17 in the second source ($-$0.04 to 0.53). The result depends on the number of clusters: in the main source, the interval of the reduction is $-$0.05 to 0.50 with 20 clusters and 0.01 to 0.49 with 80 (Appendix~\ref{app:S2}, Table~\ref{S2:tab:H}). Across our other fits, the reduction ranges from about a third to all of the log odds ratio or more (see Section~\ref{sec:results-of-the-sensitivity-analyses}).

\textit{Deciles.} With the top and bottom deciles of the foreign-born share in place of the quartiles, the reduction is statistically significant at the 5\% level, but its interval excludes zero by a small margin. The log odds ratio of the adjusted gravity model is then 0.75 (spatial-bootstrap interval 0.12 to 1.41), and the dissimilarity reduces it by 0.29 (0.02 to 0.65), leaving 0.46 ($-$0.19 to 1.14, Appendix~\ref{app:S2}, Table~\ref{S2:tab:P}). We do not read this as a different answer, because in the gravity models the lower limit of the reduction stays within a few hundredths of zero for quartiles and deciles and for 20, 40, and 80 clusters.

\begin{figure}[!htbp]
\ifshowfigs\centering\includegraphics[width=3.6in]{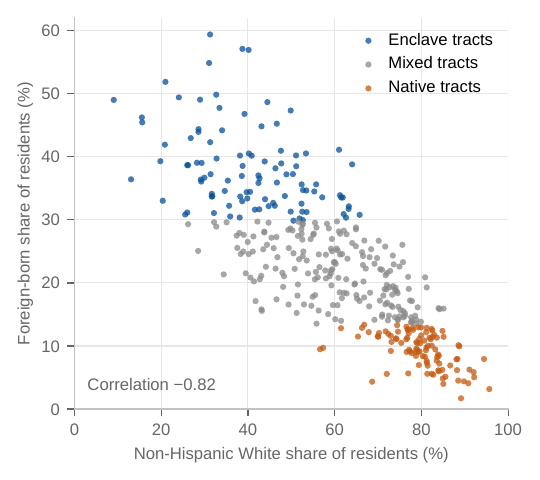}\fi
\caption{\textbf{Nativity and racial and ethnic composition of tracts.}
Foreign-born share against non-Hispanic White share of the residents of each of the 397 populated tracts (2015--2019 ACS), by type of tract.}
\label{fig:natrace}
\end{figure}

\textit{Nativity and race together.} The foreign-born share of a tract correlates at $-$0.82 with its non-Hispanic White share (2015--2019 ACS, 397 tracts, Fig~\ref{fig:natrace}). Almost no tract combines a high foreign-born share with a high non-Hispanic White share, so the data hold little information to separate the two. In the joint model of nativity and race, with spatial-bootstrap intervals, the data do not determine the coefficients of the two covariates separately, because their estimates are strongly negatively correlated across replicates. The coefficient of the foreign-born difference is $-$0.029 per standard deviation (spatial-bootstrap interval $-$0.088 to 0.057), and that of the dissimilarity is $-$0.053 ($-$0.158 to 0.029). Neither is statistically significant at the 5\% level on its own, but their sum, $-$0.081 before rounding, is ($-$0.135 to $-$0.024, Appendix~\ref{app:S2}, Table~\ref{S2:tab:H}).

The answer to Question~\ref{q:2} is that these data do not determine how much of the difference remains. In point estimates, the dissimilarity removes a third to all of it. With 95\% intervals that allow for spatial dependence, however, the comparison of enclave and native tracts cannot show how much of it racial and ethnic composition accounts for, or whether any of it remains. What the data do determine is the joint association: tracts that differ in nativity and in racial and ethnic composition are less connected.

\subsection{Question 3: Exposure and isolation in activity space}\label{sec:question-3-exposure-and-isolation-in-activity-space}

\begin{figure}[!htbp]
\ifshowfigs\centering\includegraphics[width=\linewidth]{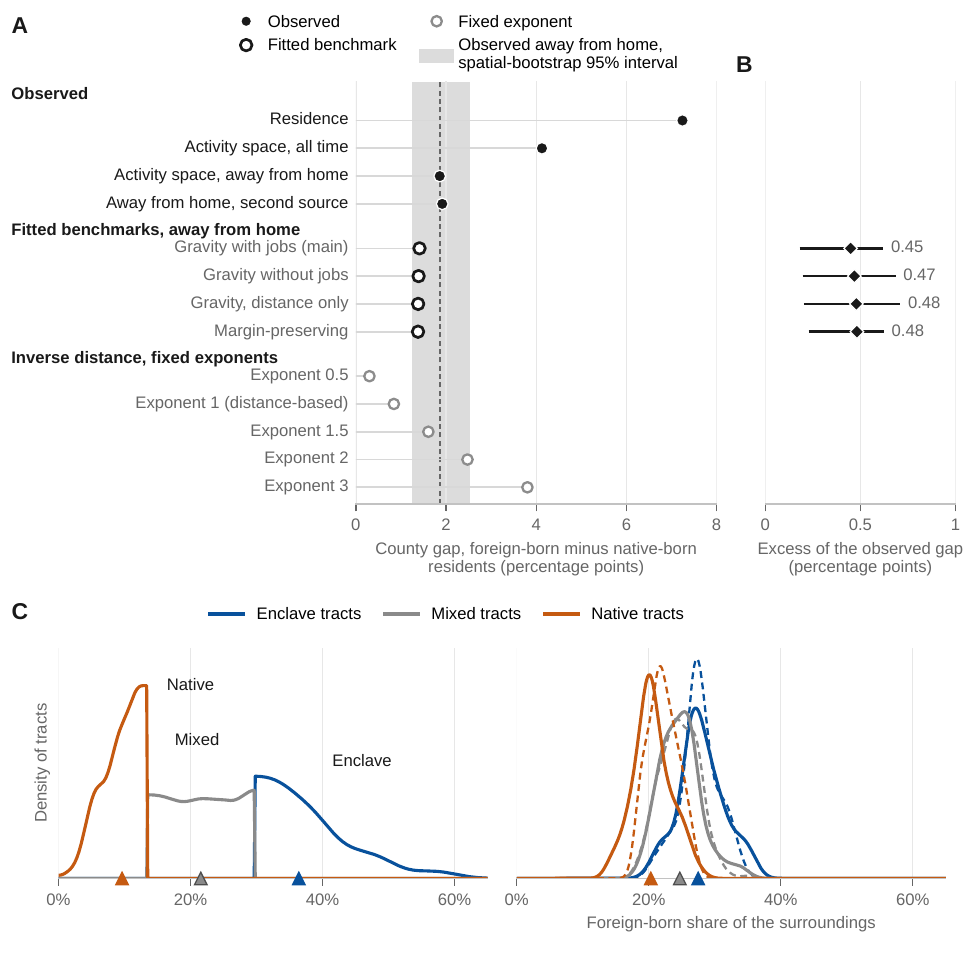}\fi
\caption{\textbf{Foreign-born share of residents' surroundings, observed and under benchmarks.}
A: County gap (isolation of the foreign-born minus exposure of the native-born) by measure, observed and under the benchmarks of time away from home: the four fitted benchmarks and inverse-distance weights with fixed exponents (exponent 1 is the distance-based benchmark of Zhang and Cheng~\cite{zhang_mobility-based_2025}, Table~\ref{tab:exposure} and Appendix~\ref{app:S2}, Table~\ref{S2:tab:K}). Second source: Neighborhood Patterns Plus. Dashed line and gray band: observed gap away from home and its spatial-bootstrap 95\% interval (Appendix~\ref{app:S2}, Table~\ref{S2:tab:H}). B: Excess of the observed gap away from home over each fitted benchmark, with spatial-bootstrap 95\% intervals (Appendix~\ref{app:S2}, Tables~\ref{S2:tab:H} and \ref{S2:tab:N}). The excess is computed within each bootstrap replicate, so its interval can exclude zero although the benchmark gaps in A lie within the band of the observed gap. C: Distributions across tracts of the foreign-born share of residents' surroundings by residence (left) and away from home (right, solid), with the gravity benchmark (right, dashed). Triangles: medians of the solid curves. The distributions by residence end at the cut-offs between the types of tracts.}
\label{fig:exposure}
\end{figure}

\textit{Observed gaps.} By residence, the average foreign-born resident lives in a tract whose residents are 28.7\% foreign-born, and the average native-born resident in one whose residents are 21.4\% foreign-born (Table~\ref{tab:exposure}). The residential gap is 7.24 percentage points (Fig~\ref{fig:exposure}A). Away from home, the places that residents of their tracts visit are 26.1\% and 24.2\% foreign-born. The gap away from home is 1.86 points (spatial-bootstrap interval 1.25 to 2.52, Appendix~\ref{app:S2}, Table~\ref{S2:tab:H}), 26\% of the residential gap. Over all time, home tract included, the county gap is 57\% of the residential gap. It approaches the residential gap as the share of time in the home tract rises (Appendix~\ref{app:S2}, Table~\ref{S2:tab:D}), a share that these data understate (see Section~\ref{sec:limitations}).

\begin{table}[!htbp]
\centering
\small
\setlength{\tabcolsep}{3.2pt}
\caption{\textbf{Foreign-born share of residents' surroundings (\%), by measure.}
Mean over tracts: by tract type, with E$-$N the difference between enclave and native tracts, computed before rounding. County: foreign-born share of the surroundings of the average foreign-born resident (isolation) and of the average native-born resident (exposure). Gap: their difference in percentage points, computed before rounding. Relative gap: the gap divided by the residential gap. Observed measures: Eqs~(\ref{eq:res}), (\ref{eq:act}), and (\ref{eq:away}), and the away-from-home measure from the second mobility source, Neighborhood Patterns Plus (2019). Benchmarks for time away from home: Eqs~(\ref{eq:dist}) and (\ref{eq:grav}), and the margin-preserving benchmark. Bootstrap intervals over devices: Appendix~\ref{app:S2}, Table~\ref{S2:tab:E}. Spatial-bootstrap intervals: Appendix~\ref{app:S2}, Tables~\ref{S2:tab:H} and \ref{S2:tab:T}. County foreign-born share: 23.1\%.}
\begin{tabular}{|>{\raggedright\arraybackslash}p{1.7in}|r|r|r|r|>{\centering\arraybackslash}p{0.52in}|>{\centering\arraybackslash}p{0.52in}|r|>{\centering\arraybackslash}p{0.52in}|}
\hline
 & \multicolumn{4}{c|}{\textbf{Mean over tracts}} & \multicolumn{4}{c|}{\textbf{County}} \\ \hline
\textbf{Measure} & \textbf{Enclave} & \textbf{Mixed} & \textbf{Native} & \textbf{E$-$N} & \textbf{Foreign-born} & \textbf{Native-born} & \textbf{Gap} & \textbf{Relative gap} \\ \thickhline
\multicolumn{9}{|l|}{\textit{Observed}} \\ \hline
Residence & 38.1 & 21.6 & 9.3 & 28.7 & 28.7 & 21.4 & 7.24 & 1.00 \\ \hline
Activity space, all time & 31.9 & 23.3 & 15.4 & 16.5 & 26.9 & 22.8 & 4.13 & 0.57 \\ \hline
Activity space, away from home & 28.0 & 24.8 & 20.5 & 7.5 & 26.1 & 24.2 & 1.86 & 0.26 \\ \hline
Away from home, second source & 28.6 & 25.4 & 21.0 & 7.7 & 26.7 & 24.8 & 1.92 & 0.26 \\ \hline
\multicolumn{9}{|l|}{\textit{Benchmarks for time away from home}} \\ \hline
Distance-based benchmark & 25.4 & 23.6 & 22.0 & 3.4 & 24.3 & 23.5 & 0.84 & 0.12 \\ \hline
Gravity benchmark & 27.7 & 24.7 & 22.2 & 5.5 & 25.9 & 24.5 & 1.41 & 0.19 \\ \hline
Margin-preserving benchmark & 27.2 & 24.6 & 21.7 & 5.5 & 25.6 & 24.3 & 1.38 & 0.19 \\ \hline
\end{tabular}
\label{tab:exposure}
\end{table}

\textit{Excess over the fitted benchmarks.} The gap away from home exceeds the gap under the gravity benchmark by 0.45 percentage points (spatial-bootstrap interval 0.18 to 0.62, Fig~\ref{fig:exposure}B and Table~\ref{tab:excess}). Gravity benchmarks without jobs, with distance alone, or with a decline with distance that differs by the population density of the origin tract leave nearly the same excess. The margin-preserving benchmark leaves an excess of 0.48 points (0.23 to 0.62, Fig~\ref{fig:exposure}B and Appendix~\ref{app:S2}, Tables~\ref{S2:tab:H} and \ref{S2:tab:N}). In point estimates, the gap away from home is about a third larger than the gap under each of the four fitted benchmarks. The excess over the gravity benchmark is about 6\% of the residential gap.

\begin{table}[!htbp]
\centering
\caption{\textbf{Gap away from home and its excess over the benchmarks.}
Estimates in percentage points, with spatial-bootstrap 95\% intervals for 40 clusters (1,000 replicates) and, as sensitivity analyses, for 20 and 80 clusters (500 replicates each) (Appendix~\ref{app:S2}, Table~\ref{S2:tab:H}). Excess: the gap away from home minus the county gap under the benchmark. Straight-line distances are between the geographic centers of tracts. Centers of population, lake and ferry: straight-line distances between centers of population, with indicators for pairs that cross Lake Washington or need the ferry.}
\small
\begin{tabular}{|>{\raggedright\arraybackslash}p{2.6in}|c|c|c|c|}
\hline
\textbf{Quantity} & \textbf{Estimate} & \textbf{40 clusters} & \textbf{20 clusters} & \textbf{80 clusters} \\ \thickhline
Gap away from home & 1.86 & 1.25 to 2.52 & 1.08 to 2.60 & 1.36 to 2.41 \\ \hline
\multicolumn{5}{|l|}{\textbf{Excess over the gravity benchmark}} \\ \hline
Straight-line distances & 0.45 & 0.18 to 0.62 & 0.13 to 0.66 & 0.23 to 0.63 \\ \hline
Distances along roads & 0.35 & 0.09 to 0.52 & 0.04 to 0.52 & 0.14 to 0.52 \\ \hline
Centers of population, lake and ferry & 0.31 & 0.06 to 0.47 & $-$0.01 to 0.49 & 0.09 to 0.50 \\ \hline
\multicolumn{5}{|l|}{\textbf{Excess over the margin-preserving benchmark}} \\ \hline
Straight-line distances & 0.48 & 0.23 to 0.62 & 0.15 to 0.63 & 0.26 to 0.63 \\ \hline
Distances along roads & 0.37 & 0.13 to 0.51 & 0.06 to 0.50 & 0.16 to 0.51 \\ \hline
Centers of population, lake and ferry & 0.36 & 0.14 to 0.51 & 0.09 to 0.49 & 0.14 to 0.51 \\ \hline
\multicolumn{5}{|l|}{\textbf{Excess over the augmented benchmarks}} \\ \hline
With commuting & 0.29 & 0.06 to 0.46 & $-$0.04 to 0.48 & 0.09 to 0.46 \\ \hline
With racial and ethnic dissimilarity & 0.33 & 0.03 to 0.58 & $-$0.05 to 0.58 & 0.01 to 0.59 \\ \hline
With commuting and dissimilarity & 0.23 & $-$0.05 to 0.49 & $-$0.16 to 0.50 & $-$0.06 to 0.50 \\ \hline
\end{tabular}
\label{tab:excess}
\end{table}

\textit{Measures of distance.} Straight-line distances ignore barriers to travel, such as Lake Washington and Puget Sound. With distances along roads, the excess over the gravity benchmark is 0.35 percentage points, about a quarter of the benchmark gap. With distances between centers of population and indicators for pairs that cross the lake or need the ferry, it is 0.31 points, about a fifth. Both spatial-bootstrap intervals exclude zero with 40 clusters, and that of the second includes zero with 20 clusters (Table~\ref{tab:excess}).

\textit{Augmented and fixed-exponent benchmarks.} The augmented benchmarks reduce the excess to 0.29 percentage points with commuting, 0.33 with the racial and ethnic dissimilarity, and 0.23 with both, and the spatial-bootstrap interval of the last includes zero (Table~\ref{tab:excess}). The excess depends more on how steeply a benchmark's time declines with distance than on which fitted benchmark is chosen. With fixed exponents of distance, the benchmark gap is well below the gap away from home with inverse-distance weights and above it with inverse-square weights (Fig~\ref{fig:exposure}A and Appendix~\ref{app:S2}, Tables~\ref{S2:tab:K} and \ref{S2:tab:O}).

\textit{Variation across tracts.} Away from home, the foreign-born share of residents' surroundings varies far less across tracts than by residence (Fig~\ref{fig:exposure}C), and its departures from the gravity benchmark are small in most tracts (Appendix~\ref{app:S2}, Fig~\ref{S2:fig:D}).

\begin{figure}[!htbp]
\ifshowfigs\centering\includegraphics[width=\linewidth]{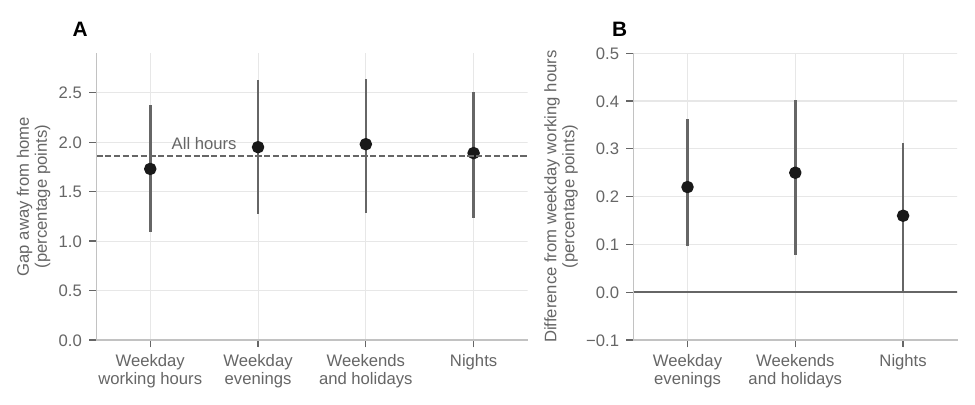}\fi
\caption{\textbf{Gap away from home by period of the day and week.}
A: Gap away from home in each period, with spatial-bootstrap 95\% intervals. Dashed line: the gap over all hours. B: Difference between the gap in each period and the gap during weekday working hours, computed within each bootstrap replicate, with spatial-bootstrap 95\% intervals (Appendix~\ref{app:S2}, Table~\ref{S2:tab:T}).}
\label{fig:periods}
\end{figure}

\textit{Time of day and week.} The gap away from home is smaller during weekday working hours than in the evenings and on weekends (Fig~\ref{fig:periods} and Appendix~\ref{app:S2}, Table~\ref{S2:tab:T}). It is 0.25 percentage points larger on weekends than during working hours (spatial-bootstrap interval 0.08 to 0.40) and 0.22 points larger in the evenings (0.10 to 0.36). At night, it is 0.16 points larger, and the interval of this difference reaches zero (0.00 to 0.31). The comparison holds for the devices with an hour of assigned time in every period and without the weeks of Thanksgiving and from Christmas to New Year. In the gravity model with distance, however, the difference in the log odds ratio of enclave and native tracts between working hours and weekends is not statistically significant at the 5\% level.

The answer to Question~\ref{q:3} is that about a quarter of the residential gap remains in the places that the residents of a tract visit away from home. In point estimates, this gap is a fifth to a third larger than the gravity benchmark predicts, depending on how distance is measured. The excess is statistically significant at the 5\% level with 40 clusters, and it amounts to about 6\% of the residential gap. It is not statistically significant at the 5\% level under the benchmark augmented with both commuting and the dissimilarity, and its sign depends on how steeply a benchmark's time declines with distance. The gap is smaller during weekday working hours than in the evenings and on weekends.

\subsection{Enclave concentration or native avoidance}\label{sec:enclave-concentration-or-native-avoidance}

The contrasts and the log odds ratio of the network regression cannot tell enclave concentration from native avoidance, because the two accounts predict the same contrasts and the same log odds ratio. What remains is the comparison of the trips out with the benchmarks.

\begin{figure}[!htbp]
\ifshowfigs\centering\includegraphics[width=\linewidth]{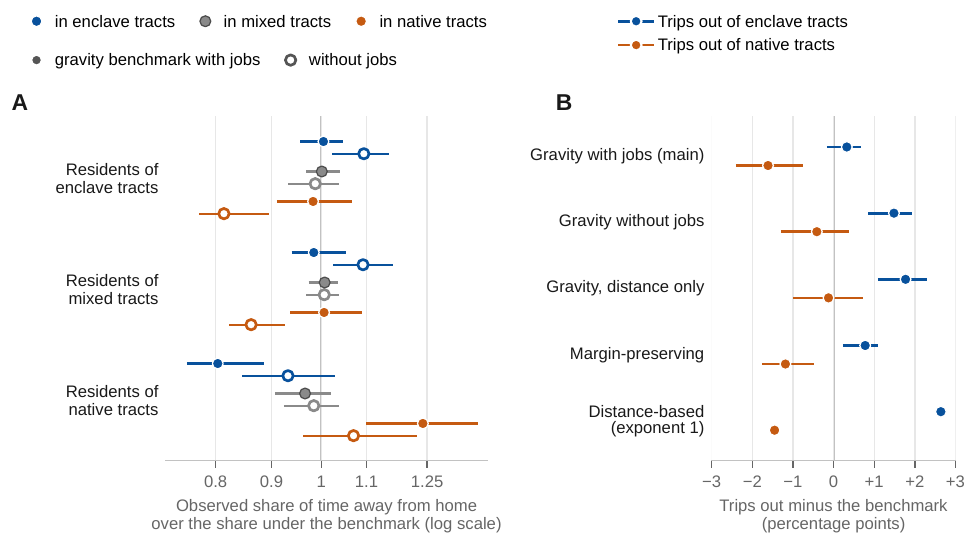}\fi
\caption{\textbf{Time away from home relative to benchmarks, by type of home tract.}
A: Mean over the tracts of each type of the observed share of residents' time away from home spent in enclave, mixed, and native tracts, divided by the mean of the same share under the gravity benchmark with jobs (filled circles) and without jobs (open circles) (logarithmic scale, Appendix~\ref{app:S2}, Table~\ref{S2:tab:M}). Horizontal lines: spatial-bootstrap 95\% intervals for 40 clusters. B: Departure of the trips out of enclave and native tracts, the foreign-born share of the tracts their residents visit minus the same share under each benchmark (percentage points), with spatial-bootstrap 95\% intervals for the fitted benchmarks (Appendix~\ref{app:S2}, Tables~\ref{S2:tab:H}, \ref{S2:tab:L}, and \ref{S2:tab:N}). Distance-based: inverse-distance weights with exponent 1.}
\label{fig:trips}
\end{figure}

\textit{Where time away from home is spent.} Under the gravity benchmark, the time of residents of native tracts differs most from the prediction (Fig~\ref{fig:trips}A). Residents of native tracts spend 19.7\% of their time away from home in enclave tracts, against 24.5\% under the benchmark, a shortfall of 20\% (spatial-bootstrap interval 11\% to 25\%, Appendix~\ref{app:S2}, Tables~\ref{S2:tab:H} and \ref{S2:tab:M}). Residents of enclave tracts spend 12.4\% of this time in native tracts, against 12.7\% under the benchmark. For residents of enclave and of mixed tracts, the intervals of the ratios of observed to predicted time include one in every type of tract (Appendix~\ref{app:S2}, Table~\ref{S2:tab:M}). Without jobs in the benchmark, the shortfall moves to the time that residents of enclave tracts spend in native tracts.

\textit{Departures of the trips out.} Under the gravity benchmark, the departure of the trips out is 0.3 percentage points for enclave tracts (Fig~\ref{fig:trips}B, spatial-bootstrap interval $-$0.2 to 0.7). For native tracts, it is $-$1.6 points, computed before rounding ($-$2.4 to $-$0.7, Appendix~\ref{app:S2}, Table~\ref{S2:tab:H}).

Part of the departure of native tracts could reflect how far their residents travel. It is nearly the same, however, under a gravity benchmark whose decline with distance differs by the population density of the origin tract, and it is $-$1.3 percentage points with distances along roads ($-$2.0 to $-$0.6, Appendix~\ref{app:S2}, Tables~\ref{S2:tab:H}, \ref{S2:tab:J}, and \ref{S2:tab:K}).

\textit{Other fitted benchmarks.} Dropping jobs from the gravity benchmark allocates less of the predicted time to enclave tracts, which have more jobs. Under the benchmarks without jobs or with distance alone, the trips out of most enclave tracts are more foreign-born than predicted, and those of native tracts are close to the benchmark (Fig~\ref{fig:trips}B and Appendix~\ref{app:S2}, Tables~\ref{S2:tab:H}, \ref{S2:tab:L}, and \ref{S2:tab:M}). Under the margin-preserving benchmark, the departure is $-$1.2 percentage points for native tracts (spatial-bootstrap interval $-$1.8 to $-$0.5) and 0.8 points for enclave tracts (0.2 to 1.1, Appendix~\ref{app:S2}, Tables~\ref{S2:tab:H} and \ref{S2:tab:N}).

\textit{What the data can show.} Under each of the four fitted benchmarks, the departure of the trips out of enclave tracts exceeds that of native tracts by 1.9 to 2.0 percentage points, and every spatial-bootstrap interval of this difference excludes zero (Appendix~\ref{app:S2}, Table~\ref{S2:tab:H}). Like the log odds ratio, this difference does not depend on which group produces it. The benchmarks change only how it splits between the two types of tracts, so our data cannot tell enclave concentration from native avoidance.

The two accounts concern where the residents of a tract go, so only the trips out bear on them. The visitors in combine the trips out of all other tracts. Appendix~\ref{app:S2} reports the departures of the visitors in and the sources of exposure (Tables~\ref{S2:tab:L} and \ref{S2:tab:S} and Fig~\ref{S2:fig:F}).

\subsection{Additional analyses}\label{sec:additional-analyses}

\textit{How widely residents range.} Enclave tracts have the highest out-degree, 5.7 percentage points above that of native tracts (95\% confidence interval 2.7 to 8.6, Appendix~\ref{app:S2}, Section~\ref{S2:sec:estimated-homes-and-night-time-tracts}). With the logarithms of land area and coverage held fixed, the difference is 1.9 points and not statistically significant at the 5\% level (spatial-bootstrap interval $-$0.4 to 5.0, Appendix~\ref{app:S2}, Table~\ref{S2:tab:H}). For the devices whose estimated home is their night-time tract, residents of enclave and native tracts spend similar shares of their time outside their home tract (Appendix~\ref{app:S2}, Table~\ref{S2:tab:A}). The individual activity spaces of residents of enclave tracts are no smaller than those of residents of native tracts, and at level 95 they are larger (rate ratio 1.09, 95\% confidence interval 1.01 to 1.18, Appendix~\ref{app:S2}, Table~\ref{S2:tab:W}). With land area held fixed, the association of density with the out-degree is not statistically significant at the 5\% level ($-$2.0 points per standard deviation, 95\% confidence interval $-$5.8 to 1.7). By these measures, the data do not show whether residents of enclave tracts are more or less mobile than residents of native tracts.

\textit{Origin groups.} The comparison of enclave and native tracts does not show the segregation of particular origin groups (Appendix~\ref{app:S2}, Fig~\ref{S2:fig:G} and Table~\ref{S2:tab:U}). For the 15 most common countries of birth, co-national isolation by residence ranges from 1.7 (Canada) to 14.1 (Somalia) times the country's share of the county population. Away from home, it falls to between 1.1 and 2.9 times, close to what the gravity benchmark predicts. People born in any one country are a small minority of the residents of their tracts, so these measures away from home describe mostly where their neighbors spend time. Appendix~\ref{app:S2}, Section~\ref{S2:sec:ties-to-countries-of-origin}, relates the types of tracts to Facebook friendships with residents' countries of origin, from Meta's public Social Connectedness Index.

\textit{Higher-income enclave tracts.} The departure of the trips out of enclave tracts from the gravity benchmark is statistically significant at the 5\% level only in the highest quartile of tract median household income. There it is 1.2 percentage points (spatial-bootstrap interval 0.03 to 2.18, Appendix~\ref{app:S2}, Fig~\ref{S2:fig:F} and Table~\ref{S2:tab:H}). Of the 22 enclave tracts in this quartile, 21 lie east of Lake Washington, on the Eastside, and straight-line distances cross the lake. With distances along roads in the gravity benchmark, the departure falls to 1.0 point, and its interval includes zero ($-$0.4 to 2.2). The result is not stable across measures of distance and rests on few tracts.

\subsection{Results of the sensitivity analyses}\label{sec:results-of-the-sensitivity-analyses}

Appendix~\ref{app:S2}, Table~\ref{S2:tab:X} lists the sensitivity analyses, and Appendix~\ref{app:S1} and Appendix~\ref{app:S2} report them. They leave the answers to the three questions unchanged. This subsection summarizes them and gives the results that qualify a conclusion.

\textit{Question 1.} Four chains of each of the unadjusted, adjusted, and race-adjusted models give posterior means of the log odds ratios that differ by at most 0.01 (Appendix~\ref{app:S1}, Table~\ref{S1:tab:D}). In refits of the adjusted model with other censoring floors, gap thresholds, distance terms, priors, multiplicative effects, or the differences in income and density between the tracts, the posterior mean of $\psi_{\text{EN}}$ ranges from 0.41 to 0.80. In each refit, the credible interval of $\psi_{\text{EN}}$ excludes zero, but none of these refits has a 95\% interval that allows for spatial dependence (Appendix~\ref{app:S1}, Table~\ref{S1:tab:F}). A row-rank likelihood, which needs no floor, a Tweedie mixed model, a tobit model with fixed effects for origin and destination tracts, and a conditional autoregressive prior for the tract effects lead to the same conclusion (Appendix~\ref{app:S1}, Tables~\ref{S1:tab:E}, \ref{S1:tab:I}, \ref{S1:tab:J}, and \ref{S1:tab:K}). In the gravity models, the association holds with distances along roads and for the devices whose estimated home is their night-time tract (Appendix~\ref{app:S2}, Tables~\ref{S2:tab:A}, \ref{S2:tab:H}, and \ref{S2:tab:J}). It is positive among pairs of tracts within 15 km of each other and for Eastside and other enclave tracts separately, but the spatial-bootstrap intervals for pairs within 15 km and for other enclave tracts reach or include zero (Appendix~\ref{app:S2}, Tables~\ref{S2:tab:H} and \ref{S2:tab:I}). The foreign-born difference model, which needs no cut-off, gives weaker connections between tracts whose foreign-born shares differ more, and its spatial-bootstrap interval excludes zero (Appendix~\ref{app:S2}, Tables~\ref{S2:tab:G} and \ref{S2:tab:H}).

\textit{Question 2.} Across fits, the dissimilarity reduces the log odds ratio of enclave and native tracts by about a third to all of it or more. The reduction is about half with the row-rank likelihood and with multiplicative effects (Appendix~\ref{app:S1}, Tables~\ref{S1:tab:E} and \ref{S1:tab:F}). It is about a third in the gravity models for the devices whose estimated home is their night-time tract and nearly complete in the tobit model with fixed effects (Appendix~\ref{app:S2}, Table~\ref{S2:tab:A}, and Appendix~\ref{app:S1}, Table~\ref{S1:tab:I}). In refits of the race-adjusted model, the posterior mean of $\psi_{\text{EN}}$ ranges from $-0.10$ (95\% CI [$-0.24$, 0.05]), with distances between centers of population, to 0.39 (95\% CI [0.24, 0.54]), with multiplicative effects. None of these refits has a 95\% interval that allows for spatial dependence (Appendix~\ref{app:S1}, Table~\ref{S1:tab:F}).

\textit{Question 3.} The measures of time away from home barely change with other gap thresholds, minimum hours of assigned time, pooled time, or allocations of the time between pings. The excess over the gravity and margin-preserving benchmarks stays within about a quarter of its main value (Appendix~\ref{app:S2}, Tables~\ref{S2:tab:B} and \ref{S2:tab:C}). For the devices whose estimated home is their night-time tract, the excess over the gravity benchmark is 0.43 percentage points (spatial-bootstrap interval 0.06 to 0.67, Appendix~\ref{app:S2}, Table~\ref{S2:tab:A}). The measure for time away from home computed from the second source agrees closely with ours across tracts (Table~\ref{tab:exposure}, fourth row), and the two sources agree on which types of tracts depart from their benchmarks (Appendix~\ref{app:S2}, Fig~\ref{S2:fig:E} and Tables~\ref{S2:tab:G} and \ref{S2:tab:Q}). The two sources differ in processing, period, and what they count, although they may share devices. Deciles of the foreign-born share give the same pattern, and the excess stays positive in point estimates when neighboring tracts are merged into 200 to 20 larger units. Redrawing the census estimates from their margins of error leaves the measures away from home nearly unchanged (Appendix~\ref{app:S2}, Tables~\ref{S2:tab:F}, \ref{S2:tab:P}, and \ref{S2:tab:R}). Corrected for sampling error, the residential gap is 6.67 percentage points, and the gap away from home is 28\% of it (Appendix~\ref{app:S2}, Section~\ref{S2:sec:error-of-the-acs-estimates}). The analysis of individual activity spaces, which does not assume that the residents of a tract share an activity space, shows a similar difference in the foreign-born share of the places visited between residents of enclave and native tracts (Appendix~\ref{app:S2}, Section~\ref{S2:sec:activity-spaces-of-individual-residents}).

\textit{Number of clusters.} Most spatial-bootstrap intervals lead to the same conclusions with 20 and 80 clusters as with 40 (Appendix~\ref{app:S2}, Tables~\ref{S2:tab:H} and \ref{S2:tab:P}). Among the results above that have intervals for 20 and 80 clusters, the exceptions are the following. With 20 clusters, the interval of the log odds ratio of the adjusted gravity model includes zero in the second source ($-$0.01 to 0.65) and with deciles ($-$0.04 to 1.59). So do the intervals of the excess over the gravity benchmark with distances between centers of population ($-$0.01 to 0.49) and over the benchmarks augmented with commuting ($-$0.04 to 0.48) and with the dissimilarity ($-$0.05 to 0.58, Table~\ref{tab:excess}). The interval of the departure of the enclave tracts of the highest income quartile includes zero too ($-$0.48 to 2.63). With 80 clusters, the interval of the reduction by the dissimilarity in the main source excludes zero (0.01 to 0.49). The comparisons of the periods and of the estimated homes have intervals for 40 clusters only (Appendix~\ref{app:S2}, Tables~\ref{S2:tab:A} and \ref{S2:tab:T}).

\section{Discussion}\label{sec:discussion}

We asked whether daily mobility connects immigrant enclaves with native neighborhoods in King County, Washington. Our study extends mobility-based studies of segregation by ethnicity and language~\cite{silm_ethnic_2014,jarv_ethnic_2015,toomet_where_2015} to the nativity composition of neighborhoods in a US county.

\subsection{What each method shows}\label{sec:what-each-method-shows}

The defining feature of our approach is that network regressions, gravity models, and exposure measures describe the same relational strengths. The models and the exposure measures are not independent tests: they read the same association on two scales. The models separate the association between the types of origin and destination tracts from the sending and receiving levels and show which characteristics of pairs of tracts coincide with it. The exposure measures express it on the scale on which residential segregation is measured and compare it with what geography predicts. The margin-preserving benchmark links the two: by construction, its excess is the association of the gravity models, with the sending and receiving levels kept, expressed in percentage points.

Read together, the two qualify each other. The models show that distance and commuting, as measured here, do not fully account for the weaker connections between enclave and native tracts. The exposure measures show that the separation that accompanies these weaker connections is modest at the level of tracts, under the assumption that foreign-born and native-born residents of a tract go to the same places. Neither analysis can attribute the association to either group of residents.

\subsection{Connections between enclave and native tracts}\label{sec:connections-between-enclave-and-native-tracts}

Connections between enclave and native tracts are weaker than connections within each type after adjustment for distance and commuting (Question~\ref{q:1}). The 95\% intervals that allow for spatial dependence exclude zero, although their lower limits are close to it, and among pairs of nearby tracts the interval reaches or includes zero. Connections between mixed and native tracts are weaker in the same way and those between enclave and mixed tracts are not, so the divide in daily activity appears to lie between native tracts and all others. Entered first, distance accounts for most of what the adjustment removes, and commuting adds little after it. Commuting data show where residents work, not whom they work with, so they do not measure workplace segregation. Activity space segregation is not fully described by where tracts lie and where their residents work.

Without the racial and ethnic dissimilarity, the difference is smaller in the gravity models than in the network regression. With it, the difference is larger. The two kinds of model estimate different quantities and need not agree, and with the controls of the gravity models the network regression gives estimates close to theirs.

Transit service at the destination is associated with stronger connections to a tract. In point estimates, high-income tracts receive less time from residents of other tracts, although this association is not statistically significant at the 5\% level in the adjusted model. Neither association need be causal, and characteristics of the destination cannot change the log odds ratios.

\subsection{Nativity and race}\label{sec:nativity-and-race}

In King County, tracts with more foreign-born residents have fewer non-Hispanic White residents. In point estimates, holding the racial and ethnic dissimilarity of the tracts fixed removes a third to all of the difference between connections within and between types (Question~\ref{q:2}). The 95\% intervals that allow for spatial dependence cannot show how much of the difference the dissimilarity accounts for, or whether any of it remains. With the top and bottom deciles of the foreign-born share, the part of the association related to the dissimilarity is statistically significant at the 5\% level. We do not read this as a different answer. What the data do determine is the joint association: tracts that differ in nativity and in racial and ethnic composition are less connected. Activity space segregation between enclave and native tracts overlaps with racial and ethnic segregation, and these data cannot separate the two. Separating them would require data on individuals, or places where nativity and race and ethnicity vary more independently.

\subsection{Segregation away from home}\label{sec:segregation-away-from-home}

The places that the residents of a tract visit away from home are far less segregated by nativity than their home tracts (Question~\ref{q:3}), as studies of experienced segregation have found for race and income~\cite{athey_estimating_2021,zhang_mobility-based_2025}. They are somewhat more segregated than every fitted benchmark predicts (see Section~\ref{sec:limitations} on nonselective exposure and on the measurement of distance). With distances along roads, the excess is smaller, but it remains statistically significant at the 5\% level. The excess depends on the benchmark. It is not statistically significant at the 5\% level under a benchmark augmented with commuting and the dissimilarity, and a benchmark with inverse-square weights predicts a larger gap than we observe. This comparison with residence concerns time away from home only. Over all recorded time, more than half of the residential gap remains, and more would remain with a realistic share of time at home.

Measured by the county gap, time away from home is less segregated during weekday working hours, when many residents are likely at work, than in the evenings and on weekends. This agrees with studies that find segregation lower during the working day~\cite{le_roux_social_2017} and ethnic differences in where people spend their free time~\cite{silm_ethnic_2014}. The foreign-born share of a place is that of its residents, however, and during working hours many places visited are employment centers (see Section~\ref{sec:limitations}). The difference in the log odds ratio of enclave and native tracts between working hours and weekends is not statistically significant at the 5\% level, and our data cannot tell which kinds of places account for the difference between the periods.

\subsection{Enclave concentration and native avoidance}\label{sec:enclave-concentration-and-native-avoidance}

Our data do not show whose behavior produces the weaker connections. In the network regression, the association is nearly the same in the two directions of travel, which does not show that the two groups contribute equally. Away from home, the places that residents of enclave and of native tracts visit differ more than every fitted benchmark predicts, but like the log odds ratio, this difference does not depend on which group produces it. Which group departs from the benchmark depends on the benchmark. With jobs in the gravity benchmark, the departures lie mostly with residents of native tracts, a pattern that native avoidance predicts. Studies of native out-migration from immigrant neighborhoods~\cite{crowder_neighborhood_2011,saiz_immigration_2011} describe a related behavior in residence, not in daily mobility. Without jobs in the benchmark, the departures lie mostly with residents of enclave tracts, consistent with enclave concentration and with place stratification theory~\cite{logan_locational_1993,pais_metropolitan_2012} (Appendix~\ref{app:S2}, Tables~\ref{S2:tab:L} and \ref{S2:tab:M}).

These patterns describe where time is spent, not whether preferences, constraints, or the location of destinations produce them. They describe the residents of tracts, not immigrants and natives as individuals (see Section~\ref{sec:limitations}). We do not recommend attributing activity space segregation to the residents of either type of tract from the directional contrasts of a network regression or from the departures from a single benchmark.

\subsection{Range, origin groups, and higher-income enclave tracts}\label{sec:range-origin-groups-and-higher-income-enclave-tracts}

Whether residents of enclave tracts range more widely than residents of native tracts depends on how their homes are estimated and on coverage. The data neither show nor rule out the limited mobility that Jones and Pebley~\cite{jones_redefining_2014} propose as a source of segregation.

By residence, several origin groups are strongly concentrated, which the comparison of enclave and native tracts does not show. Away from home, their concentration is close to what the gravity benchmark predicts. Because people born in any one country are a small minority of the residents of their tracts, these measures cannot show whether they meet one another away from home.

In the main analysis, residents of higher-income enclave tracts visit more foreign-born places away from home than the gravity benchmark predicts. Almost all of these tracts lie east of Lake Washington, in higher-income suburbs of the kind that Li~\cite{li_ethnoburb_2009} describes as ethnoburbs. The result is not stable across measures of distance and rests on few tracts. Tract income does not measure the gains of individual immigrants, so these data do not test the expectation of spatial assimilation theory that socioeconomic gains bring immigrants into closer contact with natives~\cite{allen_spatial_1996}.

\subsection{Limitations}\label{sec:limitations}

\textit{Who is observed.} The devices in our data are not a random sample of residents~\cite{hughes_inferring_2016}. A commercial smartphone panel has been found to under-represent older and non-White residents~\cite{coston_leveraging_2021}, coverage varies across places and over time~\cite{li_understanding_2024}, and our second source may share these biases. Our measures average over the devices of each tract, but who carries a tracked device within a tract is unknown. We do not observe the nativity of device owners. We cannot determine whether immigrants are under-represented within tracts, particularly the undocumented and those without a smartphone. The native-born make up most of the residents of enclave tracts, so our measures for these tracts rest largely on native-born residents, the more so if immigrants are under-represented. In the tenth of tracts with the highest foreign-born shares, where nearly half of the residents are foreign-born, the measures away from home show the same pattern (Appendix~\ref{app:S2}, Table~\ref{S2:tab:P}). Each device is observed for only a small part of the study period, a median of 9.1 hours of assigned time over three months. Locations are recorded while apps are in use, so the places where residents use their phones are over-represented in the assigned time.

\textit{Time at home and estimated homes.} Devices record well under half of their assigned time in their estimated home tract, against the more than two thirds that respondents to a national survey spent in a residence~\cite{klepeis_national_2001}. The share is low because apps record locations in bursts, unlike dedicated GPS studies~\cite{wu_estimation_2025}, and rarely at night, and because some estimated homes are wrong. The low share inflates time away from home and makes the measures over all time, home tract included, and the sources of exposure understate segregation (Appendix~\ref{app:S2}, Tables~\ref{S2:tab:D} and \ref{S2:tab:S}). The night-time tract agrees with the estimated home for 46\% of the devices observed at night, 43\% in enclave and 54\% in native tracts. Phones record few pings at night, however, and night work or overnight stays can separate the two (Appendix~\ref{app:S2}, Section~\ref{S2:sec:estimated-homes-and-night-time-tracts}). For the devices whose two tracts agree, the measures away from home, the weaker connections between enclave and native tracts, and the excess over the benchmarks hold, but the comparison of out-degrees does not (Appendix~\ref{app:S2}, Table~\ref{S2:tab:A}).

\textit{Tracts, not people.} Our data show where the devices of each tract spend their time, not whom their owners meet, or where the foreign-born and native-born residents of the same tract go. The exposure measures must assume nonselective mobility and exposure~\cite{zhang_mobility-based_2025}. The foreign-born share of a place is that of its residents, not of the people present there, which matters most during working hours, when many places visited are employment centers. If foreign-born residents go to more foreign-born places or meet more foreign-born people than their native-born neighbors, the measures understate segregation in daily life. If they go to less foreign-born places, the measures overstate it. Suppose that, in every tract, foreign-born residents visited places half a percentage point more foreign-born than their native-born neighbors did. The gap away from home would then widen by about as much as its whole excess over the gravity benchmark. A difference of about two points would raise it from a quarter to half of the residential gap. If they visited places half a point less foreign-born than their neighbors, the excess would disappear (Appendix~\ref{app:S2}, Section~\ref{S2:sec:different-destinations-within-a-tract}). For people, as opposed to tracts, the quarter is a lower bound only if foreign-born residents go to more foreign-born places than their neighbors, which these data cannot show.

\textit{Census and other sources.} Sampling error in the census estimates inflates measures of segregation~\cite{carrington_measuring_1997}, especially for small origin groups, but redrawing the estimates from their margins of error leaves the measures away from home nearly unchanged (Appendix~\ref{app:S2}, Table~\ref{S2:tab:F}). The commuting data miss self-employment and informal work, so the adjustment for commuting may be incomplete. The sources of Table~\ref{tab:data} span 2010 to 2020, and we assume that the patterns we compare were stable over these years.

\textit{Spatial units, distance, and setting.} Our measures depend on the size and shape of tracts, the modifiable areal unit problem: larger units give smaller gaps, but the excess over the gravity benchmark stays positive in point estimates (Appendix~\ref{app:S2}, Table~\ref{S2:tab:R}). Straight-line distances between tracts ignore barriers such as Lake Washington. Distances along roads reduce the excess over the fitted benchmarks without removing it (Appendix~\ref{app:S2}, Tables~\ref{S2:tab:H} and \ref{S2:tab:J}), but travel times, which depend on congestion and transit service, may give a different excess. Time outside King County is not counted, but leaving out as origins the tracts near the county line changes the excess and the departures of native tracts little (Appendix~\ref{app:S2}, Table~\ref{S2:tab:J}). Our study period covers late autumn and winter, and the comparison of the periods of the day and week may differ in other seasons. Enclave tracts differ in income and in their residents' countries of birth, and our definition treats them alike. Our results come from one county with a high foreign-born share, and whether they hold in metropolitan areas with different immigrant populations is not known. Our data predate the changes in commuting that began in 2020.

\textit{Many estimates.} We report many estimates without adjustment for multiple comparisons, and several 95\% intervals exclude zero by a small margin.

\textit{Data that would help.} Location data linked to the characteristics of individuals, and data on the places visited, would allow the segregation of immigrants and natives to be studied for individuals and would show which destinations bring the residents of immigrant and native neighborhoods together.

\section{Conclusion}\label{sec:conclusion}

In King County, connections between enclave and native tracts are weaker than connections within each type of tract after adjustment for distance and commuting, and the difference is statistically significant at the 5\% level with 95\% intervals that allow for spatial dependence. These data cannot separate the difference from racial and ethnic segregation. In the places that the residents of their tracts visit away from home, the gap between foreign-born and native-born residents is about a quarter of the residential gap, and in point estimates it is a fifth to a third larger than a gravity benchmark predicts. It is smaller during weekday working hours than in the evenings and on weekends. These data cannot tell enclave concentration from native avoidance. The results describe the residents of tracts, most of whom are native-born, and time away from home, because phones under-record time at home. Residence alone overstates how separated immigrant and native neighborhoods are in the places their residents visit. Distance, population, and jobs do not fully account for the modest separation that remains away from home, although this excess depends on the benchmark.


\pagebreak
\bigskip
\begin{center}
	{\large\bf SUPPLEMENTARY MATERIAL}
\end{center}

\appendix
\setlist[itemize]{topsep=2pt,itemsep=1pt,parsep=0pt,partopsep=0pt,leftmargin=1.5em}

\FloatBarrier
\section{Network regressions: priors, sampler settings, convergence diagnostics, and other fits}\label{app:S1}
\setcounter{table}{0}\renewcommand{\thetable}{A\arabic{table}}
\setcounter{figure}{0}\renewcommand{\thefigure}{A\arabic{figure}}
\setcounter{equation}{0}\renewcommand{\theequation}{A.\arabic{equation}}

In this appendix, we give the prior distributions, the sampler settings, the draw of the latent variables of the tracts paired with themselves, and the convergence diagnostics of the network regressions in Tables~\ref{tab:models} and~\ref{tab:psi} and Fig~\ref{fig:ame}. Table~\ref{S1:tab:L} gives the contrasts of the unadjusted and adjusted models. We report the other fits that the main text summarizes: the controls added one group at a time, four chains of six models, a row-rank likelihood, and other specifications with posterior predictive checks. We report a jackknife that allows for spatial dependence, a tobit model with fixed effects, a conditional autoregressive prior for the tract effects, and a Tweedie mixed model. We name the models as in the main text. The unadjusted model includes only the
types of tract pairs, the adjusted model adds all controls, and the race-adjusted model adds to the adjusted model the
racial and ethnic dissimilarity of the two tracts. The distance, commuting, transit, and controls-only models, without
the types of tract pairs, show whether the controls have their expected signs. Throughout, we summarize posterior distributions by posterior means and
equal-tailed 95\% credible intervals, written [lower, upper], computed from 900 posterior samples of each chain.

\subsection{Priors and sampler settings}\label{S1:sec:priors-and-sampler-settings}
\noindent
The priors of the network regression are
\begin{align*}
\boldsymbol{\beta} &\sim \mathcal{N}_K\left(\boldsymbol{0},\, g\,(\boldsymbol{X}^{\top}\boldsymbol{X})^{-1}\right), &
1/\sigma^{2} &\sim \text{Gamma}\left(\tfrac{1}{2}, \tfrac{1}{2}\right),\\
\Sigma^{-1} &\sim \text{Wishart}\left((4\Sigma_0)^{-1}, 4\right), &
p(\rho) &\propto (1-\rho^2)^{-1/2}, \quad -1 < \rho < 1,
\end{align*}
where $\Sigma_0$ is the $2 \times 2$ identity matrix, $g = 4\,|\mathcal{P}|\,\hat{\sigma}_y^2$, $|\mathcal{P}| = 157{,}212$ is the number of ordered pairs of tracts, and $\hat{\sigma}_y^2 = 10.3$ is the variance of
the outcome $y$. We use Zellner's g-prior for the coefficients~\cite{zellner_assessing_1986}. Its covariance is that of the least-squares estimate
of $\boldsymbol{\beta}$, with $g$ in place of the residual variance, so it holds the information of
$|\mathcal{P}|\,\sigma^2 / g = \sigma^2/(4 \hat{\sigma}_y^2)$ pairs, from 0.19 to 0.30 of a single pair for
the residual variances of Table~\ref{S1:tab:A}. Its precision, $\boldsymbol{X}^{\top}\boldsymbol{X}/g$, has a negligible ridge, the diagonal of $\boldsymbol{X}^{\top}\boldsymbol{X}$ divided by $g^2$, added in case $\boldsymbol{X}^{\top}\boldsymbol{X}$ is singular. The prior of the intercept is flatter: its variance is that of the g-prior plus $\sqrt{g} - g/397^2$, about 2,500, where 397 is the number of tracts. The prior of $1/\sigma^2$ has
the weight of one pair and mean 1. The prior of $\Sigma^{-1}$ has the weight of four tracts and the identity matrix as
its mean. The prior of $\rho$ is the arc-sine distribution, which puts more weight near $-1$ and 1 than near 0. Because
the prior of $\boldsymbol{\beta}$ and the distribution of the tract effects are symmetric about zero, so is the prior of
every contrast and log odds ratio. The hypotheses $H_0: \xi \le 0$ and $H_1: \xi > 0$ about such a quantity $\xi$ therefore have equal prior probabilities, and the ratio of the numbers of posterior samples that satisfy them
estimates the Bayes factor $B_{1,0}$, the ratio of the posterior odds of $H_1$ to its prior odds. We interpret Bayes factors with the guidelines in
Section 3.2 of Kass and Raftery~\cite{kass_bayes_1995}.

\medskip\noindent
We ran each model for 11,000 iterations. We discarded the first 1,000 iterations, saved every 10th iteration after
that, and discarded another 100 saved samples as burn-in, which leaves 900 posterior samples per parameter. We ran the
unadjusted, adjusted, and race-adjusted models and the fits with controls added one group at a time in four chains each.

\subsection{Latent variables of the tracts paired with themselves}\label{S1:sec:latent-variables-of-the-tracts-paired-with-themselves}
\noindent
The sampler works with the complete $397 \times 397$ matrix of latent variables. Its diagonal holds a latent variable $z_{j,j}$
for each tract paired with itself, which has no outcome. We treat these 397 latent variables as missing data~\cite{tanner_calculation_1987} and draw them at
every iteration, after the latent variables of the censored pairs. Given the parameters, $z_{j,j}$ is independent of all the
other latent variables, because the dyadic correlation links only the two directions of a pair of different tracts. Its full
conditional distribution is therefore normal, with mean $\boldsymbol{\beta}^{\top}\boldsymbol{x}_{j,j} + a_j + b_j$ and
variance $\sigma^2(1+\rho)$, the distribution that the other steps of the sampler assume for it. The vector
$\boldsymbol{x}_{j,j}$ holds the constant and the characteristics of tract $j$ as a destination, with zeros for the
indicators of the types of pairs and for the covariates of pairs. Because these pairs have no outcome, this distribution
does not affect the posterior distribution of the parameters, provided that the draws follow it.

\medskip\noindent
The tobit sampler of the amen package (version 1.4.5) omits this step. It sets each $z_{j,j}$ to the mean outcome plus
the mean outcomes of the row and of the column of tract $j$, 11.0 on average against 3.7 for the pairs of different
tracts, and keeps these values for the whole run. They then act as 397 fixed outcomes. We added the draw to a local copy
of the sampler and changed nothing else. We check this change in the section on four chains.

\subsection{Convergence diagnostics}\label{S1:sec:convergence-diagnostics}
\begin{figure}[p]
\centering\includegraphics[width=\linewidth]{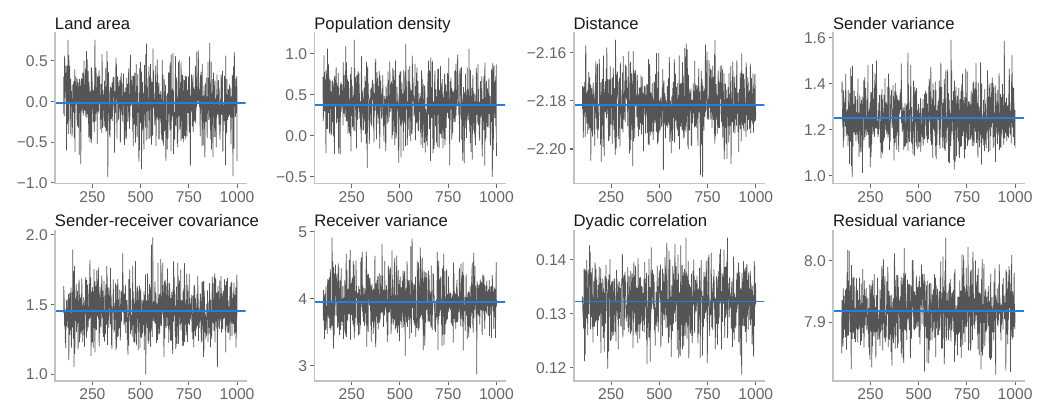}
\caption{\textbf{Trace plots, distance model.} Saved samples 101 to 1,000 (one sample every 10 iterations), with
the posterior mean (blue line).}\label{S1:fig:A1}
\end{figure}

\begin{figure}[p]
\centering\includegraphics[width=\linewidth]{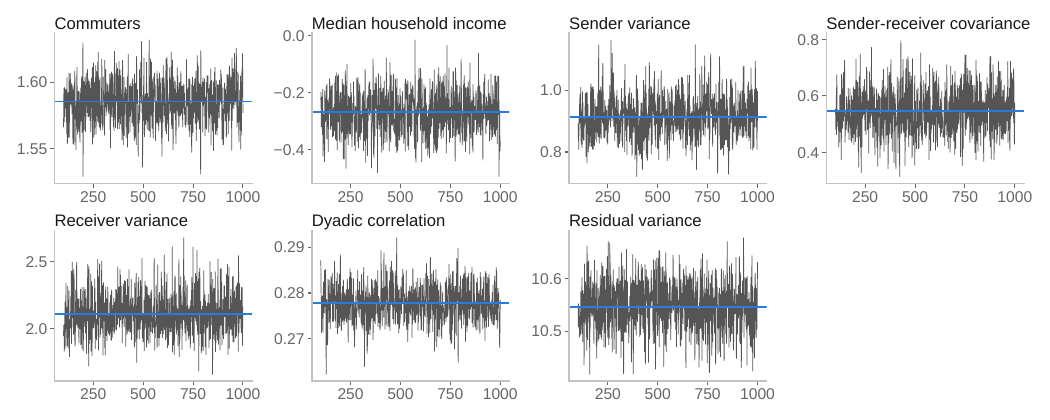}
\caption{\textbf{Trace plots, commuting model.} Saved samples 101 to 1,000 (one sample every 10 iterations), with
the posterior mean (blue line).}\label{S1:fig:A2}
\end{figure}

\begin{figure}[p]
\centering\includegraphics[width=\linewidth]{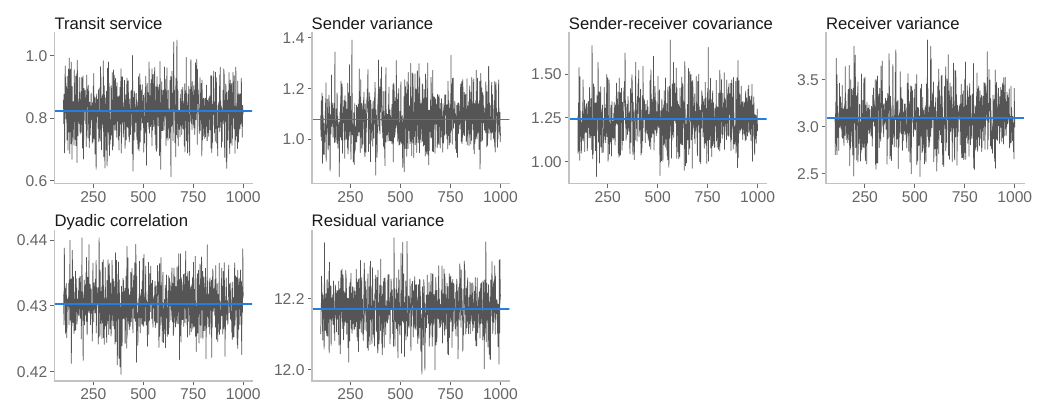}
\caption{\textbf{Trace plots, transit model.} Saved samples 101 to 1,000 (one sample every 10 iterations), with
the posterior mean (blue line).}\label{S1:fig:A3}
\end{figure}

\begin{figure}[p]
\centering\includegraphics[width=\linewidth]{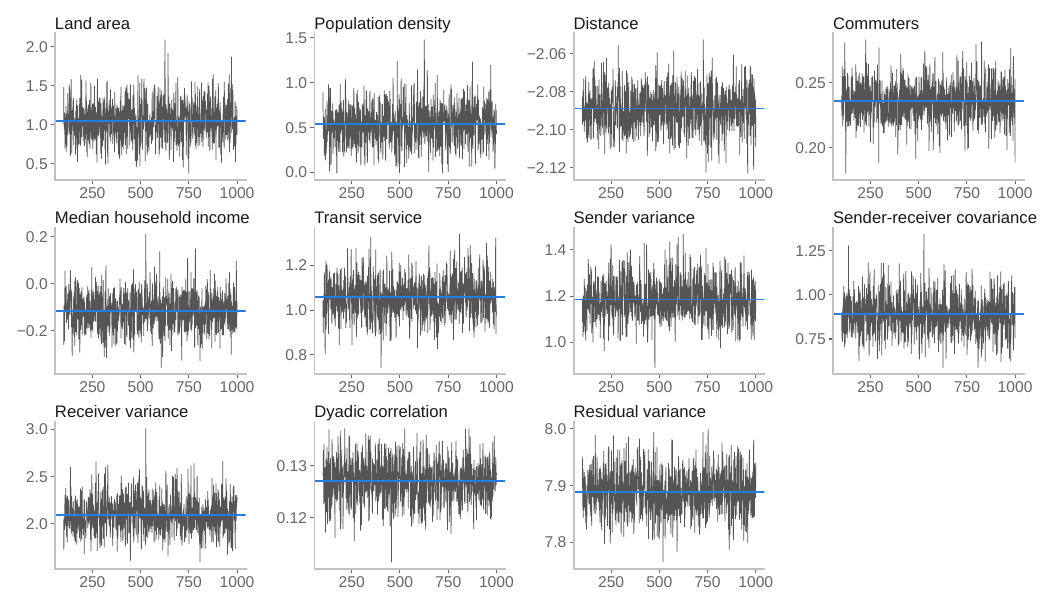}
\caption{\textbf{Trace plots, controls-only model.} Saved samples 101 to 1,000 (one sample every 10 iterations), with
the posterior mean (blue line).}\label{S1:fig:A4}
\end{figure}

\begin{figure}[p]
\centering\includegraphics[width=\linewidth]{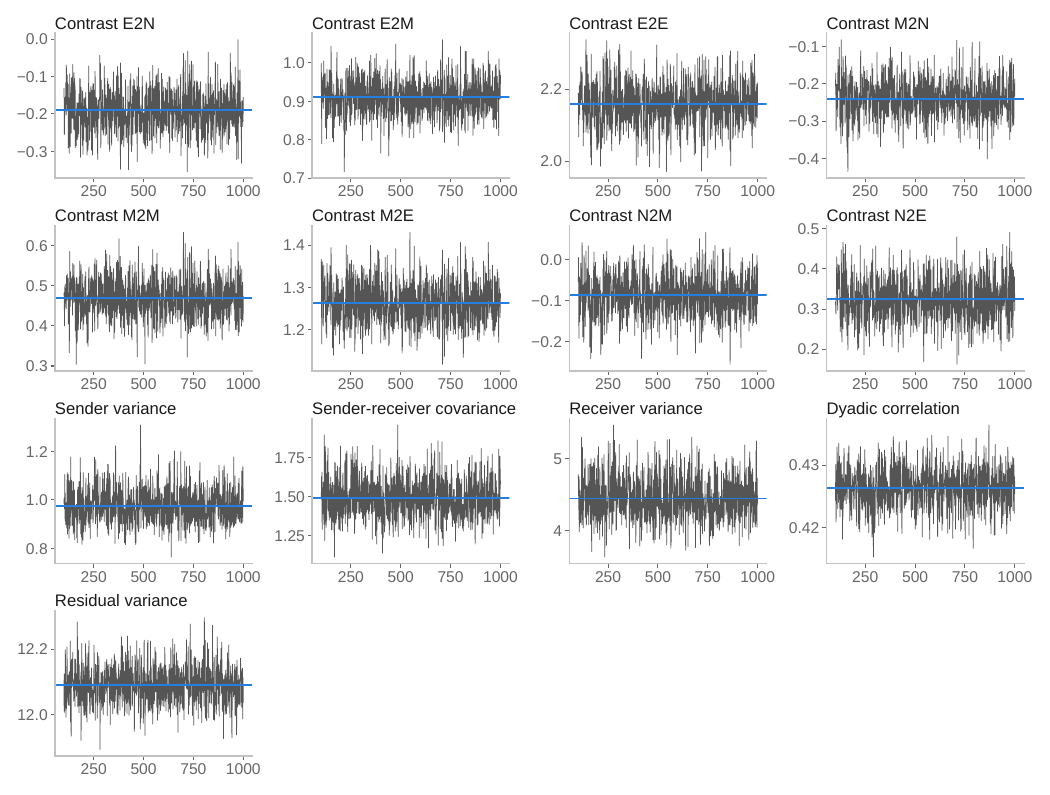}
\caption{\textbf{Trace plots, unadjusted model.} Saved samples 101 to 1,000 (one sample every 10 iterations), with
the posterior mean (blue line).}\label{S1:fig:A5}
\end{figure}

\begin{figure}[p]
\centering\includegraphics[width=\linewidth]{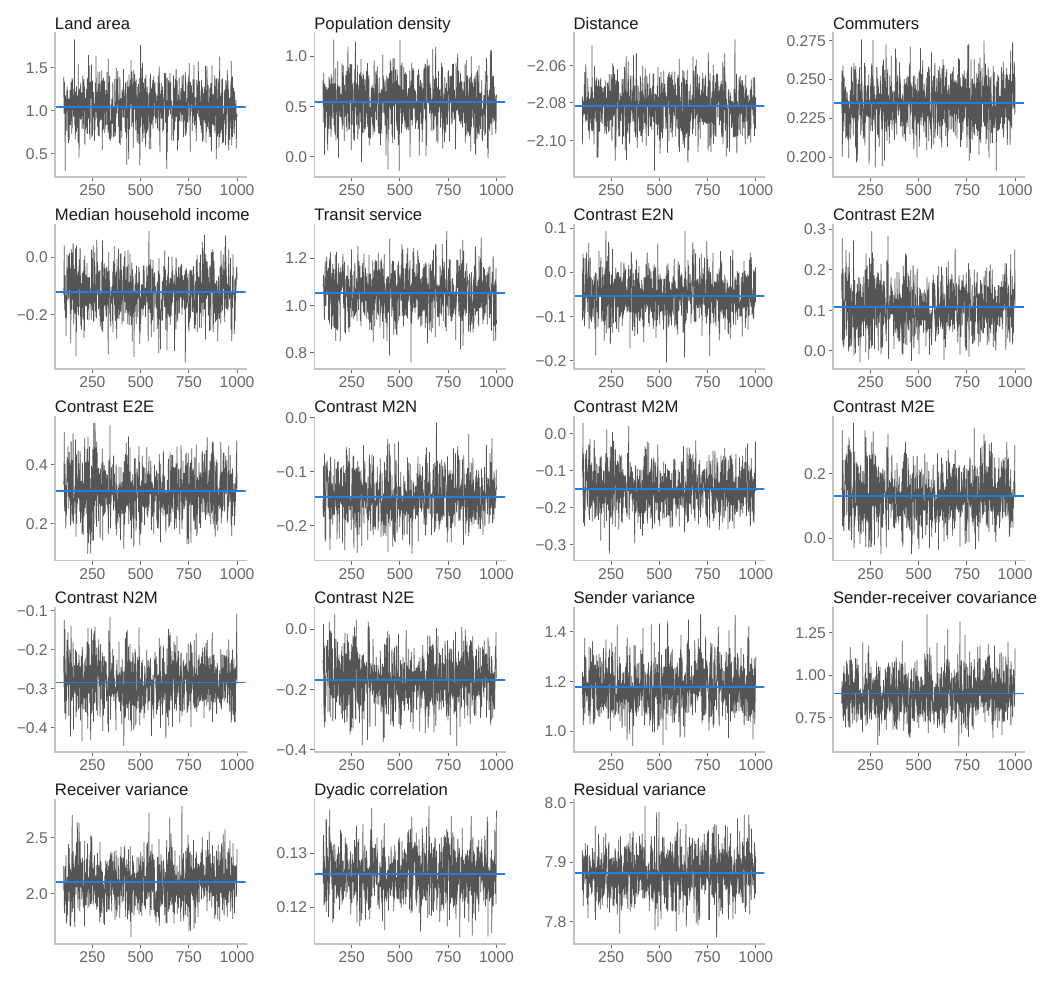}
\caption{\textbf{Trace plots, adjusted model.} Saved samples 101 to 1,000 (one sample every 10 iterations), with
the posterior mean (blue line).}\label{S1:fig:A6}
\end{figure}

\begin{figure}[p]
\centering\includegraphics[width=\linewidth]{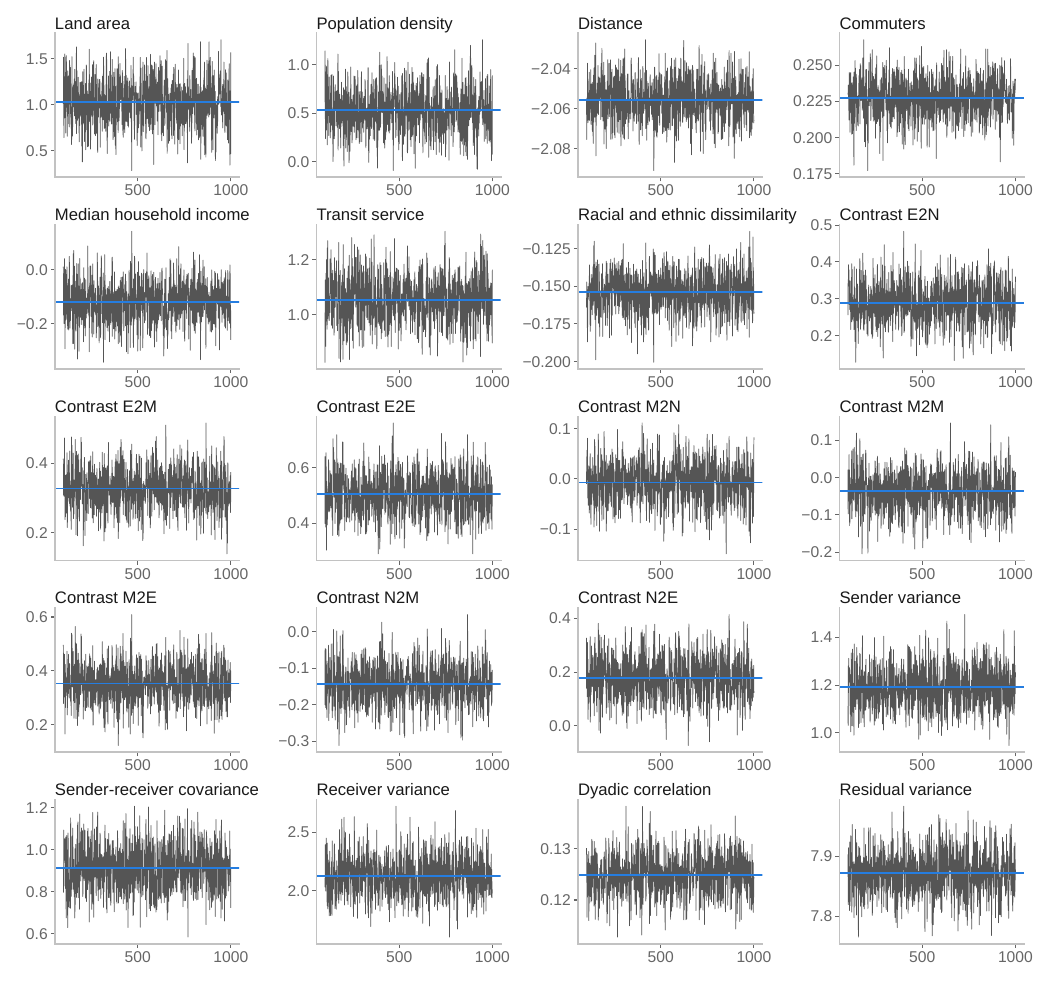}
\caption{\textbf{Trace plots, race-adjusted model.} Saved samples 101 to 1,000 (one sample every 10 iterations), with
the posterior mean (blue line).}\label{S1:fig:A7}
\end{figure}

\noindent
Table~\ref{S1:tab:A} gives the posterior mean and the 95\% credible interval of every regression and variance parameter of the seven
models, and of every contrast between types of tract pairs (Eq~(\ref{eq:contrast})), with two diagnostics. The
effective sample size (ESS) is the number of independent samples that would carry as much information as the 900
correlated samples. Values above 900 indicate samples that are negatively correlated. Geweke's statistic compares the
mean of the first 10\% of the samples with the mean of the last 50\%. If the chain has converged, the statistic is
approximately standard normal. Both diagnostics allow for the correlation between successive samples through the
spectral density of the samples at frequency zero, which we estimate from an autoregressive model, as the coda package
for R does~\cite{plummer_coda_2006}. The lowest ESS is 583, and the largest absolute Geweke statistic is 3.34. Among 84 statistics, about four values above 2 in absolute value are expected by chance, and four occur. Figs~\ref{S1:fig:A1} to \ref{S1:fig:A7} show the
trace plots, with the posterior mean as a blue line.

\medskip\noindent
We leave the intercepts out of Table~\ref{S1:tab:A}. In the unadjusted, adjusted, and race-adjusted models, the intercept trades off
against the average sender and receiver effects of native tracts: a constant can move between them without changing the
likelihood. The coefficients of the types of tract pairs trade off in the same way against the average effects of each
type of tract (see the main text). Only the contrasts between types of pairs are identified, and we report them. Moving a constant between a coefficient and an average effect changes only the expected values of the latent variables of the tracts paired with themselves, which have no outcome. The average effects are therefore determined by the normal distribution
of the tract effects, which keeps them near zero. If the latent variables of the tracts paired with themselves were held fixed, the average effects would fit them, and the variances of the sender and receiver effects would include
differences between types of tracts.

\begin{longtable}{lrcrr}
\caption{Posterior means, 95\% credible intervals, effective sample sizes (ESS), and Geweke
statistics of the seven models.}\label{S1:tab:A}\\
\toprule
Parameter & Posterior mean & 95\% CI & ESS & Geweke \\ \midrule
\endfirsthead
\toprule
Parameter & Posterior mean & 95\% CI & ESS & Geweke \\ \midrule
\endhead
\bottomrule
\endfoot
\multicolumn{5}{l}{\textbf{Distance model}} \\
\quad Land area & $-0.02$ & [$-0.59$, $0.51$] & 795 & $1.82$ \\
\quad Population density & $0.38$ & [$-0.18$, $0.88$] & 793 & $1.94$ \\
\quad Distance & $-2.18$ & [$-2.20$, $-2.16$] & 900 & $-0.43$ \\
\quad Variance of sender effects & $1.25$ & [$1.09$, $1.45$] & 900 & $-0.90$ \\
\quad Covariance of sender and receiver effects & $1.45$ & [$1.19$, $1.73$] & 900 & $-1.30$ \\
\quad Variance of receiver effects & $3.95$ & [$3.41$, $4.56$] & 900 & $-0.63$ \\
\quad Dyadic correlation ($\rho$) & $0.13$ & [$0.12$, $0.14$] & 705 & $0.31$ \\
\quad Residual variance ($\sigma^2$) & $7.92$ & [$7.85$, $7.99$] & 1031 & $-1.06$ \\
\addlinespace
\multicolumn{5}{l}{\textbf{Commuting model}} \\
\quad Commuters & $1.59$ & [$1.55$, $1.62$] & 900 & $-1.83$ \\
\quad Median household income & $-0.27$ & [$-0.41$, $-0.13$] & 900 & $-0.02$ \\
\quad Variance of sender effects & $0.91$ & [$0.79$, $1.05$] & 583 & $-3.34$ \\
\quad Covariance of sender and receiver effects & $0.55$ & [$0.40$, $0.71$] & 900 & $-2.03$ \\
\quad Variance of receiver effects & $2.11$ & [$1.83$, $2.46$] & 900 & $-0.83$ \\
\quad Dyadic correlation ($\rho$) & $0.28$ & [$0.27$, $0.29$] & 793 & $0.52$ \\
\quad Residual variance ($\sigma^2$) & $10.55$ & [$10.45$, $10.64$] & 870 & $0.31$ \\
\addlinespace
\multicolumn{5}{l}{\textbf{Transit model}} \\
\quad Transit service & $0.82$ & [$0.69$, $0.96$] & 900 & $0.83$ \\
\quad Variance of sender effects & $1.08$ & [$0.93$, $1.26$] & 900 & $-2.72$ \\
\quad Covariance of sender and receiver effects & $1.24$ & [$1.02$, $1.49$] & 900 & $-1.57$ \\
\quad Variance of receiver effects & $3.09$ & [$2.63$, $3.60$] & 900 & $-0.80$ \\
\quad Dyadic correlation ($\rho$) & $0.43$ & [$0.42$, $0.44$] & 900 & $0.01$ \\
\quad Residual variance ($\sigma^2$) & $12.17$ & [$12.05$, $12.29$] & 1960 & $-1.02$ \\
\addlinespace
\multicolumn{5}{l}{\textbf{Controls-only model}} \\
\quad Land area & $1.05$ & [$0.59$, $1.54$] & 900 & $-2.31$ \\
\quad Population density & $0.53$ & [$0.11$, $0.97$] & 900 & $-1.59$ \\
\quad Distance & $-2.09$ & [$-2.11$, $-2.07$] & 900 & $0.66$ \\
\quad Commuters & $0.24$ & [$0.21$, $0.26$] & 900 & $-0.59$ \\
\quad Median household income & $-0.12$ & [$-0.26$, $0.02$] & 900 & $1.21$ \\
\quad Transit service & $1.06$ & [$0.89$, $1.24$] & 646 & $-1.17$ \\
\quad Variance of sender effects & $1.19$ & [$1.02$, $1.36$] & 900 & $-1.92$ \\
\quad Covariance of sender and receiver effects & $0.89$ & [$0.68$, $1.11$] & 900 & $0.14$ \\
\quad Variance of receiver effects & $2.09$ & [$1.76$, $2.49$] & 895 & $-0.51$ \\
\quad Dyadic correlation ($\rho$) & $0.13$ & [$0.12$, $0.13$] & 798 & $0.11$ \\
\quad Residual variance ($\sigma^2$) & $7.89$ & [$7.82$, $7.96$] & 1046 & $0.56$ \\
\addlinespace
\multicolumn{5}{l}{\textbf{Unadjusted model}} \\
\quad Contrast E2N & $-0.19$ & [$-0.30$, $-0.08$] & 900 & $0.53$ \\
\quad Contrast E2M & $0.91$ & [$0.82$, $1.01$] & 900 & $0.90$ \\
\quad Contrast E2E & $2.16$ & [$2.03$, $2.29$] & 900 & $0.41$ \\
\quad Contrast M2N & $-0.24$ & [$-0.34$, $-0.13$] & 900 & $0.12$ \\
\quad Contrast M2M & $0.47$ & [$0.38$, $0.56$] & 900 & $0.39$ \\
\quad Contrast M2E & $1.26$ & [$1.17$, $1.37$] & 900 & $1.09$ \\
\quad Contrast N2M & $-0.09$ & [$-0.19$, $0.01$] & 900 & $-0.01$ \\
\quad Contrast N2E & $0.32$ & [$0.22$, $0.44$] & 900 & $1.46$ \\
\quad Variance of sender effects & $0.97$ & [$0.84$, $1.14$] & 900 & $-0.15$ \\
\quad Covariance of sender and receiver effects & $1.49$ & [$1.26$, $1.77$] & 900 & $0.23$ \\
\quad Variance of receiver effects & $4.45$ & [$3.90$, $5.09$] & 900 & $0.65$ \\
\quad Dyadic correlation ($\rho$) & $0.43$ & [$0.42$, $0.43$] & 732 & $0.54$ \\
\quad Residual variance ($\sigma^2$) & $12.09$ & [$11.98$, $12.21$] & 900 & $0.29$ \\
\addlinespace
\multicolumn{5}{l}{\textbf{Adjusted model}} \\
\quad Land area & $1.04$ & [$0.60$, $1.48$] & 1008 & $-0.15$ \\
\quad Population density & $0.54$ & [$0.12$, $0.93$] & 1015 & $-0.13$ \\
\quad Distance & $-2.08$ & [$-2.10$, $-2.06$] & 900 & $0.08$ \\
\quad Commuters & $0.23$ & [$0.21$, $0.26$] & 900 & $-0.85$ \\
\quad Median household income & $-0.12$ & [$-0.26$, $0.02$] & 900 & $1.23$ \\
\quad Transit service & $1.05$ & [$0.89$, $1.22$] & 992 & $0.15$ \\
\quad Contrast E2N & $-0.05$ & [$-0.14$, $0.03$] & 900 & $0.32$ \\
\quad Contrast E2M & $0.11$ & [$0.01$, $0.21$] & 804 & $-0.22$ \\
\quad Contrast E2E & $0.31$ & [$0.16$, $0.46$] & 900 & $0.89$ \\
\quad Contrast M2N & $-0.15$ & [$-0.22$, $-0.07$] & 914 & $0.13$ \\
\quad Contrast M2M & $-0.15$ & [$-0.25$, $-0.04$] & 900 & $0.54$ \\
\quad Contrast M2E & $0.13$ & [$-0.01$, $0.27$] & 900 & $0.63$ \\
\quad Contrast N2M & $-0.28$ & [$-0.39$, $-0.17$] & 1056 & $0.62$ \\
\quad Contrast N2E & $-0.17$ & [$-0.32$, $-0.02$] & 787 & $0.91$ \\
\quad Variance of sender effects & $1.18$ & [$1.02$, $1.36$] & 789 & $-1.31$ \\
\quad Covariance of sender and receiver effects & $0.89$ & [$0.69$, $1.12$] & 900 & $-0.06$ \\
\quad Variance of receiver effects & $2.10$ & [$1.76$, $2.46$] & 900 & $0.39$ \\
\quad Dyadic correlation ($\rho$) & $0.13$ & [$0.12$, $0.13$] & 900 & $0.61$ \\
\quad Residual variance ($\sigma^2$) & $7.88$ & [$7.81$, $7.95$] & 900 & $-0.87$ \\
\addlinespace
\multicolumn{5}{l}{\textbf{Race-adjusted model}} \\
\quad Land area & $1.03$ & [$0.53$, $1.51$] & 813 & $1.04$ \\
\quad Population density & $0.53$ & [$0.08$, $0.98$] & 799 & $0.72$ \\
\quad Distance & $-2.06$ & [$-2.08$, $-2.03$] & 900 & $0.02$ \\
\quad Commuters & $0.23$ & [$0.20$, $0.25$] & 900 & $0.32$ \\
\quad Median household income & $-0.12$ & [$-0.28$, $0.03$] & 811 & $0.47$ \\
\quad Transit service & $1.05$ & [$0.89$, $1.23$] & 725 & $0.91$ \\
\quad Racial and ethnic dissimilarity & $-0.15$ & [$-0.18$, $-0.13$] & 900 & $-0.27$ \\
\quad Contrast E2N & $0.29$ & [$0.18$, $0.39$] & 733 & $0.28$ \\
\quad Contrast E2M & $0.33$ & [$0.21$, $0.44$] & 758 & $0.28$ \\
\quad Contrast E2E & $0.50$ & [$0.36$, $0.64$] & 815 & $-0.08$ \\
\quad Contrast M2N & $-0.01$ & [$-0.09$, $0.07$] & 900 & $-0.10$ \\
\quad Contrast M2M & $-0.04$ & [$-0.15$, $0.06$] & 886 & $0.76$ \\
\quad Contrast M2E & $0.35$ & [$0.20$, $0.50$] & 792 & $0.13$ \\
\quad Contrast N2M & $-0.14$ & [$-0.25$, $-0.04$] & 937 & $-0.26$ \\
\quad Contrast N2E & $0.18$ & [$0.03$, $0.34$] & 803 & $-0.18$ \\
\quad Variance of sender effects & $1.19$ & [$1.03$, $1.36$] & 900 & $-1.56$ \\
\quad Covariance of sender and receiver effects & $0.91$ & [$0.71$, $1.13$] & 926 & $-1.34$ \\
\quad Variance of receiver effects & $2.13$ & [$1.81$, $2.46$] & 778 & $-1.33$ \\
\quad Dyadic correlation ($\rho$) & $0.12$ & [$0.12$, $0.13$] & 802 & $-1.25$ \\
\quad Residual variance ($\sigma^2$) & $7.87$ & [$7.80$, $7.95$] & 854 & $-0.91$ \\
\addlinespace
\end{longtable}

\medskip\noindent
Table~\ref{S1:tab:B} gives the posterior means, 95\% credible intervals, Bayes factors, and diagnostics of three summaries of the
contrasts in the unadjusted, adjusted, and race-adjusted models: the log odds ratios of Eq~(\ref{eq:psi}), the
cyclic asymmetry, and the difference between the native-to-enclave and enclave-to-native contrasts. The Bayes factors
test $H_0: \xi \le 0$ against $H_1: \xi > 0$ for each summary $\xi$. For the cyclic asymmetry, they are close
to 1, and its 95\% credible interval lies within 0.02 of zero. The data provide decisive evidence that the
native-to-enclave contrast exceeds the enclave-to-native contrast in the unadjusted model, and they favor the opposite in
the adjusted and race-adjusted models. The sign of this difference depends on which characteristics of the destination
are held fixed (Table~\ref{S1:tab:C}).

\begin{table}[htbp]
\centering\small
\caption{Log odds ratios and asymmetries of the contrasts: posterior means, 95\% credible
intervals, Bayes factors $B_{1,0}$ for $H_1: \xi > 0$, effective sample sizes (ESS), and Geweke statistics.}\label{S1:tab:B}
\begin{tabular}{lrcrrr}
\toprule
Quantity & Posterior mean & 95\% CI & $B_{1,0}$ & ESS & Geweke \\ \midrule
\multicolumn{6}{l}{\textbf{Unadjusted model}} \\
\quad $\psi_{\text{EN}}$, enclave and native & $2.02$ & [$1.86$, $2.18$] & $>$100 & 900 & $-1.35$ \\
\quad $\psi_{\text{MN}}$, mixed and native & $0.80$ & [$0.65$, $0.92$] & $>$100 & 900 & $0.16$ \\
\quad $\psi_{\text{EM}}$, enclave and mixed & $0.45$ & [$0.33$, $0.58$] & $>$100 & 900 & $-0.80$ \\
\quad Cyclic asymmetry & $0.00$ & [$-0.02$, $0.02$] & 1.30 & 696 & $0.44$ \\
\quad N2E minus E2N contrast & $0.51$ & [$0.43$, $0.59$] & $>$100 & 992 & $0.63$ \\
\addlinespace
\multicolumn{6}{l}{\textbf{Adjusted model}} \\
\quad $\psi_{\text{EN}}$, enclave and native & $0.53$ & [$0.42$, $0.67$] & $>$100 & 800 & $-0.06$ \\
\quad $\psi_{\text{MN}}$, mixed and native & $0.28$ & [$0.19$, $0.37$] & $>$100 & 1168 & $-0.32$ \\
\quad $\psi_{\text{EM}}$, enclave and mixed & $-0.08$ & [$-0.17$, $0.02$] & 0.06 & 807 & $1.32$ \\
\quad Cyclic asymmetry & $0.00$ & [$-0.02$, $0.02$] & 1.02 & 900 & $-0.68$ \\
\quad N2E minus E2N contrast & $-0.12$ & [$-0.25$, $0.03$] & 0.06 & 960 & $0.74$ \\
\addlinespace
\multicolumn{6}{l}{\textbf{Race-adjusted model}} \\
\quad $\psi_{\text{EN}}$, enclave and native & $0.04$ & [$-0.12$, $0.19$] & 2.10 & 900 & $-0.17$ \\
\quad $\psi_{\text{MN}}$, mixed and native & $0.11$ & [$0.02$, $0.21$] & $>$100 & 772 & $0.83$ \\
\quad $\psi_{\text{EM}}$, enclave and mixed & $-0.21$ & [$-0.30$, $-0.11$] & $<$0.01 & 900 & $-0.15$ \\
\quad Cyclic asymmetry & $0.00$ & [$-0.02$, $0.02$] & 0.97 & 900 & $-0.50$ \\
\quad N2E minus E2N contrast & $-0.11$ & [$-0.25$, $0.02$] & 0.07 & 900 & $-0.53$ \\
\addlinespace
\bottomrule
\end{tabular}
\end{table}

\subsection{Controls added one group at a time}\label{S1:sec:controls-added-one-group-at-a-time}
\noindent
To see how each group of controls changes the results, we start from the unadjusted model and add three groups of
controls, one at a time and in this order: the distance between the tracts, the commuting between them, and the median
household income of the destination. The adjusted model adds the transit service, population density, and land area of
the destination, and the race-adjusted model adds to the adjusted model the racial and ethnic dissimilarity of the two
tracts. This dissimilarity is half the sum of the absolute differences between their shares of five groups:
non-Hispanic White, Black, and Asian residents, Hispanic residents, and all others (2015--2019 American Community
Survey). Like the other covariates of pairs, we standardize it.

\medskip\noindent
Table~\ref{S1:tab:C} gives the posterior means and 95\% credible intervals of these fits, and the Bayes factors for two hypotheses.
Most of the reduction of $\psi_{\text{EN}}$ comes from distance: it lowers the posterior mean from 2.02 to 0.55, and commuting lowers it to 0.53. The log odds ratios depend only on the coefficients of the types of tract
pairs. The characteristics of the destination shift the receiver effects instead, so they leave the log odds ratios
unchanged. They change the directional contrasts, through the receiving levels of the types of tracts. In every fit without the dissimilarity, the data provide decisive evidence supporting $H_1: \psi_{\text{EN}} > 0$. Racial and ethnic dissimilarity lowers the
posterior mean of $\psi_{\text{EN}}$ from 0.53 to 0.04, and the Bayes factor to 2.10, not worth more than a bare mention. The first chains of the fits with controls added one group at a time have effective sample sizes of at least 673. Of their 60 identified quantities, three have Geweke statistics above 2 in absolute value, about as many as expected by chance, the largest 2.55. Their four chains agree (Table~\ref{S1:tab:D}).

\begin{table}[htbp]
\centering\footnotesize
\setlength{\tabcolsep}{2pt}
\caption{Controls added one group at a time to the unadjusted model, and the race-adjusted model,
which adds to the adjusted model the racial and ethnic dissimilarity of the two tracts: posterior means, 95\% credible intervals, and Bayes factors $B_{1,0}$ of the first chain of each fit (Table~\ref{S1:tab:D} pools the four chains of the fits with controls added one group at a time). $\psi$: log odds ratios of enclave and native (EN), mixed and native (MN), and
enclave and mixed (EM) tracts. Contrasts as in Eq~(\ref{eq:contrast}) (E2N, enclave to native). Controls are
logged and standardized, as in the main text, and the dissimilarity is standardized. Median household income,
transit service, population density, and land area are those of the destination tract. $B_{1,0}$: Bayes factor for $H_1$: the quantity above is positive.}\label{S1:tab:C}
\begin{tabular}{lcccccc}
\toprule
 & Unadjusted & + Distance & + Commuting & + Income & Adjusted & Race-adjusted \\ \midrule
$\psi_{\text{EN}}$ & $2.02$ & $0.55$ & $0.53$ & $0.53$ & $0.53$ & $0.04$ \\
 & [$1.86$, $2.18$] & [$0.43$, $0.67$] & [$0.40$, $0.66$] & [$0.41$, $0.65$] & [$0.42$, $0.67$] & [$-0.12$, $0.19$] \\
\quad $B_{1,0}$, $H_1$: $> 0$ & $>$100 & $>$100 & $>$100 & $>$100 & $>$100 & 2.10 \\
$\psi_{\text{MN}}$ & $0.80$ & $0.29$ & $0.28$ & $0.28$ & $0.28$ & $0.11$ \\
 & [$0.65$, $0.92$] & [$0.20$, $0.39$] & [$0.19$, $0.38$] & [$0.18$, $0.38$] & [$0.19$, $0.37$] & [$0.02$, $0.21$] \\
$\psi_{\text{EM}}$ & $0.45$ & $-0.07$ & $-0.08$ & $-0.08$ & $-0.08$ & $-0.21$ \\
 & [$0.33$, $0.58$] & [$-0.16$, $0.02$] & [$-0.17$, $0.02$] & [$-0.17$, $0.01$] & [$-0.17$, $0.02$] & [$-0.30$, $-0.11$] \\
\addlinespace
Contrast E2N & $-0.19$ & $-0.08$ & $-0.05$ & $-0.05$ & $-0.05$ & $0.29$ \\
 & [$-0.30$, $-0.08$] & [$-0.16$, $0.00$] & [$-0.14$, $0.04$] & [$-0.13$, $0.04$] & [$-0.14$, $0.03$] & [$0.18$, $0.39$] \\
Contrast N2E & $0.32$ & $0.40$ & $0.33$ & $0.10$ & $-0.17$ & $0.18$ \\
 & [$0.22$, $0.44$] & [$0.32$, $0.49$] & [$0.24$, $0.42$] & [$-0.04$, $0.24$] & [$-0.32$, $-0.02$] & [$0.03$, $0.34$] \\
Contrast E2E & $2.16$ & $0.88$ & $0.80$ & $0.58$ & $0.31$ & $0.50$ \\
 & [$2.03$, $2.29$] & [$0.79$, $0.97$] & [$0.71$, $0.89$] & [$0.44$, $0.73$] & [$0.16$, $0.46$] & [$0.36$, $0.64$] \\
N2E minus E2N & $0.51$ & $0.49$ & $0.38$ & $0.15$ & $-0.12$ & $-0.11$ \\
 & [$0.43$, $0.59$] & [$0.41$, $0.56$] & [$0.30$, $0.45$] & [$0.01$, $0.28$] & [$-0.25$, $0.03$] & [$-0.25$, $0.02$] \\
\quad $B_{1,0}$, $H_1$: $> 0$ & $>$100 & $>$100 & $>$100 & 55 & 0.06 & 0.07 \\
\addlinespace
Distance &  & $-2.17$ & $-2.08$ & $-2.08$ & $-2.08$ & $-2.06$ \\
 &  & [$-2.19$, $-2.16$] & [$-2.10$, $-2.06$] & [$-2.10$, $-2.06$] & [$-2.10$, $-2.06$] & [$-2.08$, $-2.03$] \\
Commuters &  &  & $0.24$ & $0.24$ & $0.23$ & $0.23$ \\
 &  &  & [$0.22$, $0.27$] & [$0.22$, $0.27$] & [$0.21$, $0.26$] & [$0.20$, $0.25$] \\
Median household income &  &  &  & $-0.32$ & $-0.12$ & $-0.12$ \\
 &  &  &  & [$-0.46$, $-0.17$] & [$-0.26$, $0.02$] & [$-0.28$, $0.03$] \\
Transit service &  &  &  &  & $1.05$ & $1.05$ \\
 &  &  &  &  & [$0.89$, $1.22$] & [$0.89$, $1.23$] \\
Population density &  &  &  &  & $0.54$ & $0.53$ \\
 &  &  &  &  & [$0.12$, $0.93$] & [$0.08$, $0.98$] \\
Land area &  &  &  &  & $1.04$ & $1.03$ \\
 &  &  &  &  & [$0.60$, $1.48$] & [$0.53$, $1.51$] \\
Racial and ethnic dissimilarity &  &  &  &  &  & $-0.15$ \\
 &  &  &  &  &  & [$-0.18$, $-0.13$] \\
\bottomrule
\end{tabular}
\end{table}

\subsection{Four chains}\label{S1:sec:four-chains}
\noindent
To check that the sampler reaches the same posterior distribution from different random seeds, we ran the unadjusted,
adjusted, and race-adjusted models and the three fits with controls added one group at a time in three more chains, with
the same settings. Chain 1 is the fit of Tables~\ref{S1:tab:A} and \ref{S1:tab:B} and of the main text. Table~\ref{S1:tab:D} gives the log odds ratios of each
chain and the potential scale reduction factor $\hat{R}$ of Gelman and Rubin~\cite{gelman_inference_1992}, which we compute over the four chains
for every regression and variance parameter, contrast, and log odds ratio. Values close to 1 mean that the chains sample
the same distribution. The largest $\hat{R}$ is 1.003, and the posterior means of the log odds
ratios of the four chains of each model differ by at most 0.01 (at most 0.005 for the fits with controls added one
group at a time, whose chains Table~\ref{S1:tab:D} pools). In chains 2 to 4, 25 of the 381 Geweke statistics of the identified
quantities exceed 2 in absolute value, against about 17 expected by chance. Five exceed 3, the largest $-$4.01 for
the variance of the sender effects in one chain of the unadjusted model. Because $\hat{R}$ stays at or below 1.003 for
every quantity, we take these values to reflect stretches of correlated samples rather than chains that have not
converged.

\medskip\noindent
Two checks concern the draw of the latent variables of the tracts paired with themselves. The adjusted model has the same
likelihood for the pairs of different tracts in a second parametrization. In it, the types of tracts enter as covariates
of the origin and of the destination, with indicators of the four types of pairs between enclave and mixed tracts in
place of the eight indicators of the types of pairs. Without the draw, the two parametrizations reach different posteriors, with
$\psi_{\text{EN}}$ of 0.65 and 0.15 and $\hat{R}$ of 9.6 over one chain of each. With the draw, $\hat{R}$ over two chains
of each is 1.00 for each of the nine quantities we compared, the three log odds ratios, three contrasts, and three
variances. The log odds ratios of the adjusted and race-adjusted models differ by at most 0.02 from those of the tobit
model with fixed effects for origin and destination tracts (see Section~\ref{S1:sec:spatial-dependence}), which uses only the pairs of
different tracts.

\begin{table}[htbp]
\centering\footnotesize
\setlength{\tabcolsep}{4pt}
\caption{Four chains: posterior means and 95\% credible intervals of the log odds ratios, the lowest
effective sample size (ESS) and the largest absolute Geweke statistic over the identified parameters of each chain (of
the four chains, for the pooled fits), and the largest potential scale reduction factor $\hat{R}$ over the four chains, with the upper limit of its 95\% interval in parentheses.}\label{S1:tab:D}
\begin{tabular}{lccccc}
\toprule
 & $\psi_{\text{EN}}$ & $\psi_{\text{MN}}$ & $\psi_{\text{EM}}$ & Lowest ESS & Largest $|$Geweke$|$ \\ \midrule
\multicolumn{6}{l}{\textbf{Unadjusted model}} \\
\quad Chain 1 & $2.02$ [$1.86$, $2.18$] & $0.80$ [$0.65$, $0.92$] & $0.45$ [$0.33$, $0.58$] & 696 & $1.46$ \\
\quad Chain 2 & $2.02$ [$1.85$, $2.17$] & $0.79$ [$0.66$, $0.92$] & $0.45$ [$0.33$, $0.58$] & 584 & $1.43$ \\
\quad Chain 3 & $2.02$ [$1.85$, $2.19$] & $0.80$ [$0.67$, $0.93$] & $0.45$ [$0.34$, $0.59$] & 660 & $4.01$ \\
\quad Chain 4 & $2.02$ [$1.84$, $2.18$] & $0.79$ [$0.67$, $0.92$] & $0.45$ [$0.33$, $0.58$] & 900 & $3.15$ \\
\quad Largest $\hat{R}$ (upper limit) & \multicolumn{5}{l}{$1.002$ ($1.005$)} \\
\addlinespace
\multicolumn{6}{l}{\textbf{Adjusted model}} \\
\quad Chain 1 & $0.53$ [$0.42$, $0.67$] & $0.28$ [$0.19$, $0.37$] & $-0.08$ [$-0.17$, $0.02$] & 787 & $1.32$ \\
\quad Chain 2 & $0.52$ [$0.40$, $0.65$] & $0.28$ [$0.19$, $0.37$] & $-0.08$ [$-0.18$, $0.01$] & 790 & $2.20$ \\
\quad Chain 3 & $0.52$ [$0.41$, $0.64$] & $0.28$ [$0.18$, $0.37$] & $-0.08$ [$-0.17$, $0.01$] & 682 & $2.17$ \\
\quad Chain 4 & $0.53$ [$0.40$, $0.67$] & $0.28$ [$0.19$, $0.38$] & $-0.08$ [$-0.17$, $0.01$] & 681 & $3.03$ \\
\quad Largest $\hat{R}$ (upper limit) & \multicolumn{5}{l}{$1.003$ ($1.011$)} \\
\addlinespace
\multicolumn{6}{l}{\textbf{Race-adjusted model}} \\
\quad Chain 1 & $0.04$ [$-0.12$, $0.19$] & $0.11$ [$0.02$, $0.21$] & $-0.21$ [$-0.30$, $-0.11$] & 725 & $1.56$ \\
\quad Chain 2 & $0.04$ [$-0.11$, $0.18$] & $0.12$ [$0.01$, $0.22$] & $-0.21$ [$-0.31$, $-0.12$] & 872 & $1.48$ \\
\quad Chain 3 & $0.04$ [$-0.11$, $0.18$] & $0.11$ [$0.01$, $0.21$] & $-0.22$ [$-0.31$, $-0.12$] & 675 & $2.38$ \\
\quad Chain 4 & $0.04$ [$-0.11$, $0.19$] & $0.11$ [$0.03$, $0.21$] & $-0.21$ [$-0.31$, $-0.12$] & 807 & $3.07$ \\
\quad Largest $\hat{R}$ (upper limit) & \multicolumn{5}{l}{$1.003$ ($1.010$)} \\
\addlinespace
\multicolumn{6}{l}{\textbf{Controls added one group at a time, four chains pooled}} \\
\quad + Distance & $0.55$ [$0.43$, $0.68$] & $0.29$ [$0.20$, $0.39$] & $-0.07$ [$-0.16$, $0.02$] & 673 & $3.06$ \\
\quad + Commuting & $0.53$ [$0.40$, $0.65$] & $0.28$ [$0.19$, $0.37$] & $-0.08$ [$-0.17$, $0.02$] & 513 & $2.25$ \\
\quad + Income & $0.53$ [$0.40$, $0.65$] & $0.28$ [$0.19$, $0.37$] & $-0.08$ [$-0.17$, $0.01$] & 565 & $2.57$ \\
\quad Largest $\hat{R}$ (upper limit) & \multicolumn{5}{l}{Distance $1.001$ ($1.005$), Commuting $1.002$ ($1.006$), Income $1.003$ ($1.007$)} \\
\bottomrule
\end{tabular}
\end{table}

\subsection{Row-rank likelihood}\label{S1:sec:row-rank-likelihood}
\noindent
In a sensitivity analysis of the censoring floor of the tobit models, we refit the unadjusted, adjusted, and
race-adjusted models with a row-rank likelihood~\cite{hoff_dyadic_2015}. The row-rank likelihood uses only the order of the relational strengths within
each origin tract, so it needs no floor. It absorbs the sending levels of the tracts, so the model has no intercept and
no sender effects. Its residual variance is fixed at 1, so its coefficients are not on the scale of the tobit models,
and we compare only their signs and relative sizes. The coefficients have a g-prior with $g = N$, which holds the
information of one pair. The variance of the receiver effects has an inverse-gamma prior with the weight of one tract,
and the dyadic correlation the arc-sine prior of the tobit models. In Table~\ref{S1:tab:E}, the data provide decisive evidence
supporting $H_1: \psi_{\text{EN}} > 0$ in the unadjusted, adjusted, and race-adjusted models. The controls lower its
posterior mean by 62\% (from 0.50 to 0.19), against 74\% in the tobit models. With the racial and ethnic
dissimilarity, it falls to 0.09 (95\% CI [0.03, 0.15]). This reduction, 0.10 (95\% CI [0.03, 0.17]), is 53\% of
the value in the adjusted model, against about nine tenths with the tobit likelihood. How much of the association the
dissimilarity removes therefore depends on how the model treats the pairs with little or no time. The two likelihoods agree on the signs of $\psi_{\text{EN}}$ and $\psi_{\text{MN}}$, but not on the sign of $\psi_{\text{EM}}$ in the adjusted model. It is slightly positive with the row-rank likelihood ($B_{1,0} = 40$) and slightly negative with the tobit likelihood ($B_{1,0} = 0.06$, Table~\ref{S1:tab:B}). The two likelihoods agree on the signs of the controls of the destination: income has a negative coefficient, and
transit service, density, and land area have positive ones. The credible interval of the coefficient of income excludes
zero with the row-rank likelihood and includes it with the tobit likelihood (Table~\ref{S1:tab:C}). The race-adjusted fit has one
chain with the settings above. Its lowest ESS is 800, and its largest absolute Geweke statistic is 2.27.

\begin{table}[htbp]
\centering\footnotesize
\setlength{\tabcolsep}{3.5pt}
\caption{The unadjusted, adjusted, and race-adjusted models with the row-rank likelihood: posterior
means, 95\% credible intervals, and Bayes factors $B_{1,0}$ for $H_1: \psi > 0$. Controls are logged and standardized,
and the dissimilarity is standardized.}\label{S1:tab:E}
\begin{tabular}{lcccccc}
\toprule
 & \multicolumn{2}{c}{Unadjusted model} & \multicolumn{2}{c}{Adjusted model} & \multicolumn{2}{c}{Race-adjusted model} \\
 & Mean [95\% CI] & $B_{1,0}$ & Mean [95\% CI] & $B_{1,0}$ & Mean [95\% CI] & $B_{1,0}$ \\ \midrule
$\psi_{\text{EN}}$ & $0.50$ [$0.45$, $0.55$] & $>$100 & $0.19$ [$0.14$, $0.24$] & $>$100 & $0.09$ [$0.03$, $0.15$] & $>$100 \\
$\psi_{\text{MN}}$ & $0.18$ [$0.15$, $0.22$] & $>$100 & $0.07$ [$0.03$, $0.10$] & $>$100 & $0.04$ [$-0.00$, $0.07$] & 35 \\
$\psi_{\text{EM}}$ & $0.14$ [$0.11$, $0.18$] & $>$100 & $0.03$ [$0.00$, $0.07$] & 40 & $0.01$ [$-0.04$, $0.04$] & 1.50 \\
\addlinespace
Distance &  &  & $-0.41$ [$-0.42$, $-0.41$] & & $-0.41$ [$-0.41$, $-0.40$] & \\
Commuters &  &  & $0.09$ [$0.08$, $0.10$] & & $0.09$ [$0.08$, $0.10$] & \\
Median household income &  &  & $-0.07$ [$-0.11$, $-0.04$] & & $-0.07$ [$-0.11$, $-0.04$] & \\
Transit service &  &  & $0.31$ [$0.26$, $0.35$] & & $0.31$ [$0.26$, $0.35$] & \\
Population density &  &  & $0.29$ [$0.18$, $0.41$] & & $0.30$ [$0.19$, $0.40$] & \\
Land area &  &  & $0.47$ [$0.37$, $0.59$] & & $0.47$ [$0.37$, $0.58$] & \\
Racial and ethnic dissimilarity &  &  &  &  & $-0.03$ [$-0.04$, $-0.03$] & \\
\bottomrule
\end{tabular}
\end{table}

\subsection{Other specifications}\label{S1:sec:other-specifications}
\noindent
We refit the adjusted and race-adjusted models with other choices of the outcome, the controls, and the model, and the adjusted model with other priors (Table~\ref{S1:tab:F}). Each refit has one chain with the settings above:
\begin{itemize}
\item censoring floors of $10^{-7}$, $10^{-5}$, and $10^{-4}$ in place of $10^{-6}$, which censor 22\%, 41\%, and 60\% of the pairs instead of 29\%, and a floor for each origin tract equal
to what one 45-second interval of a device with the median 9.1 hours of assigned time adds to the relational strength of
that tract, with the logarithm of this floor as a covariate of the origin, which censors 40\% of the pairs,
\item relational strengths from gap thresholds of 20 and 120 minutes in place of 60,
\item a natural cubic spline in log distance with 4 degrees of freedom in place of log distance, and distances between
centers of population with indicators for pairs that cross Lake Washington or need the Vashon Island ferry,
\item the absolute differences in log income and log density between the two tracts, the controls of the adjusted
gravity model of Appendix~\ref{app:S2},
\item a stronger prior, with a g-prior that holds the information of about three pairs and a Wishart prior of the tract
effects with the weight of 40 tracts, and a weaker prior, with the information of about 1/500 of a pair and the weight of
two tracts,
\item multiplicative effects of rank 1 and 2, the products of latent sender and receiver positions of the two tracts of a pair~\cite{hoff_additive_2021}. They describe third-order
dependence, such as the tendency of two tracts connected to the same tract to be connected to each other.
\end{itemize}

\medskip\noindent
In the adjusted model, the posterior mean of $\psi_{\text{EN}}$ ranges from 0.41 to 0.80, and in every refit the data provide decisive evidence supporting $H_1: \psi_{\text{EN}} > 0$. The spline in
log distance and the multiplicative effects raise it, and the income and density differences lower it. In the race-adjusted model, it
ranges from $-$0.10 to 0.39. The data provide decisive evidence supporting $H_1: \psi_{\text{EN}} > 0$ with the spline
in log distance, the income and density differences, and the multiplicative effects. In the main fit and the other
refits, the evidence is at most strong, and the credible interval reaches or includes zero. It is lowest with centers
of population and the lake and ferry indicators, where the data give substantial evidence supporting $H_0$
($B_{1,0} = 0.11$). The directional contrasts
depend more on the floor than the log odds ratios do. The posterior mean of the enclave-to-native contrast ranges from $-$0.37 to 0.07 in the adjusted model, and that of the native-to-enclave contrast
from $-$0.51 to $-$0.02.

\medskip\noindent
The floor bears more on some types of pairs than on others. Table~\ref{S1:tab:G} gives, by type of pair, the share of ordered pairs of tracts with no assigned time, and the share with a
relational strength below $10^{-6}$, which we treat as censored in the network regression. Censoring ranges from 14.2\%
of the pairs among enclave tracts to 36.4\% among native tracts.

\medskip\noindent
To check the fit of the model, we compare five statistics of the observed outcomes with their posterior predictive
distributions (Table~\ref{S1:tab:H}). They are the standard deviations of the row means and of the column means, the dyadic
dependence, which is the correlation between $y_{j,k}$ and $y_{k,j}$, and two measures of third-order dependence. These
two are the average products of the deviations of $y$ from its mean over cyclic and over transitive triads of tracts,
scaled by the cube of its standard deviation~\cite{hoff_additive_2021}. The adjusted model reproduces the dyadic dependence, but its predictive distributions of the two triad
statistics lie below the observed values. With multiplicative effects of rank 1, they include the observed values, and
with rank 2 they lie above them. All three models predict more variation of the row and column means than observed.
Multiplicative effects of rank 1 raise the posterior mean of $\psi_{\text{EN}}$ to 0.63 in the adjusted model and to 0.29 in the race-adjusted model. The
third-order dependence that they describe therefore does not account for the weaker connections between enclave and
native tracts. With the dissimilarity, these fits keep about half of the log odds ratio of the adjusted model, against
less than a tenth in the main fit.

{\footnotesize
\setlength{\tabcolsep}{3pt}
\begin{longtable}{lccccc}
\caption{Other specifications of the adjusted and race-adjusted models: posterior means and 95\%
credible intervals of the log odds ratio of enclave and native tracts, $\psi_{\text{EN}}$, with the Bayes factor $B_{1,0}$
for $H_1: \psi_{\text{EN}} > 0$ in the race-adjusted model, and of the contrasts of enclave-to-native (E2N) and
native-to-enclave (N2E) pairs with native-to-native pairs in the adjusted model. Every posterior sample of $\psi_{\text{EN}}$ in the adjusted model is positive in every refit, so $B_{1,0} > 100$. Main fits: floor $10^{-6}$, gap
threshold 60 minutes, log distance between geographic centers, and the priors of the main text. --: not fitted.}\label{S1:tab:F}\\
\toprule
 & \multicolumn{3}{c}{$\psi_{\text{EN}}$} & \multicolumn{2}{c}{Adjusted model} \\
Specification & Adjusted & Race-adjusted & $B_{1,0}$ & Contrast E2N & Contrast N2E \\ \midrule
\endfirsthead
\toprule
Specification & Adjusted & Race-adjusted & $B_{1,0}$ & Contrast E2N & Contrast N2E \\ \midrule
\endhead
\bottomrule
\endfoot
Main fits & $0.53$ & $0.04$ & 2.10 & $-0.05$ & $-0.17$ \\
 & [$0.42$, $0.67$] & [$-0.12$, $0.19$] &  & [$-0.14$, $0.03$] & [$-0.32$, $-0.02$] \\
Floor $10^{-7}$ & $0.49$ & $-0.02$ & 0.69 & $0.07$ & $-0.02$ \\
 & [$0.34$, $0.63$] & [$-0.19$, $0.14$] &  & [$-0.03$, $0.17$] & [$-0.19$, $0.16$] \\
Floor $10^{-5}$ & $0.54$ & $0.07$ & 6.14 & $-0.15$ & $-0.30$ \\
 & [$0.44$, $0.65$] & [$-0.06$, $0.20$] &  & [$-0.23$, $-0.08$] & [$-0.41$, $-0.17$] \\
Floor $10^{-4}$ & $0.53$ & $0.13$ & 44 & $-0.23$ & $-0.39$ \\
 & [$0.43$, $0.63$] & [$0.00$, $0.26$] &  & [$-0.31$, $-0.16$] & [$-0.49$, $-0.28$] \\
Floor by origin tract & $0.56$ & $0.09$ & 11 & $-0.37$ & $-0.51$ \\
 & [$0.45$, $0.67$] & [$-0.04$, $0.22$] &  & [$-0.45$, $-0.28$] & [$-0.64$, $-0.38$] \\
Gap threshold 20 minutes & $0.50$ & $0.03$ & 1.99 & $-0.07$ & $-0.10$ \\
 & [$0.39$, $0.62$] & [$-0.11$, $0.18$] &  & [$-0.14$, $0.02$] & [$-0.25$, $0.04$] \\
Gap threshold 120 minutes & $0.59$ & $0.06$ & 3.59 & $-0.09$ & $-0.23$ \\
 & [$0.47$, $0.71$] & [$-0.09$, $0.22$] &  & [$-0.17$, $0.00$] & [$-0.38$, $-0.09$] \\
Spline in log distance & $0.63$ & $0.19$ & $>$100 & $-0.23$ & $-0.32$ \\
 & [$0.51$, $0.77$] & [$0.03$, $0.34$] &  & [$-0.31$, $-0.13$] & [$-0.46$, $-0.17$] \\
Centers of population, lake and ferry & $0.50$ & $-0.10$ & 0.11 & $-0.02$ & $-0.13$ \\
 & [$0.38$, $0.62$] & [$-0.24$, $0.05$] &  & [$-0.11$, $0.06$] & [$-0.27$, $0.01$] \\
Income and density differences & $0.41$ & $0.20$ & $>$100 & $0.03$ & $-0.07$ \\
 & [$0.29$, $0.54$] & [$0.06$, $0.35$] &  & [$-0.05$, $0.12$] & [$-0.21$, $0.08$] \\
Stronger prior & $0.52$ & -- &  & $-0.05$ & $-0.17$ \\
 & [$0.40$, $0.64$] &  &  & [$-0.13$, $0.04$] & [$-0.31$, $-0.02$] \\
Weaker prior & $0.53$ & -- &  & $-0.05$ & $-0.16$ \\
 & [$0.41$, $0.65$] &  &  & [$-0.13$, $0.04$] & [$-0.30$, $-0.01$] \\
Multiplicative effects, rank 1 & $0.63$ & $0.29$ & $>$100 & $-0.07$ & $-0.17$ \\
 & [$0.52$, $0.75$] & [$0.14$, $0.44$] &  & [$-0.15$, $0.01$] & [$-0.30$, $-0.02$] \\
Multiplicative effects, rank 2 & $0.80$ & $0.39$ & $>$100 & $-0.02$ & $-0.13$ \\
 & [$0.68$, $0.91$] & [$0.24$, $0.54$] &  & [$-0.10$, $0.06$] & [$-0.28$, $0.03$] \\
\end{longtable}}

\begin{table}[htbp]
\centering\small
\caption{Ordered pairs of tracts without assigned time and with a relational strength below $10^{-6}$ (censored in the network regression), by type of pair (percent).}\label{S1:tab:G}
\begin{tabular}{lrrr}
\toprule
Type of pair & Pairs & No time & Censored \\ \midrule
E2E & 9,702 & 8.0 & 14.2 \\
E2M & 19,602 & 15.3 & 23.8 \\
E2N & 9,900 & 24.1 & 33.5 \\
M2E & 19,602 & 13.9 & 21.1 \\
M2M & 39,006 & 20.4 & 29.3 \\
M2N & 19,800 & 27.1 & 35.7 \\
N2E & 9,900 & 19.3 & 28.5 \\
N2M & 19,800 & 25.3 & 34.5 \\
N2N & 9,900 & 28.7 & 36.4 \\
All pairs & 157,212 & 20.3 & 28.8 \\
\bottomrule
\end{tabular}
\end{table}

\begin{table}[htbp]
\centering\footnotesize
\setlength{\tabcolsep}{4pt}
\caption{Posterior predictive checks of the adjusted model without and with multiplicative effects:
observed statistics of the outcome $y$, and medians and 95\% intervals of their posterior predictive distributions. SD:
standard deviation.}\label{S1:tab:H}
\begin{tabular}{lcccc}
\toprule
Statistic & Observed & No multiplicative effects & Rank 1 & Rank 2 \\ \midrule
SD of the row means & 0.732 & 0.803 [0.787, 0.819] & 0.791 [0.776, 0.806] & 0.778 [0.764, 0.794] \\
SD of the column means & 1.620 & 1.701 [1.685, 1.719] & 1.692 [1.676, 1.707] & 1.680 [1.664, 1.696] \\
Dyadic dependence & 0.463 & 0.458 [0.450, 0.465] & 0.453 [0.446, 0.460] & 0.444 [0.437, 0.451] \\
Cyclic triad dependence & 0.078 & 0.069 [0.067, 0.072] & 0.076 [0.073, 0.078] & 0.082 [0.080, 0.084] \\
Transitive triad dependence & 0.088 & 0.083 [0.080, 0.085] & 0.090 [0.088, 0.092] & 0.098 [0.096, 0.101] \\
\bottomrule
\end{tabular}
\end{table}

\subsection{Spatial dependence}\label{S1:sec:spatial-dependence}
\noindent
The models treat the sender and receiver effects of the tracts as independent draws from a bivariate normal
distribution. Nearby tracts, however, have similar effects. We measure this with Moran's $I$ of the posterior mean
effects, with each tract's six nearest tracts as neighbors (row-standardized weights between tract centers). Moran's
$I$ ranges from 0.16 to 0.39 in the controls-only, unadjusted, and adjusted models, and every value is statistically
significant at the 5\% level (permutation $p \le 0.001$). In the adjusted model, it stays at 0.39 for the sender effects
and 0.16 for the receiver effects after we remove the mean of each type of tract. Nearby tracts share part of their
sending and receiving levels, so the tracts are not independent observations. We allow for this dependence in two
ways: a delete-one-cluster jackknife, which does not describe it, and a conditional autoregressive prior for the tract
effects, which does (next section).

\medskip\noindent
To obtain intervals that allow for this dependence, we use a delete-one-cluster jackknife~\cite{efron_introduction_1993}. We refit the adjusted
and race-adjusted models 40 times, each time without the tracts of one of the 40 clusters of neighboring tracts of the
spatial block bootstrap of Appendix~\ref{app:S2}. With $\hat{\xi}_{(c)}$ the posterior mean of a quantity without cluster $c$ and $\bar{\xi}$ the average of the 40 posterior means, the jackknife standard error is
\begin{equation*}
\text{SE} = \left\{\frac{39}{40}\sum_{c=1}^{40}\left(\hat{\xi}_{(c)} - \bar{\xi}\right)^2\right\}^{1/2},
\end{equation*}
and the 95\% interval is the posterior mean of the full fit plus or minus $t_{39,\,0.975} = 2.02$ times the standard
error (Table~\ref{S1:tab:I}). The jackknife standard errors of the log odds ratios are 2 to 5 times their posterior standard deviations. In the
adjusted model, the interval of $\psi_{\text{EN}}$ excludes zero, from 0.07 to 0.99, and in the race-adjusted model it includes zero, from $-$0.76 to 0.83. The intervals of the
enclave-to-native and native-to-enclave contrasts, of their difference, and of the cyclic asymmetry include zero in both
models. The reduction of $\psi_{\text{EN}}$ by the dissimilarity, the posterior mean of the adjusted model minus that of
the race-adjusted model, is 0.49, with a jackknife interval from $-$0.12 to 1.11. The interval of the coefficient of
the dissimilarity includes zero, from $-$0.34 to 0.04. These intervals cannot show how much of the association the
dissimilarity accounts for.

\medskip\noindent
A tobit model with fixed effects for origin and destination tracts in place of the random sender and receiver effects
needs no assumption about the distribution of the tract effects. We fit it to the outcome of the network regression by
maximum likelihood, with the expectation-maximization algorithm, with log distance and log commuting, or with these and the dissimilarity. The
fixed effects absorb the characteristics of the destination. Its log odds ratio of enclave and native tracts is 0.53 with the controls of the adjusted model (jackknife interval 0.07 to 0.99) and 0.03 with the dissimilarity ($-$0.76 to 0.81). These estimates and intervals are close to those of the adjusted
and race-adjusted models.

{\footnotesize
\setlength{\tabcolsep}{3pt}
\begin{longtable}{lccccc}
\caption{Delete-one-cluster jackknife over the 40 clusters of tracts: posterior means, 95\%
credible intervals, and posterior standard deviations (SD) of the full fits, jackknife standard errors (SE), and
jackknife 95\% intervals. Reduction: the posterior mean of the adjusted model minus that of the race-adjusted
model, with the jackknife of the 40 paired refits. Last rows: tobit model with fixed effects for origin and destination
tracts, with its maximum-likelihood estimates in the column of posterior means and jackknife standard errors and
intervals. --: not available.}\label{S1:tab:I}\\
\toprule
Quantity & Posterior mean & 95\% CI & Posterior SD & Jackknife SE & Jackknife 95\% interval \\ \midrule
\endfirsthead
\toprule
Quantity & Posterior mean & 95\% CI & Posterior SD & Jackknife SE & Jackknife 95\% interval \\ \midrule
\endhead
\bottomrule
\endfoot
\multicolumn{6}{l}{\textbf{Adjusted model}} \\
\quad $\psi_{\text{EN}}$ & $0.53$ & [$0.42$, $0.67$] & $0.063$ & $0.227$ & ($0.07$, $0.99$) \\
\quad $\psi_{\text{MN}}$ & $0.28$ & [$0.19$, $0.37$] & $0.048$ & $0.108$ & ($0.07$, $0.50$) \\
\quad $\psi_{\text{EM}}$ & $-0.08$ & [$-0.17$, $0.02$] & $0.048$ & $0.142$ & ($-0.36$, $0.21$) \\
\quad Contrast E2E & $0.31$ & [$0.16$, $0.46$] & $0.076$ & $0.471$ & ($-0.64$, $1.26$) \\
\quad Contrast E2N & $-0.05$ & [$-0.14$, $0.03$] & $0.044$ & $0.359$ & ($-0.78$, $0.67$) \\
\quad Contrast N2E & $-0.17$ & [$-0.32$, $-0.02$] & $0.074$ & $0.272$ & ($-0.72$, $0.38$) \\
\quad Contrast N2E minus contrast E2N & $-0.12$ & [$-0.25$, $0.03$] & $0.072$ & $0.389$ & ($-0.90$, $0.67$) \\
\quad Cyclic asymmetry & $0.00$ & [$-0.02$, $0.02$] & $0.009$ & $0.019$ & ($-0.04$, $0.04$) \\
\quad Distance & $-2.08$ & [$-2.10$, $-2.06$] & $0.011$ & $0.135$ & ($-2.36$, $-1.81$) \\
\addlinespace
\multicolumn{6}{l}{\textbf{Race-adjusted model}} \\
\quad $\psi_{\text{EN}}$ & $0.04$ & [$-0.12$, $0.19$] & $0.081$ & $0.394$ & ($-0.76$, $0.83$) \\
\quad $\psi_{\text{MN}}$ & $0.11$ & [$0.02$, $0.21$] & $0.049$ & $0.167$ & ($-0.22$, $0.45$) \\
\quad $\psi_{\text{EM}}$ & $-0.21$ & [$-0.30$, $-0.11$] & $0.048$ & $0.147$ & ($-0.51$, $0.08$) \\
\quad Contrast E2N & $0.29$ & [$0.18$, $0.39$] & $0.056$ & $0.410$ & ($-0.54$, $1.12$) \\
\quad Contrast N2E & $0.18$ & [$0.03$, $0.34$] & $0.080$ & $0.306$ & ($-0.44$, $0.80$) \\
\quad Contrast N2E minus contrast E2N & $-0.11$ & [$-0.25$, $0.02$] & $0.070$ & $0.387$ & ($-0.89$, $0.67$) \\
\quad Cyclic asymmetry & $0.00$ & [$-0.02$, $0.02$] & $0.010$ & $0.019$ & ($-0.04$, $0.04$) \\
\quad Distance & $-2.06$ & [$-2.08$, $-2.03$] & $0.011$ & $0.143$ & ($-2.34$, $-1.77$) \\
\quad Racial and ethnic dissimilarity & $-0.15$ & [$-0.18$, $-0.13$] & $0.013$ & $0.094$ & ($-0.34$, $0.04$) \\
\addlinespace
\multicolumn{6}{l}{\textbf{Reduction by the dissimilarity}} \\
\quad $\psi_{\text{EN}}$ & $0.49$ & -- & $0.103$ & $0.304$ & ($-0.12$, $1.11$) \\
\quad $\psi_{\text{MN}}$ & $0.17$ & -- & $0.069$ & $0.112$ & ($-0.06$, $0.40$) \\
\addlinespace
\multicolumn{6}{l}{\textbf{Tobit model with fixed effects for origin and destination tracts}} \\
\quad $\psi_{\text{EN}}$, controls of the adjusted model & $0.53$ & -- & -- & $0.227$ & ($0.07$, $0.99$) \\
\quad $\psi_{\text{MN}}$, controls of the adjusted model & $0.28$ & -- & -- & $0.106$ & ($0.07$, $0.50$) \\
\quad $\psi_{\text{EN}}$, with the dissimilarity & $0.03$ & -- & -- & $0.390$ & ($-0.76$, $0.81$) \\
\quad Racial and ethnic dissimilarity & $-0.16$ & -- & -- & $0.093$ & ($-0.35$, $0.03$) \\
\end{longtable}}

\subsection{A conditional autoregressive prior for the tract effects}\label{S1:sec:a-conditional-autoregressive-prior-for-the-tract-effects}
\noindent
The jackknife allows for spatial dependence without describing it. To describe the similarity of neighboring tracts,
we refit the adjusted and race-adjusted models with a conditional autoregressive (CAR) prior for the sender and receiver
effects~\cite{besag_bayesian_1991,leroux_estimation_1999}. Let $W$ be the $397 \times 397$ matrix with $W_{j,l} = 1$ when tract $l$ is among the six tracts whose
centers of population are nearest to that of tract $j$, or $j$ among the six nearest to $l$, and $W_{j,l} = 0$
otherwise. Let $D$ be the diagonal matrix of the numbers of neighbors, $d_j = \sum_l W_{j,l}$. The $397 \times 2$ matrix
whose rows are the effects $(a_j, b_j)$ has a matrix-normal distribution with row precision matrix
\begin{equation*}
Q(\lambda) = (1 - \lambda)\, \boldsymbol{I} + \lambda\, (D - W)
\end{equation*}
and column covariance matrix $\Sigma$, the form of Leroux et al.~\cite{leroux_estimation_1999}. Given the effects of the other tracts, those of
tract $j$ are normal, with mean $\lambda \sum_l W_{j,l} (a_l, b_l)^{\top} / (1 - \lambda + \lambda d_j)$ and covariance
matrix $\Sigma / (1 - \lambda + \lambda d_j)$. The spatial parameter $\lambda$ lies between 0 and 1. With
$\lambda = 0$, the effects of different tracts are independent, as in Eq~(\ref{eq:ame2}). As $\lambda$ approaches 1,
the prior approaches the intrinsic CAR prior of Besag et al.~\cite{besag_bayesian_1991}, under which the effects of a tract are centered at the
mean of the effects of its neighbors.

\medskip\noindent
We give $\lambda$ a uniform prior on $0, 0.01, \ldots, 0.99$ and $\Sigma^{-1}$ the Wishart prior of the main models. The
covariates, the censoring floor, and the other priors are those of the main models. The amen package has no spatial
prior, so we wrote a Gibbs sampler in R. It draws the latent variables of the censored pairs, the coefficients jointly
with the tract effects, the residual variance, $\Sigma$, and $\lambda$ from their full conditional distributions, the
last on its grid. It draws the dyadic correlation with the Metropolis--Hastings step of the amen package. The sampler
works only with the pairs of different tracts, so it needs no latent variables for the tracts paired with themselves.
Each fit has one chain with the settings above. To check the sampler, we run it with $\lambda$ fixed at 0, which gives
the models of the main text. The posterior means of these fits differ from those of the main fits by at most 0.02
(Table~\ref{S1:tab:J} and Tables~\ref{S1:tab:B}, \ref{S1:tab:C}, and \ref{S1:tab:I}). Over the four fits, the lowest ESS is 563, and the largest absolute Geweke statistic
is 3.04.

\medskip\noindent
The posterior mean of $\lambda$ is 0.55 (95\% CI [0.38, 0.76]) in the adjusted model and 0.56 (95\% CI [0.39, 0.76])
in the race-adjusted model, so the effects of neighboring tracts are similar. The CAR prior, however, leaves the log
odds ratios and their credible intervals nearly unchanged. In the adjusted model, the posterior mean of
$\psi_{\text{EN}}$ is 0.53 (95\% CI [0.40, 0.65]), with a posterior standard deviation of 0.062, against 0.063 with
$\lambda = 0$. In the race-adjusted model, it is 0.02 (95\% CI [$-$0.12, 0.17]), and the evidence supporting
$H_1: \psi_{\text{EN}} > 0$ is not worth more than a bare mention ($B_{1,0} = 1.53$). The CAR prior widens the credible
interval of the native-to-enclave contrast, whose posterior standard deviation rises by 20\% to 28\%. In the adjusted
model, this interval includes zero, and the Bayes factor for $H_1: \delta_{\text{N2E}} < 0$ falls to 4.36, substantial
evidence, from 99 in the main fit. The coefficients of distance and commuting do not change. Those of the
characteristics of the destination do, because they trade off against the receiving levels of neighboring tracts. The
coefficient of income becomes more negative, and its credible interval excludes zero.

\medskip\noindent
The jackknife standard errors of the log odds ratios remain two to five times their posterior standard deviations
under the CAR prior (Table~\ref{S1:tab:I}). The extra uncertainty that the jackknife shows therefore does not come from the
similarity of the effects of neighboring tracts, which the CAR prior describes. It reflects features of the data that
neither prior describes, such as dependence among pairs of nearby tracts or differences in the association between parts
of the county.

\begin{table}[htbp]
\centering\footnotesize
\setlength{\tabcolsep}{3pt}
\caption{The adjusted and race-adjusted models with independent tract effects ($\lambda = 0$) and
with the conditional autoregressive (CAR) prior, fitted with our sampler: posterior means and 95\% credible intervals,
posterior standard deviations of two quantities, and Bayes factors $B_{1,0}$. The fits with $\lambda = 0$ reproduce the
main fits. Contrasts: Eq~(\ref{eq:contrast}). Controls are logged and standardized, and the dissimilarity is
standardized. --: not in the model.}\label{S1:tab:J}
\begin{tabular}{lcccc}
\toprule
 & \multicolumn{2}{c}{Adjusted model} & \multicolumn{2}{c}{Race-adjusted model} \\
 & $\lambda = 0$ & CAR prior & $\lambda = 0$ & CAR prior \\ \midrule
Spatial parameter $\lambda$ & -- & $0.55$ [$0.38$, $0.76$] & -- & $0.56$ [$0.39$, $0.76$] \\
$\psi_{\text{EN}}$ & $0.53$ [$0.41$, $0.65$] & $0.53$ [$0.40$, $0.65$] & $0.03$ [$-0.12$, $0.19$] & $0.02$ [$-0.12$, $0.17$] \\
$\psi_{\text{MN}}$ & $0.28$ [$0.18$, $0.37$] & $0.28$ [$0.19$, $0.37$] & $0.11$ [$0.00$, $0.21$] & $0.11$ [$0.01$, $0.20$] \\
$\psi_{\text{EM}}$ & $-0.08$ [$-0.17$, $0.02$] & $-0.08$ [$-0.17$, $0.02$] & $-0.21$ [$-0.30$, $-0.12$] & $-0.22$ [$-0.32$, $-0.13$] \\
Contrast E2N & $-0.05$ [$-0.14$, $0.03$] & $-0.05$ [$-0.14$, $0.03$] & $0.29$ [$0.19$, $0.40$] & $0.30$ [$0.19$, $0.40$] \\
Contrast N2E & $-0.16$ [$-0.31$, $-0.02$] & $-0.08$ [$-0.26$, $0.09$] & $0.18$ [$0.02$, $0.34$] & $0.26$ [$0.07$, $0.46$] \\
Contrast N2E minus E2N & $-0.11$ [$-0.26$, $0.03$] & $-0.03$ [$-0.21$, $0.14$] & $-0.11$ [$-0.24$, $0.04$] & $-0.03$ [$-0.22$, $0.15$] \\
Cyclic asymmetry & $0.00$ [$-0.02$, $0.02$] & $0.00$ [$-0.02$, $0.02$] & $0.00$ [$-0.02$, $0.02$] & $0.00$ [$-0.02$, $0.02$] \\
Distance & $-2.08$ [$-2.10$, $-2.06$] & $-2.09$ [$-2.11$, $-2.07$] & $-2.06$ [$-2.08$, $-2.03$] & $-2.06$ [$-2.08$, $-2.04$] \\
Commuters & $0.23$ [$0.20$, $0.26$] & $0.23$ [$0.20$, $0.26$] & $0.23$ [$0.20$, $0.26$] & $0.22$ [$0.19$, $0.25$] \\
Median household income & $-0.12$ [$-0.27$, $0.03$] & $-0.19$ [$-0.35$, $-0.03$] & $-0.12$ [$-0.27$, $0.02$] & $-0.19$ [$-0.37$, $-0.01$] \\
Transit service & $1.05$ [$0.88$, $1.22$] & $0.86$ [$0.66$, $1.06$] & $1.06$ [$0.88$, $1.22$] & $0.86$ [$0.65$, $1.06$] \\
Population density & $0.54$ [$0.10$, $0.98$] & $0.38$ [$-0.02$, $0.83$] & $0.54$ [$0.14$, $0.97$] & $0.37$ [$-0.06$, $0.83$] \\
Land area & $1.04$ [$0.55$, $1.50$] & $0.88$ [$0.42$, $1.33$] & $1.04$ [$0.59$, $1.54$] & $0.87$ [$0.39$, $1.37$] \\
Racial and ethnic dissimilarity & -- & -- & $-0.15$ [$-0.18$, $-0.13$] & $-0.16$ [$-0.18$, $-0.13$] \\
Dyadic correlation $\rho$ & $0.13$ [$0.12$, $0.13$] & $0.13$ [$0.12$, $0.13$] & $0.13$ [$0.12$, $0.13$] & $0.13$ [$0.12$, $0.13$] \\
\addlinespace
\multicolumn{5}{l}{\textit{Posterior standard deviation}} \\
\quad $\psi_{\text{EN}}$ & 0.063 & 0.062 & 0.077 & 0.076 \\
\quad Contrast N2E & 0.072 & 0.092 & 0.083 & 0.099 \\
\addlinespace
\multicolumn{5}{l}{\textit{Bayes factor $B_{1,0}$}} \\
\quad $H_1: \psi_{\text{EN}} > 0$ & $>$100 & $>$100 & 2.11 & 1.53 \\
\quad $H_1: \delta_{\text{E2N}} < 0$ & 8.09 & 7.33 & $<$0.01 & $<$0.01 \\
\quad $H_1: \delta_{\text{N2E}} < 0$ & $>$100 & 4.36 & 0.01 & $<$0.01 \\
\bottomrule
\end{tabular}
\end{table}

\FloatBarrier

\subsection{A Tweedie mixed model}\label{S1:sec:a-tweedie-mixed-model}
\noindent
The tobit models analyze log relational strengths with a censoring floor and give equal weight to every pair. As a sensitivity analysis of both choices, we fit a Tweedie mixed model to $|\mathcal{D}_j|\,\theta_{j,k}$, the sum over the devices of tract $j$ of their shares of time in tract $k$. Here $|\mathcal{D}_j|$ is the number of devices of tract $j$ and $\theta_{j,k}$ the relational strength. The
Tweedie distribution with a power between 1 and 2 has a mass at zero and a continuous density on the positive values~\cite{jorgensen_exponential_1987},
so the model needs no floor, and pairs with little time carry little weight, as in the gravity models. The model has a
log link and the offset $\log |\mathcal{D}_j|$, so that its coefficients are on the scale of log relational strengths. Its
covariates are those of the adjusted or race-adjusted model, and it has crossed normal random effects for origin and
destination tracts, with and without a normal random effect for each unordered pair of tracts. We fit it by maximum likelihood, with the Laplace
approximation, with the glmmTMB package for R~\cite{brooks_glmmtmb_2017}, and we compute the log odds ratios from the coefficients of the
types of tract pairs as in Eq~(\ref{eq:psi}). The confidence intervals use the standard errors of the fit, which do
not allow for spatial dependence.

\medskip\noindent
With the controls of the adjusted model, the log odds ratio of enclave and native tracts is 0.46 (95\% confidence interval 0.34 to 0.57) with the pair effect and 0.40 (0.33 to 0.48) without it (Table~\ref{S1:tab:K}). Both lie between
the estimates of the adjusted gravity model and of the adjusted network regression. With the dissimilarity, it is 0.12 ($-$0.02 to 0.25) and 0.04 ($-$0.05 to 0.13), and neither estimate is
statistically significant at the 5\% level.

\begin{table}[htbp]
\centering\footnotesize
\setlength{\tabcolsep}{4pt}
\caption{Tweedie mixed models of the summed shares of time that the devices of a tract spend in another tract:
estimates and 95\% confidence intervals. Controls are logged and standardized, and the dissimilarity is
standardized. Transit service, median household income, population density, and land area are those of the destination
tract.}\label{S1:tab:K}
\begin{tabular}{lcccc}
\toprule
 & \multicolumn{2}{c}{With the pair effect} & \multicolumn{2}{c}{Without the pair effect} \\
 & Adjusted & Race-adjusted & Adjusted & Race-adjusted \\ \midrule
$\psi_{\text{EN}}$ & $0.46$ & $0.12$ & $0.40$ & $0.04$ \\
 & ($0.34$, $0.57$) & ($-0.02$, $0.25$) & ($0.33$, $0.48$) & ($-0.05$, $0.13$) \\
$\psi_{\text{MN}}$ & $0.23$ & $0.11$ & $0.21$ & $0.08$ \\
 & ($0.15$, $0.32$) & ($0.02$, $0.21$) & ($0.15$, $0.27$) & ($0.02$, $0.14$) \\
$\psi_{\text{EM}}$ & $-0.04$ & $-0.14$ & $0.00$ & $-0.10$ \\
 & ($-0.13$, $0.04$) & ($-0.22$, $-0.05$) & ($-0.05$, $0.05$) & ($-0.16$, $-0.05$) \\
Distance & $-1.48$ & $-1.46$ & $-1.02$ & $-1.00$ \\
 & ($-1.50$, $-1.46$) & ($-1.48$, $-1.44$) & ($-1.03$, $-1.01$) & ($-1.02$, $-0.99$) \\
Commuters & $0.09$ & $0.09$ & $0.20$ & $0.20$ \\
 & ($0.07$, $0.11$) & ($0.07$, $0.11$) & ($0.19$, $0.22$) & ($0.18$, $0.21$) \\
Racial and ethnic dissimilarity &  & $-0.11$ &  & $-0.11$ \\
 &  & ($-0.13$, $-0.08$) &  & ($-0.12$, $-0.09$) \\
Transit service & $0.80$ & $0.80$ & $0.37$ & $0.37$ \\
 & ($0.67$, $0.92$) & ($0.67$, $0.93$) & ($0.28$, $0.45$) & ($0.28$, $0.46$) \\
Median household income & $-0.33$ & $-0.35$ & $-0.25$ & $-0.27$ \\
 & ($-0.43$, $-0.23$) & ($-0.45$, $-0.25$) & ($-0.32$, $-0.19$) & ($-0.34$, $-0.20$) \\
Population density & $1.15$ & $1.14$ & $0.80$ & $0.80$ \\
 & ($0.84$, $1.46$) & ($0.83$, $1.45$) & ($0.59$, $1.01$) & ($0.58$, $1.01$) \\
Land area & $1.80$ & $1.80$ & $1.21$ & $1.21$ \\
 & ($1.49$, $2.11$) & ($1.49$, $2.11$) & ($1.00$, $1.42$) & ($1.00$, $1.42$) \\
\addlinespace
Tweedie power & $1.77$ & $1.77$ & $1.82$ & $1.82$ \\
Dispersion & $1.02$ & $1.02$ & $2.20$ & $2.19$ \\
\bottomrule
\end{tabular}
\end{table}

\FloatBarrier

\begin{table}[htbp]
\centering\small
\caption{Contrasts with native-to-native pairs: posterior means and 95\% credible intervals of the contrasts, Eq~(\ref{eq:contrast}), by type of origin (rows) and destination (columns) in the unadjusted and adjusted models. Under independent tract effects, the Bayes factors of $H_1: \delta_s < 0$ for the enclave-to-native and native-to-enclave contrasts of the adjusted model are 8.18 and 99. The credible intervals do not allow for spatial dependence (Table~\ref{S1:tab:I}).}\label{S1:tab:L}
\begin{tabular}{lccc}
\toprule
Origin & To enclave & To mixed & To native \\ \midrule
\multicolumn{4}{l}{\textbf{Unadjusted model}} \\
Enclave & $2.16$ [2.03, 2.29] & $0.91$ [0.82, 1.01] & $-0.19$ [$-$0.30, $-$0.08] \\
Mixed & $1.26$ [1.17, 1.37] & $0.47$ [0.38, 0.56] & $-0.24$ [$-$0.34, $-$0.13] \\
Native & $0.32$ [0.22, 0.44] & $-0.09$ [$-$0.19, 0.01] & $0$ (baseline) \\
\addlinespace
\multicolumn{4}{l}{\textbf{Adjusted model}} \\
Enclave & $0.31$ [0.16, 0.46] & $0.11$ [0.01, 0.21] & $-0.05$ [$-$0.14, 0.03] \\
Mixed & $0.13$ [$-$0.01, 0.27] & $-0.15$ [$-$0.25, $-$0.04] & $-0.15$ [$-$0.22, $-$0.07] \\
Native & $-0.17$ [$-$0.32, $-$0.02] & $-0.28$ [$-$0.39, $-$0.17] & $0$ (baseline) \\
\bottomrule
\end{tabular}
\end{table}

\FloatBarrier

\FloatBarrier
\section{Data quality, sensitivity analyses, and other analyses}\label{app:S2}
\setcounter{table}{0}\renewcommand{\thetable}{B\arabic{table}}
\setcounter{figure}{0}\renewcommand{\thefigure}{B\arabic{figure}}
\setcounter{equation}{0}\renewcommand{\theequation}{B.\arabic{equation}}

In this appendix, we give the details of the data checks, sensitivity analyses, and other analyses that the main text
summarizes, in three groups: data quality, sensitivity analyses, and other analyses. All the quantities we report are
aggregates over tracts or over thousands of devices.

\medskip\noindent

\textbf{Terms used throughout}

\begin{itemize}
\item \textit{Enclave (E), mixed (M), and native (N) tracts}: the quarter of tracts with the highest foreign-born
shares, the middle half, and the quarter with the lowest. E2N denotes a pair from an enclave to a native tract.
\item \textit{Assigned time}: the time between pings that the estimator of the main text, Eq~(\ref{eq:cpt}), assigns to places.
\item \textit{Relational strength} from tract $j$ to tract $k$: the average share of their assigned time that the
residents of $j$ spend in $k$.
\item \textit{Connection} from one tract to another: how much time the residents of the first spend in the second. The relational strength measures it.
\item \textit{Time away from home}: time spent outside the home tract.
\item \textit{Exposure measure} $S_j$ of tract $j$: the foreign-born share of its residents' surroundings, the tracts where they live or spend time. As in the main text, $\pi_k$ is the foreign-born share of tract $k$ and $r_k$ its number of residents.
\item \textit{County gap}: how much more foreign-born the surroundings of the average foreign-born resident are than
those of the average native-born resident. It is 7.24 percentage points by residence (the \textit{residential gap}) and 1.86 away from home (the \textit{gap away from home}).
\item \textit{Benchmark}: the foreign-born share of residents' surroundings away from home that a model of time use
predicts without any association between the foreign-born shares of origins and destinations. The \textit{gravity benchmark}
uses distance, population, and jobs. The \textit{margin-preserving benchmark} keeps the time that each tract sends and
receives and removes that association. The \textit{distance-based benchmark} of Zhang and Cheng~\cite{zhang_mobility-based_2025} weights
destinations by population and inverse distance raised to a fixed power. We call the gravity benchmark, its variants without jobs and with distance only, and the margin-preserving benchmark the four \textit{fitted benchmarks}, because we fit them to the relational strengths away from home. The \textit{geographic benchmarks} are the gravity benchmark, the distance-based benchmark, and their variants, which distance and the population and jobs of destinations alone set. \textit{Augmented benchmarks} add commuting or racial and ethnic dissimilarity to the gravity benchmark, so geography alone does not set them.
\item \textit{Excess}: the gap away from home minus the county gap under a benchmark.
\item \textit{Departure}: the observed foreign-born share of the places a tract's residents visit (\textit{trips out}),
or of the home tracts of its visitors (\textit{visitors in}), minus the same share under a benchmark.
\item \textit{Model names}: as in the main text, the \textit{unadjusted} models hold only the types of tract pairs,
the \textit{adjusted} models add all controls, and the \textit{race-adjusted} models add to the adjusted models the
racial and ethnic dissimilarity of the two tracts. This applies to the network regressions and to the gravity models.
\item \textit{Log odds ratio} $\psi$: how much stronger connections within two types of tracts are than connections
between them, beyond the sending and receiving levels of the types. It is $\psi_{\text{EN}}$ for enclave and native
tracts, $\psi_{\text{MN}}$ for mixed and native, and $\psi_{\text{EM}}$ for enclave and mixed. It is zero when there is
no difference, and $\psi^{\text{grav}}$ is its counterpart in the gravity models of the relational strengths.
\item \textit{Sensitivity analysis}: an analysis repeated under an alternative to one of our choices. We keep ``check'' for the verification of data or estimates.
\end{itemize}

We give shares in percent and differences of shares in percentage points, unless we state otherwise. ACS: American
Community Survey, 2015--2019 estimates. SD: standard deviation.

\FloatBarrier
\subsection{Data quality}\label{S2:sec:data-quality}

\FloatBarrier
\subsubsection{Pings, devices, and coverage}\label{S2:sec:pings-devices-and-coverage}

\begin{figure}[htbp]
\centering\includegraphics{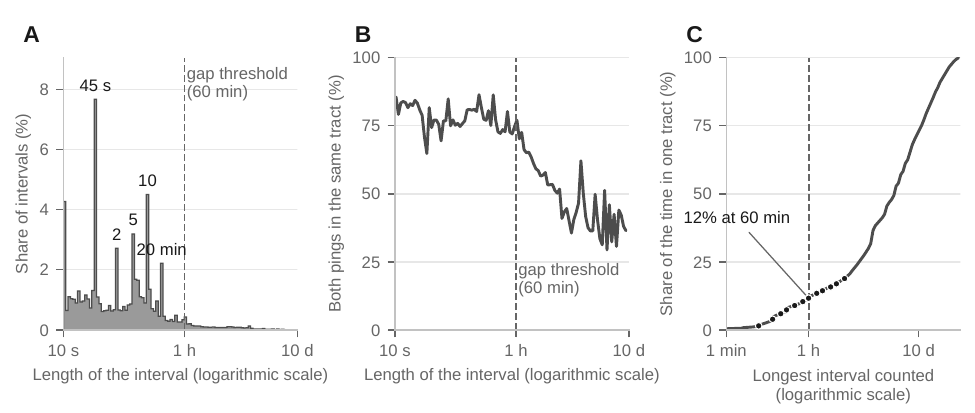}
\caption{\textbf{Intervals between consecutive pings.}
A: Distribution of the length of the intervals between consecutive pings of the same device, for the devices with an estimated home in King County. Bins have equal width on a logarithmic scale, and intervals of 10 seconds or shorter are not shown. B: Share of the intervals whose two pings are in the same census tract. C: Share of the time in intervals with both pings in the same tract that comes from intervals no longer than a given length, with dots at the thresholds computed exactly. The dashed lines mark the gap threshold of 60 minutes.}\label{S2:fig:A}
\end{figure}

\begin{figure}[htbp]
\centering\includegraphics{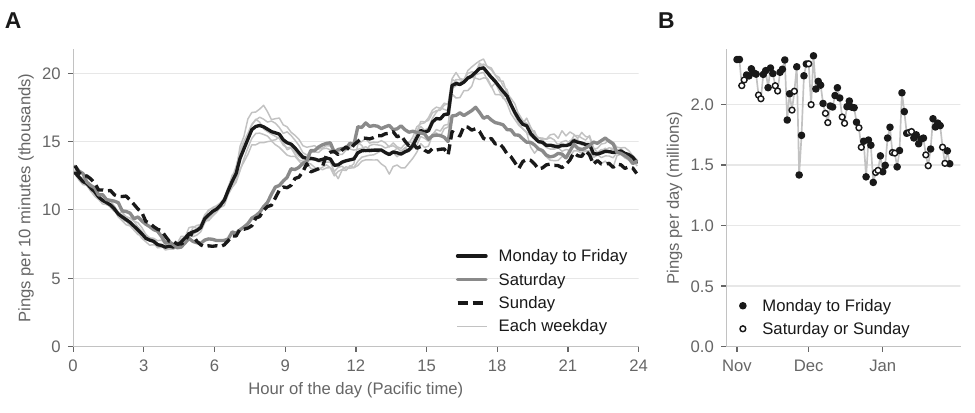}
\caption{\textbf{Pings by time of day and over the study period.}
A: Mean number of pings recorded in each 10-minute interval of the day, in Pacific time, for Monday to Friday (with each weekday in gray), Saturday, and Sunday. B: Pings per day. Pings in King County from the devices with an estimated home in the county. Panel A leaves out the two partial days at the ends of the period and the day daylight saving time ended (November 4, 2018). It leaves out the holidays of the periods of the day and week: Thanksgiving and the day after, December 24, 25, and 31, January 1, and Martin Luther King Jr. Day.}\label{S2:fig:B}
\end{figure}

\noindent We check the quality of the location data in three ways. Fig~\ref{S2:fig:A} shows how long devices go between consecutive
pings. We chose the gap threshold of 60 minutes from it: up to an hour, the share of intervals whose two pings lie in
the same tract stays between about 65\% and 85\%, and beyond an hour it falls (panel B). Intervals of at most 60 minutes
hold 12\% of the time between consecutive pings in the same tract (panel C). The estimator therefore leaves out most of
the time between pings, the time of the long gaps in which the location of a device is unknown. Fig~\ref{S2:fig:B} shows when pings are recorded. Their number
jumps every day at 4 p.m., midnight in Coordinated Universal Time, because the data are assembled by day. We treat the
intervals that span the jump like any other.

\begin{figure}[htbp]
\centering\includegraphics{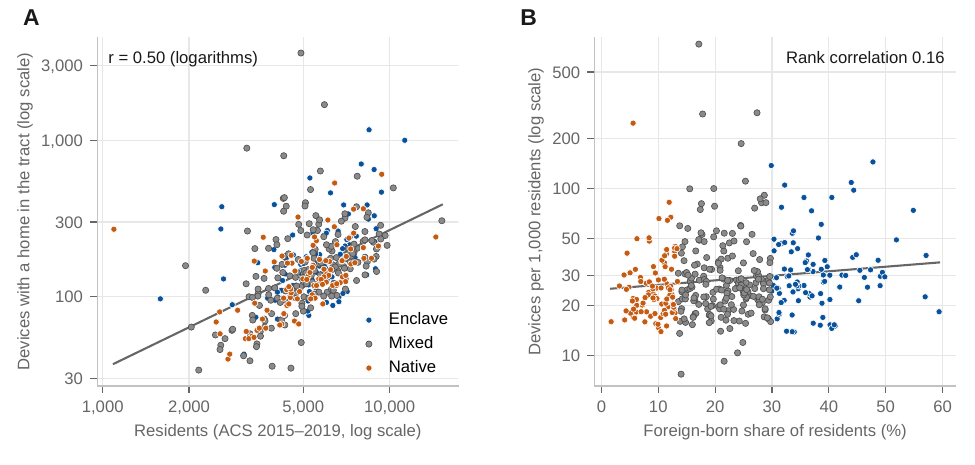}
\caption{\textbf{Mobile devices and residents by census tract.} A: Number of devices with an estimated home in each tract against the tract's population (logarithmic scales), with the least-squares line. $r$: Pearson correlation coefficient of the logarithms. B: Coverage, devices per 1,000 residents (logarithmic scale), against the foreign-born share of residents, with the least-squares line of the logarithm of coverage. Rank correlation: Spearman. Data: SafeGraph (75,314 devices with at least one hour of assigned time) and the 2015--2019 American Community Survey.}\label{S2:fig:C}
\end{figure}

In Fig~\ref{S2:fig:C}, we compare the number of devices with an estimated home in each tract with the tract's population. Across
tracts, the logarithm of the number of devices rises with the logarithm of the population, with a slope of 0.89 and a
correlation of 0.50. Coverage, the number of devices analyzed per 1,000 residents, rises only weakly with the
foreign-born share of a tract (Spearman rank correlation 0.16, spatial-bootstrap interval 0.03 to 0.30). Its median is 30 in enclave tracts, 25 in mixed tracts,
and 23 in native tracts. To see what this difference reflects, we regress the logarithm of coverage across tracts on the foreign-born share, alone and with the logarithms of median household income, population density, and land area. Alone, each 10 percentage points of foreign-born share go with 6.5\% higher coverage (95\% confidence interval 1.9\% to 11.2\%, heteroskedasticity-robust, and spatial-bootstrap interval 1.7\% to 12.3\%). With the other three covariates held fixed, the association disappears ($-$0.2\%, spatial-bootstrap interval $-$4.7\% to 6.3\%), and coverage falls by 0.59\% for each 1\% of income (spatial-bootstrap interval 0.46\% to 0.70\%). Adding the non-Hispanic White share leaves neither share statistically significant at the 5\% level. Coverage therefore follows tract income rather than nativity. One downtown tract has 735 devices per 1,000 residents, against a median of 26 over all tracts,
which suggests that some estimated homes are wrong (see the next section, Estimated homes and night-time tracts).

\FloatBarrier
\noindent\textit{Pings dropped.} The devices with an estimated home in King County have 201.6 million pings in Washington. Before estimating time, we drop two kinds of pings. Of the total, 1.5\% have a reported horizontal accuracy worse than 100 m. The median tract covers 2.8 km\textsuperscript{2} of land, so such a ping may lie in a neighboring tract. Another 0.11\% are isolated jumps, pings that the device reaches from the previous ping and leaves toward the next at more than 50 m per second. We keep the remaining 198.4 million pings.

\subsubsection{Estimated homes and night-time tracts}\label{S2:sec:estimated-homes-and-night-time-tracts}

\noindent In this section, we check the homes that SafeGraph estimates for the devices from their pings. For each
device, we find its night-time tract, the tract where it spends the most assigned time from 10 p.m. to 9 a.m. Of the
51,904 devices with at least one hour of assigned time at night, 46.1\% have their night-time tract as their estimated
home tract. This share is 42.7\% for the devices with an estimated home in an enclave tract, 45.0\% in a mixed tract, and
53.7\% in a native tract. With land area, population density, and coverage held fixed, this agreement is 2.9 percentage points lower in
enclave than in native tracts (95\% confidence interval 0.4 to 5.5). Phones record few pings at night, and a night-time
tract can differ from the home tract for reasons other than a wrong home, such as night work or overnight stays, so
disagreement does not show which tract is wrong.

We repeat the main measures in two ways (Table~\ref{S2:tab:A}): for the 23,914 devices whose night-time tract is their estimated home
tract (agree), and for the devices observed at night, with their night-time tract as their home (night-time home). Every
tract has at least 10 devices in each version. With all devices, every populated tract has at least 34. The measures away from home, their excess over the fitted benchmarks, the
departures of native tracts, and the log odds ratios of the gravity models without the racial and ethnic dissimilarity
change little. With spatial-bootstrap intervals (40 clusters), the excess, the departure of the trips out of native tracts from the gravity benchmark, and these log odds ratios exclude zero in both versions, as they do for all devices. With 20 clusters, the interval of the excess over the gravity benchmark of the night-time version reaches below zero ($-$0.04 to 0.64). Holding the dissimilarity fixed removes about a third of the log odds ratio for these devices, against half for all devices, and the intervals of this reduction include zero in all three versions. The comparison of out-degrees
does not hold. In both versions, residents of enclave tracts spend about the same share of their time outside their home
tract as residents of native tracts, and less of their daytime (9 a.m. to 10 p.m.). With all devices, the out-degree of enclave tracts is 5.7 percentage points above that of native tracts (95\% confidence interval 2.7 to 8.6, heteroskedasticity-robust). With the type of tract and the logarithm of land area held fixed, the association of the out-degree with the logarithm of population density is not statistically significant at the 5\% level ($-$2.0 percentage points per standard deviation, 95\% confidence interval $-$5.8 to 1.7). With all devices, and with the
logarithm of coverage held fixed in addition to land area, the difference in out-degree falls from 3.6 to 1.9
percentage points (95\% confidence interval $-$0.02 to 3.75, spatial-bootstrap interval $-$0.4 to 5.0, Table~\ref{S2:tab:H}).
Leaving out as an origin the downtown tract with 735 devices per 1,000 residents changes the measures little. Leaving
out the 43 tracts with more than twice the median coverage raises the county gap away from home from 1.86 to 2.03
points, but leaves its excess over the benchmarks and the log odds ratio nearly unchanged (lower panel of Table~\ref{S2:tab:A}).

\begin{table}[htbp]
\centering\small
\caption{The main measures with homes checked against night-time tracts.
Agree: devices whose night-time tract (most assigned time from 10 p.m. to 9 a.m.) is their estimated home tract. Night-time home: devices observed at night, with the night-time tract as home. This version counts devices by their night-time tract, so it includes a few with an estimated home in the county's one tract without residents. Gaps, excesses, and departures in percentage points. $\psi^{\text{grav}}_{\text{EN}}$: gravity models of Table~\ref{S2:tab:G}. Reduction: adjusted minus race-adjusted gravity model. Below the estimates: spatial-bootstrap 95\% intervals (40 clusters, as in Table~\ref{S2:tab:H}), except for the out-degree. Out-degree: enclave minus native tracts, with the logarithm of land area held fixed, and 95\% confidence intervals (heteroskedasticity-robust). Daytime: 9 a.m. to 10 p.m. Lower panel: all devices, with some origins left out. G: gravity benchmark. MP: margin-preserving benchmark.}\label{S2:tab:A}
\setlength{\tabcolsep}{3.5pt}
\begin{tabular}{|>{\raggedright\arraybackslash}p{2.6in}|>{\centering\arraybackslash}p{1.15in}|>{\centering\arraybackslash}p{1.15in}|>{\centering\arraybackslash}p{1.15in}|}
\hline
 & \textbf{All devices (main)} & \textbf{Agree} & \textbf{Night-time home} \\ \hline
Devices & 75,314 & 23,914 & 51,916 \\ \hline
Time in the home tract, enclave and native tracts (\%) & 40.2, 45.9 & 79.1, 79.8 & 72.1, 72.9 \\ \hline
County gap, away from home & 1.86\newline{\scriptsize (1.25, 2.52)} & 1.94\newline{\scriptsize (1.27, 2.68)} & 1.73\newline{\scriptsize (1.14, 2.39)} \\ \hline
Excess over the gravity benchmark & 0.45\newline{\scriptsize (0.18, 0.62)} & 0.43\newline{\scriptsize (0.06, 0.67)} & 0.39\newline{\scriptsize (0.04, 0.60)} \\ \hline
Excess over the margin-preserving benchmark & 0.48\newline{\scriptsize (0.23, 0.62)} & 0.43\newline{\scriptsize (0.12, 0.65)} & 0.47\newline{\scriptsize (0.16, 0.66)} \\ \hline
Trips out minus gravity benchmark, enclave tracts & 0.3\newline{\scriptsize ($-$0.2, 0.7)} & 0.1\newline{\scriptsize ($-$0.5, 0.5)} & 0.1\newline{\scriptsize ($-$0.4, 0.5)} \\ \hline
Trips out minus gravity benchmark, native tracts & $-$1.6\newline{\scriptsize ($-$2.4, $-$0.7)} & $-$1.9\newline{\scriptsize ($-$2.7, $-$0.8)} & $-$1.9\newline{\scriptsize ($-$2.6, $-$0.6)} \\ \hline
Trips out minus margin-preserving benchmark, enclave tracts & 0.8\newline{\scriptsize (0.2, 1.1)} & 0.8\newline{\scriptsize (0.1, 1.1)} & 0.9\newline{\scriptsize (0.2, 1.3)} \\ \hline
Trips out minus margin-preserving benchmark, native tracts & $-$1.2\newline{\scriptsize ($-$1.8, $-$0.5)} & $-$1.1\newline{\scriptsize ($-$1.8, $-$0.3)} & $-$1.2\newline{\scriptsize ($-$1.9, $-$0.5)} \\ \hline
$\psi^{\text{grav}}_{\text{EN}}$, gravity model with distance & 0.48\newline{\scriptsize (0.17, 0.86)} & 0.54\newline{\scriptsize (0.23, 1.00)} & 0.50\newline{\scriptsize (0.19, 0.94)} \\ \hline
$\psi^{\text{grav}}_{\text{EN}}$, with distance and commuting & 0.41\newline{\scriptsize (0.12, 0.75)} & 0.43\newline{\scriptsize (0.14, 0.86)} & 0.40\newline{\scriptsize (0.11, 0.80)} \\ \hline
$\psi^{\text{grav}}_{\text{EN}}$, adjusted gravity model & 0.36\newline{\scriptsize (0.07, 0.64)} & 0.40\newline{\scriptsize (0.12, 0.80)} & 0.37\newline{\scriptsize (0.09, 0.75)} \\ \hline
$\psi^{\text{grav}}_{\text{EN}}$, race-adjusted gravity model & 0.18\newline{\scriptsize ($-$0.16, 0.51)} & 0.26\newline{\scriptsize ($-$0.06, 0.65)} & 0.23\newline{\scriptsize ($-$0.04, 0.56)} \\ \hline
Reduction by the dissimilarity & 0.18\newline{\scriptsize ($-$0.04, 0.47)} & 0.15\newline{\scriptsize ($-$0.07, 0.48)} & 0.15\newline{\scriptsize ($-$0.07, 0.46)} \\ \hline
Out-degree, all hours & 3.6\newline{\scriptsize (0.9, 6.3)} & $-$0.3\newline{\scriptsize ($-$1.3, 0.7)} & $-$0.5\newline{\scriptsize ($-$1.9, 0.8)} \\ \hline
Out-degree, daytime & 2.4\newline{\scriptsize ($-$0.1, 4.8)} & $-$1.6\newline{\scriptsize ($-$3.1, $-$0.2)} & $-$3.7\newline{\scriptsize ($-$5.5, $-$1.8)} \\ \hline
\end{tabular}

\medskip
\begin{tabular}{|>{\raggedright\arraybackslash}p{2.6in}|c|c|c|c|}
\hline
\textbf{Origins left out} & \textbf{Gap} & \textbf{Excess, G} & \textbf{Excess, MP} & $\psi^{\text{grav}}_{\text{EN}}$\textbf{, with distance} \\ \hline
None (main) & 1.86 & 0.45 & 0.48 & 0.48 \\ \hline
The tract with the highest coverage & 1.86 & 0.44 & 0.48 & 0.47 \\ \hline
The 43 tracts with more than twice the median coverage & 2.03 & 0.45 & 0.47 & 0.48 \\ \hline
\end{tabular}
\end{table}

\FloatBarrier

\FloatBarrier
\subsubsection{Allocating the time between pings}\label{S2:sec:allocating-the-time-between-pings}

\noindent In this section, we examine how the allocation of the time between pings affects the measures. Our
estimator, the conservative proportional-time estimator of the main text (CPT in Table~\ref{S2:tab:B}), discards transitions:
intervals of at most 60 minutes whose two pings lie in different tracts. Counted by the midpoint rule, transitions hold
15.7\% of a device's time in the county on average. We recompute the main measures under four other rules (Table~\ref{S2:tab:B}):

\begin{itemize}
\item the midpoint rule gives half of each transition to each of its two tracts,
\item two rules give all of it to the first or to the second tract,
\item the neighbor correction moves a ping to the tract of its two neighbors when both lie in the same other tract
within 60 minutes of it, and the ping lies within its reported accuracy of a tract boundary. It moves 0.16\% of the
pings.
\end{itemize}

All rules use the same devices and the same gap threshold. The last rows of Table~\ref{S2:tab:B} show how much each rule changes the
relational strengths, by the total variation, half the sum of the absolute differences from CPT over the destinations of
an origin tract, averaged over origin tracts or at its largest. Counting transitions lowers the share of time in the
home tract slightly, but the measures away from home barely change.

Two other quantities describe the quality of the data. Positioning error matters little at the scale of tracts: on
average over devices, 87.3\% of the assigned time comes from intervals whose two pings lie farther from a tract boundary
than their reported accuracy, with nearly the same share for each type of tract. We measure distances to boundaries on
the grid of about 40 by 55 m that we use to place pings in tracts. Time outside King County, counted like assigned time,
is 7.1\% of a device's time on average, similar for each type of tract, and we do not distribute it among tracts.

\begin{table}[htbp]
\centering\small
\caption{The main measures under other allocations of the time between pings.
75,314 devices with at least one hour of assigned time in the county. CPT: the conservative proportional-time estimator of the main text. Shares are means over tracts. Gaps, excesses, departures, and total variation in percentage points.}\label{S2:tab:B}
\setlength{\tabcolsep}{3.5pt}
\begin{tabular}{|>{\raggedright\arraybackslash}p{2.55in}|*{5}{>{\centering\arraybackslash}p{0.7in}|}}
\hline
\textbf{Measure} & \textbf{CPT (main)} & \textbf{Mid\-point} & \textbf{First tract} & \textbf{Second tract} & \textbf{Neighbor correction} \\ \hline
Time in the home tract, enclave tracts (\%) & 40.2 & 38.0 & 38.2 & 37.8 & 40.2 \\ \hline
Time in the home tract, native tracts (\%) & 45.9 & 43.4 & 43.7 & 43.0 & 45.9 \\ \hline
Time in the home tract, all tracts (\%) & 43.5 & 41.1 & 41.3 & 40.8 & 43.5 \\ \hline
Away from home, enclave tracts (\%) & 28.0 & 28.1 & 28.1 & 28.1 & 28.0 \\ \hline
Away from home, native tracts (\%) & 20.5 & 20.6 & 20.6 & 20.6 & 20.5 \\ \hline
Enclave minus native, away from home & 7.46 & 7.50 & 7.47 & 7.53 & 7.47 \\ \hline
County gap, away from home & 1.86 & 1.87 & 1.86 & 1.88 & 1.86 \\ \hline
County gap, all time & 4.13 & 4.01 & 4.02 & 4.00 & 4.13 \\ \hline
Excess over the gravity benchmark & 0.45 & 0.44 & 0.44 & 0.44 & 0.45 \\ \hline
Excess over the margin-preserving benchmark & 0.48 & 0.48 & 0.47 & 0.48 & 0.48 \\ \hline
Trips out minus gravity benchmark, enclave tracts & 0.32 & 0.37 & 0.39 & 0.34 & 0.32 \\ \hline
Trips out minus gravity benchmark, native tracts & $-$1.61 & $-$1.54 & $-$1.52 & $-$1.56 & $-$1.61 \\ \hline
$\psi^{\text{grav}}_{\text{EN}}$, gravity model with distance & 0.48 & 0.47 & 0.47 & 0.47 & 0.48 \\ \hline
Change in relational strengths, mean total variation & -- & 4.7 & 4.7 & 5.5 & 0.1 \\ \hline
Change in relational strengths, largest total variation & -- & 8.0 & 7.5 & 10.7 & 0.6 \\ \hline
Change in away-from-home shares, mean total variation & -- & 6.5 & 6.7 & 7.6 & 0.2 \\ \hline
\end{tabular}
\end{table}

\FloatBarrier
\subsubsection{Choices in estimating time}\label{S2:sec:choices-in-estimating-time}

\noindent In this section, we examine in sensitivity analyses whether the results depend on how we estimate time from the pings. We repeat the
main measures (Table~\ref{S2:tab:C}) with

\begin{itemize}
\item gap thresholds of 20, 30, or 120 minutes instead of 60,
\item no gap threshold, so that all the time between the first and last ping of each run of consecutive pings in the
same tract counts,
\item at least 5, 10, or 25 hours of assigned time per device instead of 1,
\item the time of a tract's residents pooled instead of averaged over devices, which gives more weight to the devices observed longest and keeps every device with any assigned time.
\end{itemize}

\noindent The minimum of one hour removes 42\% of the 130,352 devices with any assigned time but less than 0.6\% of the assigned time.

The measures of time away from home and the departure of the trips out of native tracts barely change. Their excess over the fitted benchmarks stays within about a quarter of its main value and is largest with pooled time. We fit the benchmarks of each variant to its own relational strengths. The share of time in the home
tract, and with it the gap over all time, depends more on these choices.

\begin{table}[htbp]
\centering\small
\caption{Measures under other estimation choices. Away: away-from-home measure. Excess: observed county gap away from home minus the gap under the gravity (G) or margin-preserving (MP) benchmark, each fitted to the relational strengths of the variant. Home: residents' share of time in the home tract. All time: county gap over all time. Native trips out: departure of the trips out of residents of native tracts from the gravity benchmark of the variant. Pooled time: every device with any assigned time.}\label{S2:tab:C}
\setlength{\tabcolsep}{3.5pt}
\begin{tabular}{lrrrrrrrrr}
\toprule
 & & \multicolumn{2}{c}{Away} & \multicolumn{2}{c}{Excess} & \multicolumn{2}{c}{Home} & All time & Native \\
Gap threshold and devices & Devices & E$-$N & Gap & G & MP & E & N & gap & trips out \\ \midrule
60 min, at least 1 h (main) & 75,314 & 7.5 & 1.86 & 0.45 & 0.48 & 40.2 & 45.9 & 4.13 & $-$1.6 \\
30 min, at least 1 h & 67,939 & 7.5 & 1.87 & 0.44 & 0.48 & 40.1 & 45.7 & 4.13 & $-$1.6 \\
60 min, at least 5 h & 46,635 & 7.6 & 1.89 & 0.49 & 0.52 & 43.5 & 49.1 & 4.32 & $-$1.6 \\
60 min, at least 10 h & 36,427 & 7.7 & 1.91 & 0.53 & 0.55 & 45.3 & 51.2 & 4.43 & $-$1.6 \\
60 min, at least 25 h & 26,650 & 7.6 & 1.88 & 0.51 & 0.55 & 48.3 & 53.5 & 4.56 & $-$1.6 \\
20 min, at least 1 h & 63,485 & 7.5 & 1.87 & 0.43 & 0.47 & 40.1 & 45.6 & 4.12 & $-$1.6 \\
120 min, at least 1 h & 81,371 & 7.4 & 1.86 & 0.46 & 0.49 & 40.1 & 45.6 & 4.12 & $-$1.6 \\
No gap threshold, at least 1 h & 112,210 & 8.1 & 2.00 & 0.54 & 0.53 & 41.9 & 49.6 & 4.35 & $-$1.7 \\
60 min, pooled time & 130,352 & 7.8 & 1.97 & 0.57 & 0.61 & 54.5 & 60.4 & 4.95 & $-$1.6 \\
\bottomrule
\end{tabular}
\end{table}

\FloatBarrier
\subsubsection{Share of time in the home tract}\label{S2:sec:share-of-time-in-the-home-tract}

\noindent The measure over all time, home tract included, averages the residential and away-from-home measures,
weighted by the share of time spent in the home tract. Phones record this share poorly, and some estimated homes are wrong: it averages 43.5\% over tracts and 39\% over devices, far less than survey respondents spend at home (see the Limitations of the main text). In Table~\ref{S2:tab:D}, we give the measure
over all time if every tract had the same share of time at home, $h$. The larger this share, the closer the measure
comes to residential segregation.

\begin{table}[htbp]
\centering\small
\caption{County gap over all time, relative to the residential gap, and difference between enclave and native tracts, for a common share of time in the home tract.}\label{S2:tab:D}
\begin{tabular}{rrrr}
\toprule
$h$ & County gap & Relative gap & E$-$N \\ \midrule
0.3 & 3.47 & 0.48 & 13.8 \\
0.4 & 4.01 & 0.55 & 16.0 \\
0.5 & 4.55 & 0.63 & 18.1 \\
0.6 & 5.09 & 0.70 & 20.2 \\
0.7 & 5.63 & 0.78 & 22.4 \\
0.8 & 6.17 & 0.85 & 24.5 \\
\bottomrule
\end{tabular}
\end{table}

\FloatBarrier
\subsubsection{Sampling variation}\label{S2:sec:sampling-variation}

\noindent To describe how much the measures would change with another sample of devices, we use a bootstrap over
devices (Table~\ref{S2:tab:E}). Each of 1,000 replicates gives every device a random weight drawn from a Poisson distribution with
mean 1, which resamples the devices of every tract. In each replicate, we recompute the relational strengths and refit
the gravity benchmarks, with and without jobs, so the intervals of the departures include the uncertainty of the
benchmarks. The intervals are narrow. They reflect only the sampling of devices, not errors in the census estimates
(see Section~\ref{S2:sec:error-of-the-acs-estimates}, below) or in the estimated homes.

\begin{table}[htbp]
\centering\small
\caption{Bootstrap estimates and 95\% percentile intervals (percent or percentage points, relative gaps as fractions).}\label{S2:tab:E}
\begin{tabular}{lrc}
\toprule
Quantity & Estimate & 95\% interval \\ \midrule
All time, enclave tracts & 31.88 & (31.75, 32.01) \\
All time, mixed tracts & 23.32 & (23.24, 23.39) \\
All time, native tracts & 15.39 & (15.25, 15.52) \\
All time, enclave minus native & 16.49 & (16.31, 16.67) \\
All time, county gap & 4.13 & (4.08, 4.17) \\
All time, relative gap & 0.570 & (0.564, 0.576) \\
Away from home, enclave tracts & 28.00 & (27.82, 28.19) \\
Away from home, mixed tracts & 24.80 & (24.66, 24.93) \\
Away from home, native tracts & 20.54 & (20.33, 20.75) \\
Away from home, enclave minus native & 7.46 & (7.16, 7.75) \\
Away from home, county gap & 1.86 & (1.79, 1.93) \\
Away from home, relative gap & 0.257 & (0.248, 0.266) \\
Out-degree, enclave minus native & 5.67 & (4.68, 6.63) \\
Gravity benchmark, county gap & 1.41 & (1.39, 1.43) \\
Observed gap over gravity benchmark gap, minus 1 & 31.79 & (27.42, 36.32) \\
Observed gap over benchmark without jobs, minus 1 & 33.66 & (29.21, 38.30) \\
Trips out minus gravity benchmark, enclave tracts & 0.32 & (0.14, 0.50) \\
Visitors in minus gravity benchmark, enclave tracts & 1.41 & (1.23, 1.59) \\
Trips out minus gravity benchmark, native tracts & $-$1.61 & ($-$1.82, $-$1.41) \\
Visitors in minus gravity benchmark, native tracts & $-$1.35 & ($-$1.54, $-$1.12) \\
Trips out minus benchmark without jobs, enclave tracts & 1.48 & (1.30, 1.67) \\
Trips out minus benchmark without jobs, native tracts & $-$0.41 & ($-$0.62, $-$0.21) \\
Time away, enclave residents in enclave tracts & 40.31 & (39.54, 41.05) \\
Time away, enclave residents in native tracts & 12.43 & (11.93, 12.93) \\
Time away, native residents in enclave tracts & 19.68 & (18.96, 20.39) \\
Time away, native residents in native tracts & 33.47 & (32.55, 34.30) \\
Native residents in enclave tracts, observed over gravity benchmark, minus 1 & $-$19.65 & ($-$22.55, $-$16.92) \\
\bottomrule
\end{tabular}
\end{table}

\FloatBarrier
\subsubsection{Error of the ACS estimates}\label{S2:sec:error-of-the-acs-estimates}

\noindent To gauge how much the sampling error of the census estimates matters, we redraw every tract's foreign-born
and total populations from normal distributions with the published ACS margins of error (90\% level) in each of 1,000
draws, and we keep the foreign-born population between zero and the total (Table~\ref{S2:tab:F}). We keep the relational strengths
and the gravity benchmark fixed. The types of tracts stay fixed, except in the row in which we reassign them by the
quartiles of each draw.

Sampling error inflates measures of residential segregation, and the residential gap rises in the draws. The measures
away from home barely change, and the trips out of native tracts stay below the gravity benchmark. We correct the
residential gap for this error by subtracting the sampling variance of the tracts' foreign-born shares from their
variance across tracts. The corrected gap is 6.67 percentage points instead of 7.24, so the gap away from home is 28\%
of it instead of 26\%.

In a separate set of 1,000 draws, we reassign the types of tracts in each draw and refit the gravity models of the relational strengths (lower panel of Table~\ref{S2:tab:F}). The relational strengths stay fixed, so these intervals describe only the error of the census estimates. The log odds ratios of enclave and native tracts fall in these draws, from 0.36 to 0.30 on average in the adjusted gravity model, as they would if the redrawn types misclassified some tracts. Our estimates carry the same kind of error, so the sampling error of the census estimates more likely lowers than raises them. The coefficient of the foreign-born difference moves toward zero, from $-$0.059 to $-$0.053.

\begin{table}[htbp]
\centering\small
\caption{Measures with the ACS estimates drawn from their margins of error: means and 95\% intervals over 1,000 draws (percentage points, ratios and shares of tracts in percent). Lower panel: a separate set of 1,000 draws, in which the types of tracts are reassigned and the gravity models of the relational strengths refitted in each draw. Census types: estimates with the published ACS estimates (Table~\ref{S2:tab:G}).}\label{S2:tab:F}
\begin{tabular}{lrc}
\toprule
Quantity & Mean & 95\% interval \\ \midrule
County gap, residence & 8.0 & (7.5, 8.5) \\
County gap, away from home & 1.86 & (1.70, 2.02) \\
County gap, gravity benchmark & 1.41 & (1.27, 1.55) \\
Observed gap over benchmark gap, minus 1 & 31.9 & (26.0, 37.8) \\
Away from home, enclave minus native, types fixed & 7.5 & (7.1, 7.9) \\
Away from home, enclave minus native, types reassigned & 7.2 & (6.6, 7.8) \\
Trips out minus gravity benchmark, enclave tracts & 0.32 & ($-$0.07, 0.69) \\
Trips out minus gravity benchmark, native tracts & $-$1.62 & ($-$1.98, $-$1.27) \\
Visitors in minus gravity benchmark, enclave tracts & 1.41 & (1.31, 1.52) \\
Visitors in minus gravity benchmark, native tracts & $-$1.35 & ($-$1.49, $-$1.21) \\
Tracts that change type & 15.1 & (12.1, 18.1) \\
\bottomrule
\end{tabular}

\medskip
\begin{tabular}{lrrc}
\toprule
Types reassigned in each draw & Census types & Mean & 95\% interval \\ \midrule
$\psi^{\text{grav}}_{\text{EN}}$, gravity model with distance & 0.48 & 0.41 & (0.33, 0.50) \\
$\psi^{\text{grav}}_{\text{EN}}$, with distance and commuting & 0.41 & 0.35 & (0.26, 0.44) \\
$\psi^{\text{grav}}_{\text{EN}}$, adjusted gravity model & 0.36 & 0.30 & (0.21, 0.38) \\
$\psi^{\text{grav}}_{\text{EN}}$, race-adjusted gravity model & 0.18 & 0.11 & ($-$0.00, 0.22) \\
Foreign-born difference model, coefficient per SD & $-$0.059 & $-$0.053 & ($-$0.064, $-$0.042) \\
Tracts that change type & -- & 15.1 & (11.6, 18.6) \\
\bottomrule
\end{tabular}
\end{table}

\FloatBarrier
\subsection{Sensitivity analyses}\label{S2:sec:sensitivity-analyses}

\noindent Table~\ref{S2:tab:X}, at the end of this appendix, lists the sensitivity analyses of the main text and of this appendix.

\FloatBarrier
\subsubsection{Gravity models of the relational strengths}\label{S2:sec:gravity-models-of-the-relational-strengths}

\noindent We fit the gravity models of the main text to both mobility sources (Table~\ref{S2:tab:G}). They are Poisson
pseudo-maximum-likelihood (PPML) regressions of the relational strengths of the ordered pairs of different tracts in
SafeGraph, or of each home tract's shares of stopping devices in Neighborhood Patterns Plus (2019). We compute these
shares like the relational strengths, over all destinations with the home tract included. Each origin and each destination
tract has a fixed effect, which absorbs how much time it sends and receives. The types of tract pairs enter through the
four interactions that remain identified: enclave to enclave, enclave to mixed, mixed to enclave, and mixed to mixed,
with native tracts as the reference. The log odds ratios $\psi^{\text{grav}}$ of the main text combine the coefficients
of these interactions.

We name the models as in the main text. The unadjusted gravity model includes only the types of tract pairs, and the
next models add controls one group at a time:

\begin{itemize}
\item the gravity model with distance adds a natural cubic spline in log distance with 4 degrees of freedom,
\item the gravity model with distance and commuting adds commuting, the logarithm of 1 plus the number of commuters,
\item the adjusted gravity model adds the absolute differences between the two tracts in log median household income
and in log population density,
\item the race-adjusted gravity model adds the racial and ethnic dissimilarity of the two tracts.
\end{itemize}

The foreign-born difference model replaces the types of tract pairs in the adjusted gravity model with the foreign-born
difference, the absolute difference between the foreign-born shares of the two tracts. The joint model of nativity and
race adds the racial and ethnic dissimilarity to the foreign-born difference model.

The racial and ethnic dissimilarity of two tracts is half the sum of the absolute differences between their shares of
five groups: non-Hispanic White, non-Hispanic Black, non-Hispanic Asian, Hispanic, and all other residents. Nativity
and race are closely linked in King County: enclave tracts are 41\% non-Hispanic White, against 80\% in native tracts.
We standardize all covariates except the spline over the pairs. The confidence intervals use dyad-robust standard
errors~\cite{aronow_cluster-robust_2015}, which allow for the dependence among pairs that share a tract.

{\small

\begin{longtable}{lrc}
\caption{PPML gravity models: estimates and 95\% confidence intervals (dyad-robust).}\label{S2:tab:G}\\
\toprule
Model and term & Estimate & 95\% interval \\ \midrule
\endfirsthead
\toprule
Model and term & Estimate & 95\% interval \\ \midrule
\endhead
\bottomrule
\endfoot
\multicolumn{3}{l}{\textit{SafeGraph, shares of time}} \\
\quad Unadjusted gravity model (pair types only) & & \\
\qquad $\psi^{\text{grav}}_{\text{EN}}$, enclave and native & $1.67$ & ($1.29$, $2.05$) \\
\qquad $\psi^{\text{grav}}_{\text{MN}}$, mixed and native & $0.75$ & ($0.51$, $0.98$) \\
\qquad $\psi^{\text{grav}}_{\text{EM}}$, enclave and mixed & $0.47$ & ($0.27$, $0.67$) \\
\quad Gravity model with distance (+ distance spline) & & \\
\qquad $\psi^{\text{grav}}_{\text{EN}}$, enclave and native & $0.48$ & ($0.29$, $0.67$) \\
\qquad $\psi^{\text{grav}}_{\text{MN}}$, mixed and native & $0.26$ & ($0.13$, $0.40$) \\
\qquad $\psi^{\text{grav}}_{\text{EM}}$, enclave and mixed & $0.07$ & ($-0.04$, $0.18$) \\
\quad Gravity model with distance and commuting (+ commuters) & & \\
\qquad $\psi^{\text{grav}}_{\text{EN}}$, enclave and native & $0.41$ & ($0.23$, $0.59$) \\
\qquad $\psi^{\text{grav}}_{\text{MN}}$, mixed and native & $0.24$ & ($0.11$, $0.38$) \\
\qquad $\psi^{\text{grav}}_{\text{EM}}$, enclave and mixed & $0.05$ & ($-0.06$, $0.16$) \\
\qquad Commuters (per SD) & $0.26$ & ($0.20$, $0.32$) \\
\quad Adjusted gravity model (+ income and density differences) & & \\
\qquad $\psi^{\text{grav}}_{\text{EN}}$, enclave and native & $0.36$ & ($0.19$, $0.53$) \\
\qquad $\psi^{\text{grav}}_{\text{MN}}$, mixed and native & $0.21$ & ($0.09$, $0.34$) \\
\qquad $\psi^{\text{grav}}_{\text{EM}}$, enclave and mixed & $0.05$ & ($-0.06$, $0.16$) \\
\qquad Commuters (per SD) & $0.26$ & ($0.20$, $0.32$) \\
\qquad Income difference (per SD) & $-0.07$ & ($-0.11$, $-0.04$) \\
\qquad Density difference (per SD) & $-0.04$ & ($-0.10$, $0.02$) \\
\quad Race-adjusted gravity model (+ racial and ethnic dissimilarity) & & \\
\qquad $\psi^{\text{grav}}_{\text{EN}}$, enclave and native & $0.18$ & ($-0.02$, $0.38$) \\
\qquad $\psi^{\text{grav}}_{\text{MN}}$, mixed and native & $0.16$ & ($0.02$, $0.29$) \\
\qquad $\psi^{\text{grav}}_{\text{EM}}$, enclave and mixed & $0.00$ & ($-0.12$, $0.11$) \\
\qquad Commuters (per SD) & $0.25$ & ($0.19$, $0.31$) \\
\qquad Income difference (per SD) & $-0.06$ & ($-0.09$, $-0.02$) \\
\qquad Density difference (per SD) & $-0.04$ & ($-0.10$, $0.02$) \\
\qquad Racial and ethnic dissimilarity (per SD) & $-0.057$ & ($-0.102$, $-0.013$) \\
\quad Foreign-born difference model (no pair types) & & \\
\qquad Commuters (per SD) & $0.26$ & ($0.19$, $0.32$) \\
\qquad Income difference (per SD) & $-0.07$ & ($-0.11$, $-0.03$) \\
\qquad Density difference (per SD) & $-0.04$ & ($-0.10$, $0.02$) \\
\qquad Foreign-born difference (per SD) & $-0.059$ & ($-0.088$, $-0.030$) \\
\quad Joint model of nativity and race & & \\
\qquad Commuters (per SD) & $0.25$ & ($0.19$, $0.31$) \\
\qquad Income difference (per SD) & $-0.06$ & ($-0.09$, $-0.02$) \\
\qquad Density difference (per SD) & $-0.04$ & ($-0.10$, $0.02$) \\
\qquad Racial and ethnic dissimilarity (per SD) & $-0.053$ & ($-0.104$, $-0.001$) \\
\qquad Foreign-born difference (per SD) & $-0.029$ & ($-0.070$, $0.012$) \\
\addlinespace
\multicolumn{3}{l}{\textit{Neighborhood Patterns Plus, shares of stopping devices}} \\
\quad Unadjusted gravity model (pair types only) & & \\
\qquad $\psi^{\text{grav}}_{\text{EN}}$, enclave and native & $1.86$ & ($1.51$, $2.20$) \\
\qquad $\psi^{\text{grav}}_{\text{MN}}$, mixed and native & $0.85$ & ($0.61$, $1.08$) \\
\qquad $\psi^{\text{grav}}_{\text{EM}}$, enclave and mixed & $0.45$ & ($0.25$, $0.64$) \\
\quad Gravity model with distance (+ distance spline) & & \\
\qquad $\psi^{\text{grav}}_{\text{EN}}$, enclave and native & $0.47$ & ($0.32$, $0.63$) \\
\qquad $\psi^{\text{grav}}_{\text{MN}}$, mixed and native & $0.18$ & ($0.08$, $0.29$) \\
\qquad $\psi^{\text{grav}}_{\text{EM}}$, enclave and mixed & $0.03$ & ($-0.04$, $0.11$) \\
\quad Gravity model with distance and commuting (+ commuters) & & \\
\qquad $\psi^{\text{grav}}_{\text{EN}}$, enclave and native & $0.40$ & ($0.25$, $0.55$) \\
\qquad $\psi^{\text{grav}}_{\text{MN}}$, mixed and native & $0.16$ & ($0.06$, $0.26$) \\
\qquad $\psi^{\text{grav}}_{\text{EM}}$, enclave and mixed & $0.01$ & ($-0.06$, $0.08$) \\
\qquad Commuters (per SD) & $0.28$ & ($0.22$, $0.34$) \\
\quad Adjusted gravity model (+ income and density differences) & & \\
\qquad $\psi^{\text{grav}}_{\text{EN}}$, enclave and native & $0.37$ & ($0.22$, $0.52$) \\
\qquad $\psi^{\text{grav}}_{\text{MN}}$, mixed and native & $0.15$ & ($0.05$, $0.25$) \\
\qquad $\psi^{\text{grav}}_{\text{EM}}$, enclave and mixed & $0.00$ & ($-0.07$, $0.08$) \\
\qquad Commuters (per SD) & $0.27$ & ($0.22$, $0.33$) \\
\qquad Income difference (per SD) & $-0.07$ & ($-0.11$, $-0.04$) \\
\qquad Density difference (per SD) & $0.01$ & ($-0.05$, $0.06$) \\
\quad Race-adjusted gravity model (+ racial and ethnic dissimilarity) & & \\
\qquad $\psi^{\text{grav}}_{\text{EN}}$, enclave and native & $0.20$ & ($0.01$, $0.40$) \\
\qquad $\psi^{\text{grav}}_{\text{MN}}$, mixed and native & $0.10$ & ($-0.01$, $0.21$) \\
\qquad $\psi^{\text{grav}}_{\text{EM}}$, enclave and mixed & $-0.05$ & ($-0.12$, $0.03$) \\
\qquad Commuters (per SD) & $0.27$ & ($0.22$, $0.33$) \\
\qquad Income difference (per SD) & $-0.06$ & ($-0.09$, $-0.03$) \\
\qquad Density difference (per SD) & $0.01$ & ($-0.05$, $0.06$) \\
\qquad Racial and ethnic dissimilarity (per SD) & $-0.053$ & ($-0.099$, $-0.007$) \\
\quad Foreign-born difference model (no pair types) & & \\
\qquad Commuters (per SD) & $0.27$ & ($0.22$, $0.33$) \\
\qquad Income difference (per SD) & $-0.07$ & ($-0.11$, $-0.04$) \\
\qquad Density difference (per SD) & $0.01$ & ($-0.05$, $0.06$) \\
\qquad Foreign-born difference (per SD) & $-0.052$ & ($-0.075$, $-0.029$) \\
\quad Joint model of nativity and race & & \\
\qquad Commuters (per SD) & $0.27$ & ($0.22$, $0.33$) \\
\qquad Income difference (per SD) & $-0.06$ & ($-0.09$, $-0.03$) \\
\qquad Density difference (per SD) & $0.01$ & ($-0.05$, $0.06$) \\
\qquad Racial and ethnic dissimilarity (per SD) & $-0.053$ & ($-0.106$, $0.000$) \\
\qquad Foreign-born difference (per SD) & $-0.022$ & ($-0.057$, $0.013$) \\
\addlinespace
\end{longtable}}

\FloatBarrier
\subsubsection{Intervals that allow for spatial dependence}\label{S2:sec:intervals-that-allow-for-spatial-dependence}

\noindent Nearby tracts are alike, so tracts are not independent observations. To obtain intervals that allow for this
dependence, we use a spatial block bootstrap (Table~\ref{S2:tab:H}). We group the 397 tracts into 40 clusters of neighboring tracts
by $k$-means clustering of their coordinates. Each of 1,000 replicates draws 40 clusters with replacement and keeps
every tract of the clusters drawn, as a separate copy if a cluster is drawn more than once. In each replicate, we refit
the gravity models of the relational strengths to all ordered pairs of distinct tracts among the copies, with a fixed effect for every
copy as origin and as destination. We refit the benchmarks to the same pairs, predict them for the tracts drawn over all
destinations, and average the measures over the tracts drawn. The intervals are the 2.5th and 97.5th percentiles of the
replicates. They allow for the sampling of tracts, so they are wider than the dyad-robust intervals of Table~\ref{S2:tab:G} and the
intervals over devices of Table~\ref{S2:tab:E}. The replicates of the excess are centered about 0.05 percentage points below the
estimates, so the intervals of the excess lie more below the estimates than above them.

As a sensitivity analysis, we repeat the bootstrap with 20 and 80 clusters, with 500 replicates each. With 20 clusters, the intervals
of the following quantities reach below zero, although they exclude zero with 40 clusters:
\begin{itemize}
\item the log odds ratio of enclave and native tracts of the second source in the gravity model with distance and
commuting and in the adjusted gravity model,
\item the excess over the gravity benchmarks with commuting, with racial and ethnic dissimilarity, and with centers of
population and the lake and ferry,
\item the departure of the trips out of the enclave tracts of the highest income quartile from the gravity
benchmark, and from the margin-preserving benchmark with distances along roads.
\end{itemize}
The intervals of the excess with distances along roads exclude zero with 20, 40, and 80 clusters.
The interval for pairs within 15 km reaches zero with 40 clusters and includes it with 20 and 80. With 20
clusters, a few of the 500 replicates cannot estimate the rows on Eastside enclave tracts, which use the others (at least 495).
Replicates without the cluster of Vashon Island cannot estimate the effect of the ferry. In these replicates, we leave
the ferry indicator out of the gravity models of the relational strengths, and the benchmarks keep its coefficient from the full data.

The joint model of nativity and race (Table~\ref{S2:tab:G}) estimates the coefficients of the foreign-born difference and of the
racial and ethnic dissimilarity together, with the controls of the adjusted gravity model. Across replicates, the two
coefficients correlate at $-$0.81: when one is larger, the other is smaller. With spatial-bootstrap intervals, neither is statistically significant at the 5\% level, but their sum is negative, and its interval excludes zero. The data determine the sum, but not how it
divides between the two. Without the dissimilarity, the coefficient of the foreign-born difference in the foreign-born
difference model is negative, and its interval excludes zero with 20, 40, and 80 clusters.

The same replicates give intervals for how much the racial and ethnic dissimilarity lowers the log odds ratio of enclave
and native tracts, the estimate of the adjusted minus that of the race-adjusted gravity model. This reduction is 0.18 in
the main source and 0.17 in the second, and with 40 clusters its intervals include zero, as does the interval of the
coefficient of the dissimilarity in the race-adjusted gravity model. With 80 clusters, both intervals of the main source
exclude zero (Table~\ref{S2:tab:H}).

{\footnotesize
\setlength{\tabcolsep}{4pt}

\begin{longtable}{>{\raggedright\arraybackslash}p{2.95in}rccc}
\caption{Spatial block bootstrap intervals. Estimates on the full data and 95\% percentile
intervals with 40 clusters of tracts (1,000 replicates) and, as sensitivity analyses, with 20 and 80 clusters (500 replicates each).
Same model: the gravity model with distance and commuting. Trips out: observed foreign-born share of the tracts that
residents visit minus the share under the benchmark, mean over the tracts of each type.}\label{S2:tab:H}\\
\toprule
Quantity & Estimate & 40 clusters & 20 clusters & 80 clusters \\ \midrule
\endfirsthead
\toprule
Quantity & Estimate & 40 clusters & 20 clusters & 80 clusters \\ \midrule
\endhead
\bottomrule
\endfoot
\multicolumn{5}{l}{\textit{Log odds ratio of enclave and native tracts $\psi^{\text{grav}}_{\text{EN}}$, main source}} \\
\quad Unadjusted gravity model & $1.67$ & ($1.30$, $3.12$) & ($1.26$, $3.18$) & ($1.25$, $2.74$) \\
\quad Gravity model with distance & $0.48$ & ($0.17$, $0.86$) & ($0.15$, $0.79$) & ($0.17$, $0.76$) \\
\quad Gravity model with distance and commuting & $0.41$ & ($0.12$, $0.75$) & ($0.09$, $0.72$) & ($0.11$, $0.66$) \\
\quad Adjusted gravity model & $0.36$ & ($0.07$, $0.64$) & ($0.06$, $0.65$) & ($0.07$, $0.60$) \\
\quad Race-adjusted gravity model & $0.18$ & ($-0.16$, $0.51$) & ($-0.23$, $0.54$) & ($-0.18$, $0.42$) \\
\quad Adjusted minus race-adjusted gravity model & $0.18$ & ($-0.04$, $0.47$) & ($-0.05$, $0.50$) & ($0.01$, $0.49$) \\
\quad Gravity model with distance, centers of population, lake and ferry & $0.39$ & ($0.12$, $0.74$) & ($0.13$, $0.74$) & ($0.08$, $0.67$) \\
\quad Gravity model with distance along roads & $0.43$ & ($0.18$, $0.82$) & ($0.13$, $0.81$) & ($0.14$, $0.73$) \\
\quad Gravity model with distance along roads and commuting & $0.39$ & ($0.14$, $0.76$) & ($0.09$, $0.76$) & ($0.11$, $0.69$) \\
\quad Pairs within 15 km, gravity model with distance and commuting & $0.31$ & ($0.00$, $0.70$) & ($-0.08$, $0.73$) & ($-0.06$, $0.64$) \\
\quad Eastside enclave tracts, same model & $0.72$ & ($0.13$, $1.37$) & ($0.07$, $1.43$) & ($0.15$, $1.24$) \\
\quad Other enclave tracts, same model & $0.32$ & ($-0.01$, $0.77$) & ($-0.16$, $0.75$) & ($-0.07$, $0.69$) \\
\quad Eastside minus other enclave tracts & $0.41$ & ($-0.36$, $1.08$) & ($-0.41$, $1.28$) & ($-0.27$, $1.01$) \\
\multicolumn{5}{l}{\textit{Log odds ratio of enclave and native tracts $\psi^{\text{grav}}_{\text{EN}}$, second source}} \\
\quad Unadjusted gravity model & $1.86$ & ($1.59$, $3.18$) & ($1.50$, $3.31$) & ($1.52$, $2.83$) \\
\quad Gravity model with distance & $0.47$ & ($0.19$, $0.81$) & ($0.07$, $0.82$) & ($0.16$, $0.68$) \\
\quad Gravity model with distance and commuting & $0.40$ & ($0.11$, $0.68$) & ($-0.01$, $0.70$) & ($0.09$, $0.58$) \\
\quad Adjusted gravity model & $0.37$ & ($0.10$, $0.63$) & ($-0.01$, $0.65$) & ($0.07$, $0.54$) \\
\quad Race-adjusted gravity model & $0.20$ & ($-0.18$, $0.52$) & ($-0.28$, $0.50$) & ($-0.15$, $0.47$) \\
\quad Adjusted minus race-adjusted gravity model & $0.17$ & ($-0.04$, $0.53$) & ($-0.01$, $0.50$) & ($-0.05$, $0.39$) \\
\multicolumn{5}{l}{\textit{Race-adjusted gravity model, coefficient of the dissimilarity per standard deviation}} \\
\quad Main source & $-0.057$ & ($-0.141$, $0.012$) & ($-0.150$, $0.015$) & ($-0.146$, $-0.004$) \\
\quad Second source & $-0.053$ & ($-0.150$, $0.014$) & ($-0.143$, $0.004$) & ($-0.124$, $0.016$) \\
\multicolumn{5}{l}{\textit{Foreign-born difference model, coefficient of the foreign-born difference per standard deviation}} \\
\quad Main source & $-0.059$ & ($-0.099$, $-0.016$) & ($-0.091$, $-0.017$) & ($-0.095$, $-0.018$) \\
\quad Second source & $-0.052$ & ($-0.090$, $-0.012$) & ($-0.089$, $-0.014$) & ($-0.080$, $-0.010$) \\
\multicolumn{5}{l}{\textit{Joint model of nativity and race, coefficients per standard deviation}} \\
\quad Foreign-born difference & $-0.029$ & ($-0.088$, $0.057$) & ($-0.091$, $0.056$) & ($-0.079$, $0.041$) \\
\quad Racial and ethnic dissimilarity & $-0.053$ & ($-0.158$, $0.029$) & ($-0.165$, $0.043$) & ($-0.153$, $0.022$) \\
\quad Sum of the two & $-0.081$ & ($-0.135$, $-0.024$) & ($-0.131$, $-0.023$) & ($-0.138$, $-0.027$) \\
\multicolumn{5}{l}{\textit{County gap away from home and its excess over the benchmarks (percentage points)}} \\
\quad County gap away from home & $1.86$ & ($1.25$, $2.52$) & ($1.08$, $2.60$) & ($1.36$, $2.41$) \\
\quad Excess over the gravity benchmark & $0.45$ & ($0.18$, $0.62$) & ($0.13$, $0.66$) & ($0.23$, $0.63$) \\
\quad Gravity benchmark without jobs & $0.47$ & ($0.20$, $0.69$) & ($0.16$, $0.74$) & ($0.25$, $0.68$) \\
\quad Gravity benchmark with distance only & $0.48$ & ($0.20$, $0.71$) & ($0.17$, $0.75$) & ($0.26$, $0.71$) \\
\quad Gravity benchmark with a decline with distance by density tercile & $0.44$ & ($0.18$, $0.60$) & ($0.12$, $0.63$) & ($0.24$, $0.61$) \\
\quad Gravity benchmark augmented with commuting & $0.29$ & ($0.06$, $0.46$) & ($-0.04$, $0.48$) & ($0.09$, $0.46$) \\
\quad Gravity benchmark augmented with racial and ethnic dissimilarity & $0.33$ & ($0.03$, $0.58$) & ($-0.05$, $0.58$) & ($0.01$, $0.59$) \\
\quad Gravity benchmark augmented with commuting and dissimilarity & $0.23$ & ($-0.05$, $0.49$) & ($-0.16$, $0.50$) & ($-0.06$, $0.50$) \\
\quad Gravity benchmark with centers of population, lake and ferry & $0.31$ & ($0.06$, $0.47$) & ($-0.01$, $0.49$) & ($0.09$, $0.50$) \\
\quad Gravity benchmark with distance along roads & $0.35$ & ($0.09$, $0.52$) & ($0.04$, $0.52$) & ($0.14$, $0.52$) \\
\quad Gravity benchmark with distance along roads and a ferry indicator & $0.34$ & ($0.08$, $0.51$) & ($0.02$, $0.52$) & ($0.14$, $0.51$) \\
\quad Excess over the margin-preserving benchmark & $0.48$ & ($0.23$, $0.62$) & ($0.15$, $0.63$) & ($0.26$, $0.63$) \\
\quad Margin-preserving benchmark with centers of population, lake and ferry & $0.36$ & ($0.14$, $0.51$) & ($0.09$, $0.49$) & ($0.14$, $0.51$) \\
\quad Margin-preserving benchmark with distance along roads & $0.37$ & ($0.13$, $0.51$) & ($0.06$, $0.50$) & ($0.16$, $0.51$) \\
\quad Margin-preserving benchmark with distance along roads and a ferry indicator & $0.36$ & ($0.12$, $0.49$) & ($0.05$, $0.50$) & ($0.14$, $0.49$) \\
\quad Second source, excess over the gravity benchmark & $0.42$ & ($0.17$, $0.60$) & ($0.13$, $0.66$) & ($0.23$, $0.58$) \\
\quad Second source, excess over the margin-preserving benchmark & $0.40$ & ($0.16$, $0.59$) & ($0.09$, $0.60$) & ($0.20$, $0.55$) \\
\multicolumn{5}{l}{\textit{Trips out minus the benchmark (percentage points)}} \\
\quad Gravity benchmark, enclave tracts & $0.32$ & ($-0.17$, $0.68$) & ($-0.28$, $0.72$) & ($-0.20$, $0.76$) \\
\quad Gravity benchmark, native tracts & $-1.61$ & ($-2.41$, $-0.75$) & ($-2.44$, $-0.65$) & ($-2.25$, $-0.84$) \\
\quad Margin-preserving benchmark, enclave tracts & $0.78$ & ($0.23$, $1.10$) & ($0.16$, $1.03$) & ($0.23$, $1.16$) \\
\quad Margin-preserving benchmark, native tracts & $-1.19$ & ($-1.77$, $-0.49$) & ($-1.77$, $-0.39$) & ($-1.66$, $-0.59$) \\
\quad Gravity benchmark without jobs, enclave tracts & $1.48$ & ($0.85$, $1.92$) & ($0.68$, $1.98$) & ($0.89$, $1.95$) \\
\quad Gravity benchmark without jobs, native tracts & $-0.41$ & ($-1.30$, $0.37$) & ($-1.40$, $0.51$) & ($-1.15$, $0.26$) \\
\quad Gravity benchmark with distance only, enclave tracts & $1.77$ & ($1.09$, $2.30$) & ($0.86$, $2.44$) & ($1.23$, $2.25$) \\
\quad Gravity benchmark with distance only, native tracts & $-0.13$ & ($-1.00$, $0.72$) & ($-1.12$, $0.82$) & ($-0.89$, $0.58$) \\
\quad Gravity benchmark with a decline with distance by density tercile, enclave tracts & $0.29$ & ($-0.19$, $0.68$) & ($-0.30$, $0.68$) & ($-0.24$, $0.76$) \\
\quad Gravity benchmark with a decline with distance by density tercile, native tracts & $-1.60$ & ($-2.21$, $-0.78$) & ($-2.26$, $-0.69$) & ($-2.20$, $-0.86$) \\
\quad Gravity benchmark with distance along roads, enclave tracts & $0.31$ & ($-0.18$, $0.79$) & ($-0.40$, $0.76$) & ($-0.26$, $0.80$) \\
\quad Gravity benchmark with distance along roads, native tracts & $-1.30$ & ($-2.01$, $-0.57$) & ($-2.09$, $-0.49$) & ($-1.85$, $-0.61$) \\
\quad Margin-preserving benchmark with distance along roads, enclave tracts & $0.64$ & ($0.05$, $1.01$) & ($0.04$, $0.98$) & ($0.10$, $1.02$) \\
\quad Margin-preserving benchmark with distance along roads, native tracts & $-1.02$ & ($-1.49$, $-0.34$) & ($-1.54$, $-0.29$) & ($-1.47$, $-0.45$) \\
\quad Enclave minus native tracts, gravity benchmark & $1.94$ & ($0.87$, $2.79$) & ($0.77$, $2.76$) & ($0.99$, $2.71$) \\
\quad Enclave minus native tracts, gravity benchmark without jobs & $1.90$ & ($0.88$, $2.81$) & ($0.76$, $2.92$) & ($1.02$, $2.77$) \\
\quad Enclave minus native tracts, gravity benchmark with distance only & $1.90$ & ($0.79$, $2.81$) & ($0.74$, $2.96$) & ($0.99$, $2.75$) \\
\quad Enclave minus native tracts, margin-preserving benchmark & $1.96$ & ($0.97$, $2.49$) & ($0.77$, $2.42$) & ($1.01$, $2.63$) \\
\quad Enclave tracts of the highest income quartile, gravity benchmark & $1.24$ & ($0.03$, $2.18$) & ($-0.48$, $2.63$) & ($0.06$, $2.40$) \\
\quad Same, gravity benchmark with centers of population, lake and ferry & $0.42$ & ($-0.84$, $1.45$) & ($-1.27$, $2.13$) & ($-0.90$, $1.75$) \\
\quad Same, margin-preserving benchmark with centers of population, lake and ferry & $1.27$ & ($-0.11$, $2.23$) & ($-0.42$, $2.71$) & ($0.00$, $2.42$) \\
\quad Same, gravity benchmark with distance along roads & $1.01$ & ($-0.37$, $2.24$) & ($-0.81$, $2.68$) & ($-0.43$, $2.38$) \\
\quad Same, margin-preserving benchmark with distance along roads & $1.56$ & ($0.03$, $2.71$) & ($-0.32$, $3.05$) & ($0.19$, $2.89$) \\
\quad Eastside enclave tracts, gravity benchmark & $0.87$ & ($-0.13$, $1.82$) & ($-0.43$, $2.17$) & ($-0.22$, $2.00$) \\
\quad Eastside enclave tracts, gravity benchmark with centers of population, lake and ferry & $0.12$ & ($-0.71$, $1.04$) & ($-1.00$, $1.50$) & ($-0.91$, $1.27$) \\
\quad Eastside enclave tracts, gravity benchmark with distance along roads & $0.61$ & ($-0.35$, $1.68$) & ($-0.67$, $2.17$) & ($-0.47$, $1.81$) \\
\quad Eastside enclave tracts, margin-preserving benchmark & $1.57$ & ($0.62$, $2.31$) & ($0.51$, $2.80$) & ($0.41$, $2.54$) \\
\quad Eastside enclave tracts, margin-preserving benchmark with distance along roads & $1.15$ & ($0.11$, $2.00$) & ($0.07$, $2.74$) & ($0.08$, $2.09$) \\
\multicolumn{5}{l}{\textit{Other quantities}} \\
\quad Time of native tracts in enclave tracts relative to the gravity benchmark (\%) & $-19.6$ & ($-24.7$, $-11.4$) & ($-24.8$, $-9.6$) & ($-24.4$, $-12.6$) \\
\quad Out-degree, enclave minus native tracts, land area held fixed (percentage points) & $3.6$ & ($1.2$, $7.1$) & ($1.5$, $8.4$) & ($0.9$, $6.7$) \\
\quad Same, with coverage held fixed & $1.9$ & ($-0.4$, $5.0$) & ($-0.7$, $5.6$) & ($-0.1$, $4.4$) \\
\end{longtable}}

\FloatBarrier
\subsubsection{Pairs within 15 km and subtypes of enclave tracts}\label{S2:sec:pairs-within-15-km-and-subtypes-of-enclave-tracts}

\noindent In this section, we examine whether the weaker connections between enclave and native tracts come only from
distant pairs, or only from some enclave tracts. We refit the gravity model with distance and commuting (Table~\ref{S2:tab:G}) to the
pairs of tracts within 15 km of each other, which hold 73\% of the time away from home. We refit it again with
the enclave tracts east of Lake Washington (the Eastside) separated from the other enclave tracts. The log odds ratio of
enclave and native tracts is positive in each case (Table~\ref{S2:tab:I}), and its dyad-robust intervals exclude zero. The spatial-bootstrap intervals,
which allow for spatial dependence, reach or include zero for pairs within 15 km and for other enclave tracts, and the
difference between Eastside and other enclave tracts is not statistically significant at the 5\% level (Table~\ref{S2:tab:H}).

\begin{table}[htbp]
\centering\small
\caption{Log odds ratios of the gravity model with distance and commuting for pairs within 15 km and for two subtypes of enclave tracts: estimates and 95\% confidence intervals (dyad-robust).}\label{S2:tab:I}
\begin{tabular}{lrc}
\toprule
Model and log odds ratio & Estimate & 95\% interval \\ \midrule
Pairs within 15 km: $\psi^{\text{grav}}_{\text{EN}}$ & $0.31$ & ($0.10$, $0.51$) \\
Pairs within 15 km: $\psi^{\text{grav}}_{\text{MN}}$ & $0.17$ & ($0.03$, $0.31$) \\
Pairs within 15 km: $\psi^{\text{grav}}_{\text{EM}}$ & $0.04$ & ($-0.06$, $0.14$) \\
Eastside enclave tracts (38) and native tracts & $0.72$ & ($0.34$, $1.11$) \\
Other enclave tracts (61) and native tracts & $0.32$ & ($0.09$, $0.54$) \\
\bottomrule
\end{tabular}
\end{table}

\FloatBarrier
\subsubsection{How distance is measured}\label{S2:sec:how-distance-is-measured}

\noindent In this section, we examine how the measurement of distance affects the results. Straight-line distances
between the geographic centers of tracts may misstate how far apart tracts are in practice. We repeat the main
comparisons with three changes, added one after another (Table~\ref{S2:tab:J}):

\begin{itemize}
\item distance between the tracts' centers of population in the 2010 Census instead of their geographic centers, a
median change of 0.26 km per pair,
\item indicators for the pairs whose straight line crosses Lake Washington and for the pairs with one tract on Vashon
Island, which is reached by ferry,
\item the 44 tracts within 5 km of a tract outside King County left out as origins, because their residents may spend
uncounted time across the county line.
\end{itemize}

The indicators enter the gravity benchmark, the gravity model of the relational strengths, and the margin-preserving benchmark.
Crossing the lake multiplies the expected relational strength by 0.61, and the ferry by 0.07. The changes lower the log
odds ratio and the excess over the benchmarks somewhat, but remove neither, and the trips out of native tracts stay
less foreign-born than predicted. With 40 clusters, the spatial-bootstrap intervals of the log odds ratio and of the
excess exclude zero (Table~\ref{S2:tab:H}). The changes matter most for the enclave tracts east of the lake. With centers of
population and the lake and ferry indicators, the departure of the trips out of the 38 Eastside enclave tracts from the
gravity benchmark falls from 0.9 to 0.1 percentage points. That of the 22 enclave tracts in the highest income quartile
falls from 1.2 to 0.4 points. Under the margin-preserving benchmark with the same distances, the departure of the
highest quartile is 1.3 points, but its spatial-bootstrap interval includes zero (Table~\ref{S2:tab:H}).

Lake Washington and Puget Sound are the largest barriers, but not the only ones. In the last two rows of Table~\ref{S2:tab:J}, we measure distance along roads instead. We compute the shortest distances along the roads open to cars between the tracts' centers of population in the OpenStreetMap extract of Washington of 1 January 2019~\cite{openstreetmap_washington_2019}, with the dodgr package for R~\cite{padgham_dodgr_2019}. The package chooses routes by distances weighted by the type of road (its motorcar profile) and reports the length of the route. Vashon and Maury Islands have no road link to the mainland, so a trip between them and the mainland adds the 5.2 km crossing between the Vashon and Fauntleroy ferry terminals to the road distances to the terminals. The road distance is a median of 1.29 times the straight-line distance between centers of population (10th and 90th percentiles 1.13 and 1.58), and 1.34 times for the pairs whose straight line crosses the lake. We refit the gravity and margin-preserving benchmarks and the gravity models of the relational strengths with a natural cubic spline in log road distance, and in one version with the ferry indicator.

With distances along roads, the excess over the gravity benchmark is 0.35 percentage points, between those with straight-line distances and with centers of population and the lake and ferry indicators. Its spatial-bootstrap intervals, and those of the excess over the margin-preserving benchmark, exclude zero with 20, 40, and 80 clusters (Table~\ref{S2:tab:H}). The trips out of native tracts are 1.3 points less foreign-born than the gravity benchmark predicts. Those of the 22 enclave tracts in the highest income quartile and of the 38 Eastside enclave tracts are 1.0 and 0.6 points more foreign-born, but their spatial-bootstrap intervals include zero. Under the margin-preserving benchmark with distances along roads, the departure of the highest quartile is 1.6 points, and its interval excludes zero with 40 and 80 clusters but not with 20.

\begin{table}[htbp]
\centering\small
\caption{The main comparisons with other measures of distance.
$\psi^{\text{grav}}_{\text{EN}}$: log odds ratio of enclave and native tracts in the gravity model with distance. Gap: observed county gap away from home, over the origins used. Excess: observed gap minus the gap under the gravity (G) or margin-preserving (MP) benchmark. Trips out: observed foreign-born share of the tracts visited minus the benchmark share, mean over enclave (E) or native (N) tracts. Percentage points. Distance along roads: between centers of population, with the ferry crossing for Vashon Island.}\label{S2:tab:J}
\setlength{\tabcolsep}{3.5pt}
\begin{tabular}{|>{\raggedright\arraybackslash}p{2.2in}|r|r|r|r|r|r|r|r|}
\hline
 & & & \multicolumn{2}{c|}{\textbf{Excess}} & \multicolumn{4}{c|}{\textbf{Trips out}} \\ \hline
\textbf{Distance} & $\psi^{\text{grav}}_{\text{EN}}$ & \textbf{Gap} & \textbf{G} & \textbf{MP} & \textbf{E, G} & \textbf{E, MP} & \textbf{N, G} & \textbf{N, MP} \\ \hline
Geographic centers (main) & 0.48 & 1.86 & 0.45 & 0.48 & 0.3 & 0.8 & $-$1.6 & $-$1.2 \\ \hline
Centers of population & 0.44 & 1.86 & 0.37 & 0.42 & 0.3 & 0.7 & $-$1.4 & $-$1.1 \\ \hline
Centers of population, lake and ferry & 0.39 & 1.86 & 0.31 & 0.36 & 0.1 & 0.6 & $-$1.4 & $-$1.0 \\ \hline
Centers of population, lake and ferry, interior origins & 0.39 & 2.01 & 0.35 & 0.41 & 0.1 & 0.6 & $-$1.5 & $-$1.1 \\ \hline
Distance along roads & 0.43 & 1.86 & 0.35 & 0.37 & 0.3 & 0.6 & $-$1.3 & $-$1.0 \\ \hline
Distance along roads, ferry indicator & 0.41 & 1.86 & 0.34 & 0.36 & 0.3 & 0.6 & $-$1.3 & $-$1.0 \\ \hline
\end{tabular}
\end{table}

\FloatBarrier
\subsubsection{Benchmarks for time away from home}\label{S2:sec:benchmarks-for-time-away-from-home}

\begin{figure}[htbp]
\centering\includegraphics{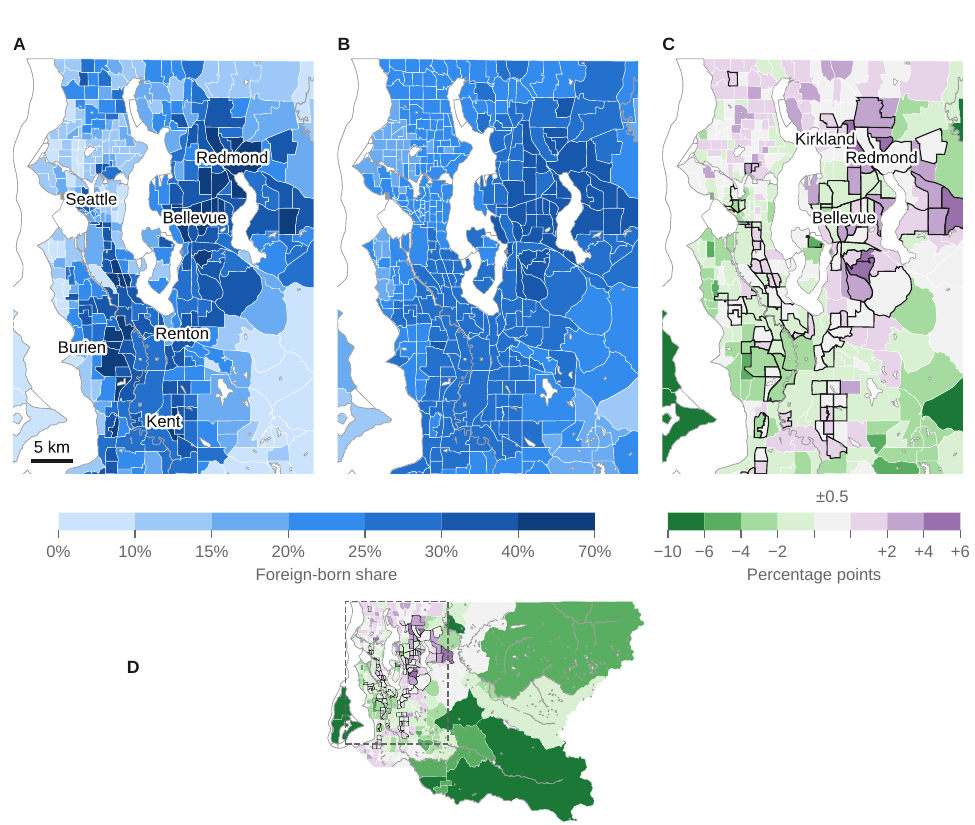}
\caption{\textbf{Foreign-born share of residents' surroundings, Seattle, the inner Eastside, and south King County.}
A: Foreign-born share of each tract's residents. B: Foreign-born share of the tracts where residents spend their time away from home. C: B minus the gravity benchmark, in percentage points: purple where the places visited are more foreign-born than under the benchmark, green where less, light gray within 0.5 points. Black outlines: enclave tracts. D: The whole county, with departures as in C and the area of A to C dashed. The departures of single tracts are uncertain: across tracts, the departures computed from the two mobility sources correlate at 0.67. Lakes are white, and rivers are gray lines.}\label{S2:fig:D}
\end{figure}

\noindent We compare the observed surroundings away from home with benchmarks, and Fig~\ref{S2:fig:D} maps the departures from the gravity benchmark by tract. Except for the augmented benchmarks, they give the foreign-born share of residents' surroundings away from home if the compositions of origins and destinations were not associated. Table~\ref{S2:tab:K} gives this share under each benchmark:

\begin{itemize}
\item the gravity benchmark of the main text, Eqs~(\ref{eq:grav}) and (\ref{eq:qhat}), a PPML model of the shares of time away from home with
origin fixed effects, a natural cubic spline in log distance, and the log population and log(1 + jobs) of the
destination,
\item the same model without jobs, and with distance alone,
\item the same model with a decline with distance that differs by the tercile of population density of the origin
tract,
\item the augmented benchmarks, the same model with the commuting between the two tracts, with their racial and ethnic dissimilarity, or with both, which show how much of the excess commuting and racial and ethnic composition account for,
\item the distance-based benchmark of Zhang and Cheng~\cite{zhang_mobility-based_2025}, Eq~(\ref{eq:dist}), with exponents of distance from 0.5 to 3, where
Zhang and Cheng~\cite{zhang_mobility-based_2025} use an exponent of 1.
\end{itemize}

In the gravity benchmarks of distance, population, and jobs, a 1\% increase in distance lowers the share of time by
about 1.6\% over the middle half of the distances between tracts. The last column of Table~\ref{S2:tab:K} gives how much larger the
observed county gap is than the gap under each benchmark. It is about a third larger than under the gravity benchmarks
of distance, population, and jobs, and 14\% to 21\% larger than under the augmented benchmarks. The comparison varies widely with fixed exponents, which do not match how quickly time falls off
with distance (see Section~\ref{S2:sec:distance-profile-of-the-benchmarks}, below).

Table~\ref{S2:tab:L} gives the departures of trips out and visitors in from the gravity benchmarks and the fixed exponents of
distance, and Table~\ref{S2:tab:N} those from the margin-preserving benchmark. For visitors, we divide each origin's
share of time away from home, multiplied by its population, among destinations as the benchmark does. Table~\ref{S2:tab:M} gives the
share of residents' time away from home spent in each type of tract.

\begin{table}[htbp]
\centering\small
\caption{Foreign-born share of the places where residents spend their time away from home: means over tracts, county gap, and the observed gap relative to the gap under each benchmark (percent larger). E$-$N and the county gaps are computed before rounding.}\label{S2:tab:K}
\begin{tabular}{>{\raggedright\arraybackslash}p{2.75in}rrrrrr}
\toprule
Benchmark or measure & E & M & N & E$-$N & County gap & Gap larger (\%) \\ \midrule
Gravity benchmark with jobs (main) & 27.7 & 24.7 & 22.2 & 5.5 & 1.41 & 32 \\
Gravity benchmark without jobs & 26.5 & 23.6 & 21.0 & 5.6 & 1.39 & 34 \\
Gravity benchmark with distance only & 26.2 & 23.3 & 20.7 & 5.6 & 1.38 & 35 \\
Gravity benchmark with a decline with distance by density tercile & 27.7 & 24.8 & 22.1 & 5.6 & 1.41 & 31 \\
Gravity benchmark augmented with commuting & 27.9 & 24.7 & 21.8 & 6.1 & 1.57 & 19 \\
Gravity benchmark augmented with racial and ethnic dissimilarity & 27.8 & 24.6 & 21.8 & 6.0 & 1.53 & 21 \\
Gravity benchmark augmented with commuting and dissimilarity & 28.0 & 24.6 & 21.6 & 6.4 & 1.63 & 14 \\
Inverse distance, exponent 0.5 & 24.0 & 23.4 & 22.8 & 1.2 & 0.30 & 517 \\
Inverse distance, exponent 1 (distance-based) & 25.4 & 23.6 & 22.0 & 3.4 & 0.84 & 121 \\
Inverse distance, exponent 1.5 & 27.1 & 23.8 & 20.8 & 6.4 & 1.61 & 16 \\
Inverse distance, exponent 2 & 29.1 & 23.9 & 19.3 & 9.8 & 2.48 & $-$25 \\
Inverse distance, exponent 3 & 32.0 & 24.1 & 16.8 & 15.1 & 3.80 & $-$51 \\
\midrule Observed, time away from home & 28.0 & 24.8 & 20.5 & 7.5 & 1.86 & \\
\bottomrule
\end{tabular}
\end{table}

\begin{table}[htbp]
\centering\small
\caption{Departures from the benchmarks (percentage points, means over tracts). Signs: number of the 99 enclave tracts whose departure is positive and of the 100 native tracts whose departure is negative (trips out and visitors in of enclave tracts, then of native tracts). Correlation: between the departures of trips out and visitors in, across all 397 tracts. Departures are computed before rounding.}\label{S2:tab:L}
\footnotesize
\setlength{\tabcolsep}{3.5pt}
\begin{tabular}{lrrrrrrcr}
\toprule
 & \multicolumn{2}{c}{Enclave tracts} & \multicolumn{2}{c}{Mixed tracts} & \multicolumn{2}{c}{Native tracts} & & \\
Benchmark & Out & In & Out & In & Out & In & Signs & Corr. \\ \midrule
Gravity benchmark with jobs (main) & 0.3 & 1.4 & 0.1 & 0.4 & $-$1.6 & $-$1.4 & 55 / 72 / 72 / 71 & 0.54 \\
Gravity benchmark without jobs & 1.5 & 1.3 & 1.2 & 0.3 & $-$0.4 & $-$1.6 & 78 / 70 / 44 / 75 & 0.55 \\
Gravity benchmark with distance only & 1.8 & 1.3 & 1.5 & 0.2 & $-$0.1 & $-$1.6 & 81 / 70 / 40 / 77 & 0.54 \\
Inverse distance, exponent 0.5 & 4.0 & 3.5 & 1.4 & 0.2 & $-$2.3 & $-$4.1 & 90 / 88 / 82 / 95 & 0.87 \\
Inverse distance, exponent 1 (distance-based) & 2.6 & 2.3 & 1.2 & 0.2 & $-$1.5 & $-$3.1 & 91 / 83 / 72 / 92 & 0.77 \\
Inverse distance, exponent 1.5 & 0.9 & 0.8 & 1.0 & 0.3 & $-$0.2 & $-$1.3 & 61 / 64 / 42 / 68 & 0.53 \\
Inverse distance, exponent 2 & $-$1.1 & $-$0.6 & 0.9 & 0.5 & 1.2 & 1.0 & 31 / 41 / 24 / 26 & 0.58 \\
Inverse distance, exponent 3 & $-$4.0 & $-$2.5 & 0.7 & 0.9 & 3.7 & 4.4 & 18 / 24 / 13 / 10 & 0.77 \\
\bottomrule
\end{tabular}
\end{table}

\begin{table}[htbp]
\centering\small
\caption{Share of residents' time away from home spent in each type of tract, by the type of their home tract: observed (Obs.), under the gravity benchmark (Grav.), under the gravity benchmark without jobs (No jobs), and under the distance-based benchmark, inverse distance with exponent 1 (Dist.). Means over tracts, in percent. Lower panel: the mean observed share divided by the mean share under the gravity benchmark and under the gravity benchmark without jobs, with spatial-bootstrap 95\% intervals for 40 clusters in parentheses.}\label{S2:tab:M}
\footnotesize
\setlength{\tabcolsep}{3pt}
\begin{tabular}{lrrrrrrrrrrrr}
\toprule
 & \multicolumn{4}{c}{In enclave tracts} & \multicolumn{4}{c}{In mixed tracts} & \multicolumn{4}{c}{In native tracts} \\
Residents of & Obs. & Grav. & No jobs & Dist. & Obs. & Grav. & No jobs & Dist. & Obs. & Grav. & No jobs & Dist. \\ \midrule
Enclave & 40.3 & 40.1 & 36.9 & 33.3 & 47.3 & 47.2 & 47.9 & 48.3 & 12.4 & 12.7 & 15.3 & 18.4 \\
Mixed & 29.0 & 29.5 & 26.6 & 27.1 & 53.7 & 53.3 & 53.4 & 51.4 & 17.3 & 17.2 & 20.1 & 21.5 \\
Native & 19.7 & 24.5 & 21.1 & 23.7 & 46.9 & 48.5 & 47.6 & 48.4 & 33.5 & 27.0 & 31.3 & 27.9 \\
\midrule
\multicolumn{13}{l}{Observed share over the share under the benchmark} \\
Enclave, Grav. & \multicolumn{4}{c}{1.00 (0.96, 1.05)} & \multicolumn{4}{c}{1.00 (0.97, 1.04)} & \multicolumn{4}{c}{0.98 (0.91, 1.07)} \\
Enclave, No jobs & \multicolumn{4}{c}{1.09 (1.02, 1.15)} & \multicolumn{4}{c}{0.99 (0.93, 1.04)} & \multicolumn{4}{c}{0.81 (0.77, 0.90)} \\
Mixed, Grav. & \multicolumn{4}{c}{0.98 (0.94, 1.05)} & \multicolumn{4}{c}{1.01 (0.97, 1.04)} & \multicolumn{4}{c}{1.01 (0.94, 1.09)} \\
Mixed, No jobs & \multicolumn{4}{c}{1.09 (1.02, 1.16)} & \multicolumn{4}{c}{1.01 (0.97, 1.04)} & \multicolumn{4}{c}{0.86 (0.82, 0.93)} \\
Native, Grav. & \multicolumn{4}{c}{0.80 (0.75, 0.89)} & \multicolumn{4}{c}{0.97 (0.91, 1.02)} & \multicolumn{4}{c}{1.24 (1.10, 1.39)} \\
Native, No jobs & \multicolumn{4}{c}{0.93 (0.85, 1.03)} & \multicolumn{4}{c}{0.98 (0.92, 1.04)} & \multicolumn{4}{c}{1.07 (0.96, 1.22)} \\
\bottomrule
\end{tabular}
\end{table}

\FloatBarrier

\subsubsection{A benchmark that keeps the margins}\label{S2:sec:a-benchmark-that-keeps-the-margins}

\noindent Unlike the gravity benchmark, the margin-preserving benchmark reproduces the time that every tract sends and receives. It keeps the observed decline of time with distance and removes only the tendency of tracts to
connect with tracts of similar composition.

To build it, we fit a PPML model to the relational strengths of the ordered pairs of different tracts, with fixed
effects for origins and destinations, the distance spline, and an association term. The association term is either the
four identified interactions of the types of tract pairs or the product of the two tracts' standardized foreign-born
shares (a linear-by-linear association). We keep the fitted decline with distance, set the association to zero, and
rescale the predicted relational strengths by iterative proportional fitting until every tract sends and receives the time that it does in the data.

In one variant, we fit the decline with distance without an association term, and in another we weight each origin's relational strengths by its population. All versions leave nearly the same excess of the observed gap as the gravity benchmark, and
under all of them the trips out of native tracts are less foreign-born than predicted (Table~\ref{S2:tab:N}).

\begin{table}[htbp]
\centering\small
\caption{Gravity and margin-preserving benchmarks for time away from home.
Gap: county gap between the foreign-born shares of the surroundings of the average foreign-born and native-born resident under the benchmark (observed: 1.86). Excess: observed gap minus benchmark gap. E$-$N: difference between the means over enclave and native tracts under the benchmark (observed: 7.5). Trips out and visitors in: observed foreign-born share of the tracts visited, and of the visitors' home tracts, minus the same share under the benchmark, mean over the tracts of each type. Percentage points.}\label{S2:tab:N}
\setlength{\tabcolsep}{3.5pt}
\begin{tabular}{|>{\raggedright\arraybackslash}p{2.25in}|r|r|r|r|r|r|r|r|}
\hline
 & & & & \multicolumn{3}{c|}{\textbf{Trips out}} & \multicolumn{2}{c|}{\textbf{Visitors in}} \\ \hline
\textbf{Benchmark} & \textbf{Gap} & \textbf{Excess} & \textbf{E$-$N} & \textbf{E} & \textbf{M} & \textbf{N} & \textbf{E} & \textbf{N} \\ \hline
Gravity benchmark with jobs (main) & 1.41 & 0.45 & 5.5 & 0.3 & 0.1 & $-$1.6 & 1.4 & $-$1.4 \\ \hline
Margin-preserving: type interactions & 1.38 & 0.48 & 5.5 & 0.8 & 0.2 & $-$1.2 & 1.3 & $-$1.6 \\ \hline
Margin-preserving: linear-by-linear association & 1.37 & 0.49 & 5.5 & 0.8 & 0.2 & $-$1.2 & 1.3 & $-$1.6 \\ \hline
Margin-preserving: decay fitted without association & 1.40 & 0.46 & 5.6 & 0.7 & 0.2 & $-$1.1 & 1.3 & $-$1.6 \\ \hline
Margin-preserving: origins weighted by population & 1.39 & 0.47 & 5.5 & 0.7 & 0.2 & $-$1.2 & 1.0 & $-$2.1 \\ \hline
\end{tabular}
\end{table}

\FloatBarrier
\subsubsection{Distance profile of the benchmarks}\label{S2:sec:distance-profile-of-the-benchmarks}

\noindent A good benchmark sends residents as far from home as they go in fact. In Table~\ref{S2:tab:O}, we give the share of time
away from home spent at each distance from the home tract, observed and under each benchmark. The fitted gravity
benchmarks match the observed profile, partly by construction, because we fit their distance spline to the same relational strengths.
Inverse-distance weights match it with no exponent: an exponent of 1 sends too much time far away, and an exponent of 2
too much nearby. By type of home tract, the gravity benchmark fits less well. Residents of native tracts spend 23.6\%
of their time away from home 20 km or more from home, against 26.6\% under the gravity benchmark with jobs, and
residents of enclave tracts spend 13.1\%, against 12.1\% (last rows of Table~\ref{S2:tab:O}). A gravity benchmark whose decline with
distance differs by the tercile of population density of the origin tract brings these shares closer to those observed,
25.5\% and 12.8\% (not shown in Table~\ref{S2:tab:O}). It leaves nearly the same excess, 0.44 percentage points, and nearly the
same departures of the trips out, 0.3 points for enclave tracts and $-$1.6 points for native tracts (Table~\ref{S2:tab:H}).

\begin{table}[htbp]
\centering\small
\caption{Share of time away from home by distance from the home tract (percent, means over tracts).}\label{S2:tab:O}
\begin{tabular}{lrrrrr}
\toprule
 & Under 2 km & 2--5 km & 5--10 km & 10--20 km & 20 km or more \\ \midrule
Observed & 10.9 & 24.1 & 23.8 & 24.1 & 17.1 \\
\midrule
Gravity benchmark with jobs (main) & 10.9 & 23.6 & 24.4 & 24.0 & 17.1 \\
Gravity benchmark without jobs & 11.1 & 23.5 & 24.4 & 23.9 & 17.2 \\
Gravity benchmark with distance only & 11.0 & 23.5 & 24.4 & 23.9 & 17.2 \\
Inverse distance, exponent 1 (distance-based) & 7.3 & 16.0 & 20.7 & 28.5 & 27.6 \\
Inverse distance, exponent 1.5 & 15.6 & 24.0 & 21.5 & 22.1 & 16.8 \\
Inverse distance, exponent 2 & 26.8 & 30.2 & 18.9 & 14.7 & 9.3 \\
\midrule
\multicolumn{6}{l}{\textit{By type of home tract}} \\
Enclave tracts, observed & 10.8 & 23.9 & 24.7 & 27.6 & 13.1 \\
Enclave tracts, gravity benchmark with jobs & 11.6 & 24.7 & 25.1 & 26.6 & 12.1 \\
Native tracts, observed & 10.7 & 23.4 & 21.9 & 20.4 & 23.6 \\
Native tracts, gravity benchmark with jobs & 9.7 & 21.5 & 21.1 & 21.0 & 26.6 \\
\bottomrule
\end{tabular}
\end{table}

\FloatBarrier
\subsubsection{Deciles of the foreign-born share}\label{S2:sec:deciles-of-the-foreign-born-share}

\noindent In this section, we repeat the main comparisons with the top and bottom tenths of tracts by foreign-born share
(deciles) in place of the quartiles that define enclave and native tracts (Table~\ref{S2:tab:P}). The pattern is the same, and the
trips out of the most native tracts fall farther below the gravity benchmark than those of native tracts.

With these types, the log odds ratios of enclave and native tracts in the gravity models of the relational strengths are about twice those with quartiles (lower panel of Table~\ref{S2:tab:P}). In the adjusted gravity model, the log odds ratio of the top and bottom deciles is 0.75 (spatial-bootstrap interval 0.12 to 1.41). The racial and ethnic dissimilarity reduces it by 0.29 (0.02 to 0.65), and the remaining 0.46 is not statistically significant at the 5\% level ($-$0.19 to 1.14). The reduction is statistically significant at the 5\% level with 20, 40, and 80 clusters, whereas that of the quartiles is so only with 80 clusters (Table~\ref{S2:tab:H}). With 20 clusters, the interval of the adjusted gravity model reaches below zero ($-$0.04 to 1.59).

\begin{table}[htbp]
\centering\small
\caption{Foreign-born share of residence and of time away from home, the gravity benchmark, and the departures of trips out and visitors in from it, by deciles and quartiles of the foreign-born share (means over tracts). Departures are computed before rounding. Lower panel: log odds ratios of enclave and native tracts in the gravity models of Table~\ref{S2:tab:G}, with the quartiles (main) and with the deciles as types, with dyad-robust and spatial-bootstrap 95\% intervals.}\label{S2:tab:P}
\begin{tabular}{lrrrrrr}
\toprule
Group & Tracts & Residence & Away & Benchmark & Trips out & Visitors in \\ \midrule
Top decile (more than 38.5\% foreign-born) & 40 & 44.6 & 29.3 & 28.9 & 0.4 & 1.8 \\
Top quartile (enclave tracts) & 99 & 38.1 & 28.0 & 27.7 & 0.3 & 1.4 \\
Bottom quartile (native tracts) & 100 & 9.3 & 20.5 & 22.2 & $-$1.6 & $-$1.4 \\
Bottom decile (at most 9.1\% foreign-born) & 40 & 6.4 & 19.5 & 22.3 & $-$2.8 & $-$2.1 \\
\bottomrule
\end{tabular}

\medskip
{\footnotesize
\setlength{\tabcolsep}{3.5pt}
\begin{tabular}{lrrcccc}
\toprule
 & Quartiles & \multicolumn{5}{c}{Deciles} \\ \cmidrule(lr){2-2}\cmidrule(lr){3-7}
$\psi^{\text{grav}}_{\text{EN}}$ & Estimate & Estimate & Dyad-robust & 40 clusters & 20 clusters & 80 clusters \\ \midrule
Unadjusted gravity model & 1.67 & 2.79 & (2.00, 3.57) & (2.01, 4.48) & (2.16, 4.86) & (2.09, 4.17) \\
Gravity model with distance & 0.48 & 0.98 & (0.51, 1.45) & (0.36, 1.90) & (0.28, 1.96) & (0.24, 1.60) \\
Gravity model with distance and commuting & 0.41 & 0.85 & (0.41, 1.28) & (0.29, 1.49) & (0.13, 1.66) & (0.15, 1.37) \\
Adjusted gravity model & 0.36 & 0.75 & (0.33, 1.17) & (0.12, 1.41) & ($-$0.04, 1.59) & (0.11, 1.30) \\
Race-adjusted gravity model & 0.18 & 0.46 & (0.05, 0.88) & ($-$0.19, 1.14) & ($-$0.39, 1.28) & ($-$0.20, 1.00) \\
Adjusted minus race-adjusted & 0.18 & 0.29 & -- & (0.02, 0.65) & (0.02, 0.61) & (0.06, 0.61) \\
\bottomrule
\end{tabular}}
\end{table}

\FloatBarrier
\subsubsection{Different destinations within a tract}\label{S2:sec:different-destinations-within-a-tract}

\noindent Our measures give all residents of a tract the same surroundings away from home. In this section, we examine
how the measures would change if foreign-born and native-born residents of a tract went to different places. Suppose
that in every tract, foreign-born residents went to places $\Delta$ percentage points more foreign-born than their
native-born neighbors did. The county gap away from home would then rise by about $0.93\,\Delta$ points, which is $\Delta$ times 1 minus the residential gap as a fraction, 0.072. A difference of half a point within
tracts would add about as much as the whole excess of the observed gap over the gravity benchmark. A difference of about
two points would raise the gap away from home from a quarter to half of the residential gap
($1.86 + 0.93 \times 1.9 \approx 3.62$, half of 7.24). A difference of half a point in the other direction would remove the excess over the gravity benchmark, and a third of
a point would remove it with distances between centers of population. If foreign-born residents go to more
foreign-born places than their native-born neighbors, the gap between people is larger than the gap between tracts,
which is then a lower bound, and if they go to less foreign-born places, it is smaller. The data on tracts cannot show
which is the case.

\FloatBarrier
\subsubsection{The second mobility source}\label{S2:sec:the-second-mobility-source}

\noindent For each block group and month of 2019, Neighborhood Patterns Plus counts the devices from each home block
group that stop there. We assign its block groups to the 2010 tracts of this study through their 2020 tracts. Nearly all
2020 tracts lie almost entirely inside one 2010 tract, and every populated 2010 tract receives at least one 2020 tract.

\begin{figure}[htbp]
\centering\includegraphics{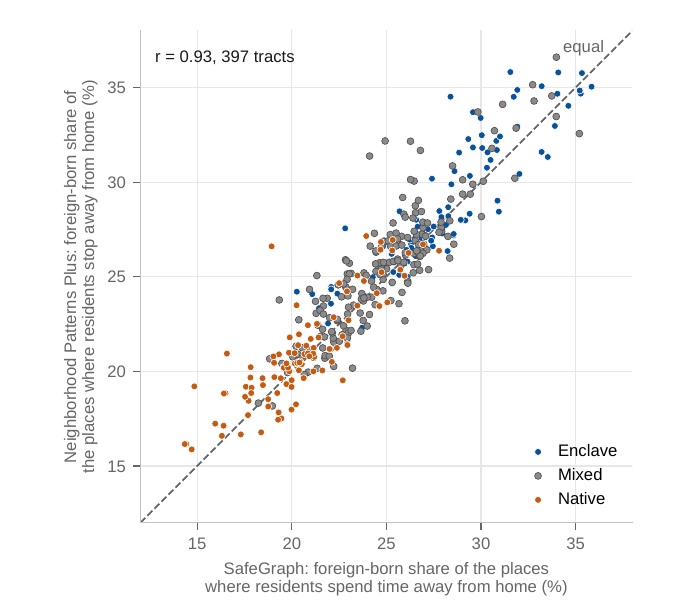}
\caption{\textbf{Agreement between two sources of mobility data.}
Foreign-born share of the tracts where residents spend their time away from home, from SafeGraph (share of time, November 2018 to January 2019, horizontal axis) and Advan Neighborhood Patterns Plus (share of stopping devices, 2019, vertical axis). Points are tracts, and the dashed line marks equal values. $r$: Pearson correlation coefficient.}\label{S2:fig:E}
\end{figure}

Across the 397 tracts, the away-from-home measures of the two sources correlate at 0.93 (Fig~\ref{S2:fig:E}). With Neighborhood Patterns Plus restricted to January 2019, the one month that the two sources
share, the correlation is 0.92. Much of this agreement reflects distance and the location of population and jobs,
because each source correlates almost as strongly with the gravity benchmark (0.87 for SafeGraph and 0.91 for
Neighborhood Patterns Plus). The departures of the two sources from the gravity benchmark, which remove what the
benchmark predicts, correlate at 0.67.

We fit the gravity and margin-preserving benchmarks separately to each source's own data (Table~\ref{S2:tab:Q}): the
relational strengths of SafeGraph and the shares of stopping devices, by home tract, of Neighborhood Patterns Plus
(2019). The two sources agree on which types of tracts depart from these benchmarks and in which direction, and their
gravity models with distance give nearly the same log odds ratio of enclave and native tracts.

\begin{table}[htbp]
\centering\small
\caption{Departures from the fitted benchmarks in the two mobility sources.
Each benchmark is fitted to the source's own data. Percentage points, except $\psi^{\text{grav}}_{\text{EN}}$.}\label{S2:tab:Q}
\begin{tabular}{|>{\raggedright\arraybackslash}p{3.6in}|r|r|}
\hline
 & \textbf{SafeGraph} & \textbf{Neighborhood Patterns Plus} \\ \hline
County gap away from home & 1.86 & 1.92 \\ \hline
Gap under the gravity benchmark & 1.41 & 1.50 \\ \hline
Excess over the gravity benchmark & 0.45 & 0.42 \\ \hline
Gap under the margin-preserving benchmark & 1.38 & 1.52 \\ \hline
Excess over the margin-preserving benchmark & 0.48 & 0.40 \\ \hline
Enclave minus native, away from home & 7.5 & 7.7 \\ \hline
Trips out minus gravity benchmark, enclave tracts & 0.3 & 0.3 \\ \hline
Trips out minus gravity benchmark, mixed tracts & 0.1 & 0.2 \\ \hline
Trips out minus gravity benchmark, native tracts & $-$1.6 & $-$1.6 \\ \hline
Trips out minus margin-preserving benchmark, enclave tracts & 0.8 & 0.6 \\ \hline
Trips out minus margin-preserving benchmark, mixed tracts & 0.2 & 0.2 \\ \hline
Trips out minus margin-preserving benchmark, native tracts & $-$1.2 & $-$1.1 \\ \hline
$\psi^{\text{grav}}_{\text{EN}}$, gravity model with distance & 0.48 & 0.47 \\ \hline
\end{tabular}
\end{table}

\FloatBarrier
\subsubsection{Larger spatial units}\label{S2:sec:larger-spatial-units}

\noindent Our measures depend on the size and shape of the areal units, the modifiable areal unit problem. In this
section, we merge neighboring tracts into larger units and recompute the county gaps (Table~\ref{S2:tab:R}). We form 200 and 100
units by $k$-means clustering of the coordinates of the tract centers, and we use the 80, 40, and 20 clusters of the
spatial block bootstrap (Table~\ref{S2:tab:H}). The relational strength from one unit to another averages those of its tracts,
weighted by their numbers of devices, so it is the average share of their assigned time that the unit's devices spend
in the other unit. Time in other tracts of the same unit becomes time at home. The foreign-born share of a unit is that
of its residents. We refit the gravity benchmark to the units' shares of time away from home, with distances between
their population-weighted centers. We do not refit the network regressions or the gravity models of the relational strengths, because
larger units mix the types of tracts.

As the units grow, the residential gap falls, from 7.24 percentage points with tracts to 3.90 with 40 units, because
larger units mix more foreign-born and native-born residents. The gap away from home falls faster, from 26\% of the
residential gap with tracts to 19\% with 40 units and 11\% with 20 units, because merging turns time in nearby
tracts, which are alike in composition, into time at home. The gap over all time, home unit included, stays at about
three fifths of the residential gap. The excess over the gravity benchmark stays positive at every scale, from 0.45
points with tracts to 0.14 with 40 units and 0.22 with 20 units. With 20 units, the gaps away from home and under the
benchmark are both small. Measured with tracts, the gap away from home is therefore a larger fraction of the residential
gap than with larger units, but an excess over the benchmark remains at every scale.

\begin{table}[htbp]
\centering\small
\caption{County gaps with larger spatial units. Units: tracts, $k$-means units of neighboring tracts,
and the clusters of the spatial block bootstrap. Time in the home unit: mean over units. Gaps and excess in percentage
points. Away/res.: gap away from home over the residential gap. Benchmark: gap under the gravity benchmark refitted to
the units. Excess/res.: excess over the residential gap.}\label{S2:tab:R}
\setlength{\tabcolsep}{4pt}
\begin{tabular}{lrrrrrrrrr}
\toprule
 & Tracts & Time in & \multicolumn{3}{c}{County gap} & Away/ & & & Excess/ \\ \cmidrule(lr){4-6}
Units & per unit & home unit (\%) & Residence & All time & Away & res. & Benchmark & Excess & res. \\ \midrule
Tracts (main) & 1.0 & 43.5 & 7.24 & 4.13 & 1.86 & 0.26 & 1.41 & 0.45 & 0.062 \\
200 units & 2.0 & 45.8 & 6.08 & 3.55 & 1.45 & 0.24 & 1.14 & 0.31 & 0.051 \\
100 units & 4.0 & 48.3 & 5.17 & 3.05 & 1.12 & 0.22 & 0.89 & 0.23 & 0.045 \\
80 units & 5.0 & 50.6 & 4.79 & 2.88 & 1.05 & 0.22 & 0.85 & 0.20 & 0.041 \\
40 units & 9.9 & 54.8 & 3.90 & 2.45 & 0.75 & 0.19 & 0.61 & 0.14 & 0.035 \\
20 units & 19.9 & 60.3 & 3.01 & 1.93 & 0.33 & 0.11 & 0.10 & 0.22 & 0.074 \\
\bottomrule
\end{tabular}
\end{table}

\FloatBarrier
\subsection{Other analyses}\label{S2:sec:other-analyses}

\FloatBarrier
\subsubsection{Sources of exposure}\label{S2:sec:sources-of-exposure}

\begin{figure}[htbp]
\centering\includegraphics{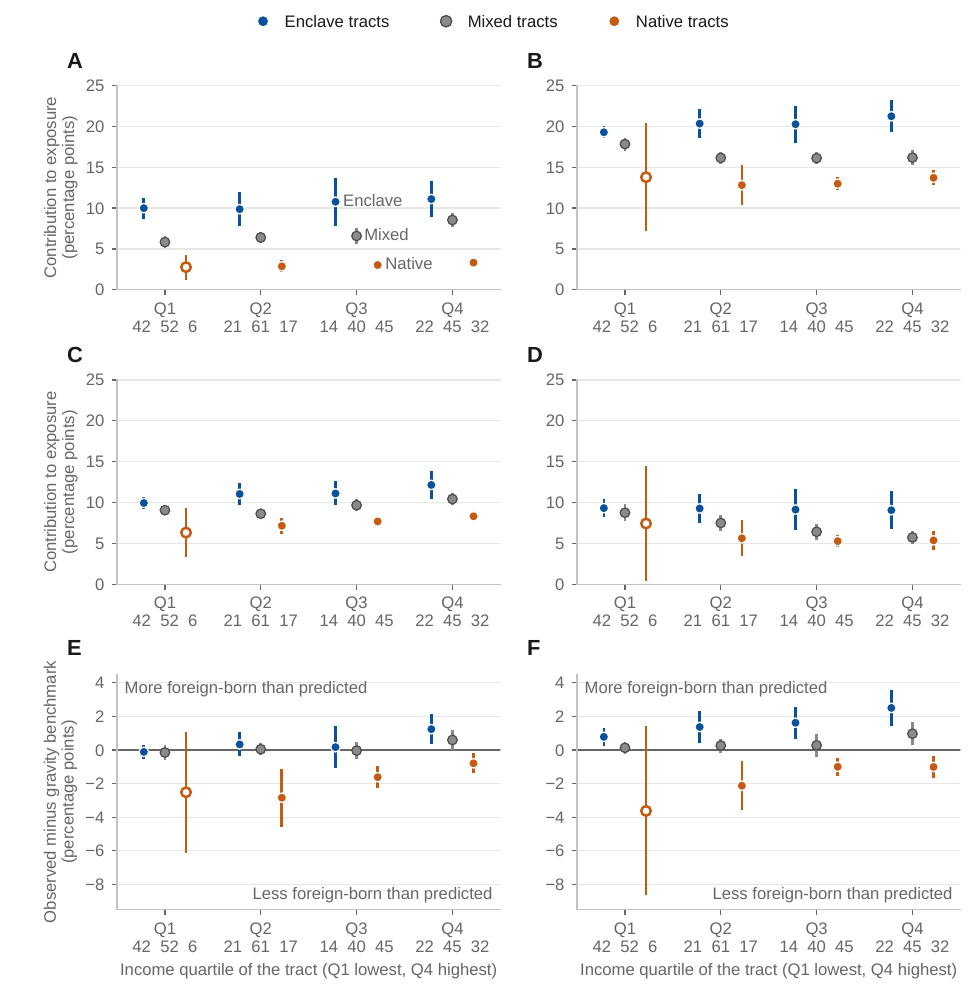}
\caption{\textbf{Sources of exposure to the foreign-born, by tract type and income.}
A--D: Contributions to exposure, the terms of the decomposition in the text, in percentage points, from fellow residents in the home tract (A), trips out (C), and visitors in (D), as phones record time. Phones under-record time at home, so A understates and B to D overstate these contributions. B is the sum of C and D. E, F: Departures from the gravity benchmark of the trips out (E) and of the visitors in (F). Points: means over the tracts of each type in each quartile of tract median household income, with 95\% confidence intervals across tracts, which do not allow for spatial dependence. Below each axis: numbers of enclave, mixed, and native tracts in each quartile. Open circles: fewer than 10 tracts. Layout after Zhang and Cheng~\cite{zhang_mobility-based_2025}.}\label{S2:fig:F}
\end{figure}

\noindent Following Zhang and Cheng~\cite{zhang_mobility-based_2025}, we split each tract's exposure to the foreign-born into contact with three
groups: fellow residents in the home tract, the residents of the tracts visited (trips out), and visitors from other
tracts (visitors in) (Table~\ref{S2:tab:S}). Let $w_{j,k} = r_j \tilde{\theta}_{j,k}$ be the time of the residents of tract $j$ in tract $k$, scaled to the number of residents of $j$, with the notation of the main text. The foreign-born share of all three groups together is
\begin{equation*}
S^{\text{dec}}_j = \frac{w_{j,j}\,\pi_j + \sum_{k \neq j} w_{j,k}\,\pi_k + \sum_{k \neq j} w_{k,j}\,\pi_k}{w_{j,j} + \sum_{k \neq j} w_{j,k} + \sum_{k \neq j} w_{k,j}},
\end{equation*}
and the three terms of the numerator, each divided by the common denominator, are the contributions of fellow residents, trips out, and visitors in. For every type of tract, trips out and visitors in together contribute more than fellow
residents. This holds for time as phones record it, which understates time at home (see the main text). If every
tract's residents spent the same share $h$ of their time in their home tract, fellow residents would make up 34\% to 37\%
of contact at $h = 0.5$, and 54\% to 57\% at $h = 0.7$. A share of 0.7 is near the share of time that survey
respondents spend in a residence. From a share of about 0.65 on, fellow residents make up more of the contact than trips out and visitors in together
(rows ``Common share of time at home'' of Table~\ref{S2:tab:S}). Fig~\ref{S2:fig:F} shows the contributions and departures by income quartile. The last rows of Table~\ref{S2:tab:S} give the away-from-home measure and the departure of the trips out from the gravity benchmark by quartile, and the number of tracts of each type in each quartile. Of the 22 enclave tracts of the highest quartile, 21 lie east of Lake Washington. This decomposition follows
the verbal definition of Zhang and Cheng~\cite{zhang_mobility-based_2025}, whereas their printed formula places the foreign-born shares in both the numerator
and the denominator.

\begin{table}[htbp]
\centering\small
\caption{Sources of exposure to the foreign-born, by tract type.
Exposure splits into contact with fellow residents in the home tract, with the residents of the tracts
visited (trips out), and with people who visit from other tracts (visitors in). Share of contact: each group's share of
the denominator of the decomposition in the text. Foreign-born share: of the home tract, of the tracts visited, or of the visitors' home
tracts. Contribution: each group's term in the decomposition, in percentage points. The three contributions sum to total
exposure. Because it counts visitors, total exposure differs from the measure for all time in Table~\ref{tab:exposure}. Gravity benchmark: the foreign-born share of the tracts that residents would visit, and of the home tracts of the
visitors that a tract would receive, under the gravity benchmark (see Section~\ref{S2:sec:benchmarks-for-time-away-from-home}). Departure:
observed share minus benchmark share, in percentage points, computed before rounding. Means over the tracts of each
type. Last rows: by quartile of tract median household income, the away-from-home measure, the departure of the trips out from the gravity benchmark (means over the tracts of each type), and the number of tracts of each type.}\label{S2:tab:S}
\begin{tabular}{|l|r|r|r|}
\hline
 & \textbf{Enclave} & \textbf{Mixed} & \textbf{Native} \\ \hline
\multicolumn{4}{|l|}{\textit{Fellow residents in the home tract}} \\ \hline
Share of contact (\%) & 27.4 & 31.4 & 33.5 \\ \hline
Foreign-born share (\%) & 38.1 & 21.6 & 9.3 \\ \hline
Contribution & 10.3 & 6.8 & 3.1 \\ \hline
\multicolumn{4}{|l|}{\textit{Residents of the tracts visited (trips out)}} \\ \hline
Share of contact (\%) & 38.5 & 37.8 & 37.8 \\ \hline
Foreign-born share (\%) & 28.0 & 24.8 & 20.5 \\ \hline
Contribution & 10.8 & 9.4 & 7.7 \\ \hline
\multicolumn{4}{|l|}{\textit{Visitors from other tracts (visitors in)}} \\ \hline
Share of contact (\%) & 34.0 & 30.9 & 28.7 \\ \hline
Foreign-born share (\%) & 27.6 & 23.8 & 18.8 \\ \hline
Contribution & 9.2 & 7.2 & 5.5 \\ \hline
Total exposure & 30.4 & 23.4 & 16.3 \\ \hline
Gravity benchmark, tracts visited & 27.7 & 24.7 & 22.2 \\ \hline
Gravity benchmark, visitors' home tracts & 26.2 & 23.4 & 20.1 \\ \hline
Departure, tracts visited & 0.3 & 0.1 & $-1.6$ \\ \hline
Departure, visitors' home tracts & 1.4 & 0.4 & $-1.4$ \\ \hline
Residents' assigned time in the home tract (\%) & 40.2 & 43.9 & 45.9 \\ \hline
\multicolumn{4}{|l|}{\textit{Common share of time at home $h$: fellow residents' share of contact (\%)}} \\ \hline
$h = 0.5$ & 34.2 & 35.6 & 36.6 \\ \hline
$h = 0.6$ & 43.5 & 45.1 & 46.2 \\ \hline
$h = 0.7$ & 54.1 & 55.8 & 56.9 \\ \hline
\multicolumn{4}{|l|}{\textit{Away from home (\%), by quartile of tract median household income}} \\ \hline
Lowest quartile & 26.5 & 24.4 & 20.3 \\ \hline
Second quartile & 27.8 & 23.8 & 20.1 \\ \hline
Third quartile & 28.5 & 24.4 & 20.2 \\ \hline
Highest quartile & 30.7 & 26.9 & 21.3 \\ \hline
\multicolumn{4}{|l|}{\textit{Departure of the trips out from the gravity benchmark, by quartile of tract median household income}} \\ \hline
Lowest quartile & $-0.1$ & $-0.1$ & $-2.5$ \\ \hline
Second quartile & 0.3 & 0.0 & $-2.8$ \\ \hline
Third quartile & 0.2 & 0.0 & $-1.6$ \\ \hline
Highest quartile & 1.2 & 0.6 & $-0.8$ \\ \hline
\multicolumn{4}{|l|}{\textit{Number of tracts by quartile of tract median household income}} \\ \hline
Lowest quartile & 42 & 52 & 6 \\ \hline
Second quartile & 21 & 61 & 17 \\ \hline
Third quartile & 14 & 40 & 45 \\ \hline
Highest quartile & 22 & 45 & 32 \\ \hline
\end{tabular}
\end{table}

\FloatBarrier

\subsubsection{Periods of the day and week}\label{S2:sec:periods-of-the-day-and-week}

\noindent Segregation may differ between the hours of work and of leisure, so we compute the main measures for four
periods, in Pacific time (Table~\ref{S2:tab:T}):

\begin{itemize}
\item working hours, weekdays from 9 a.m. to 5 p.m.,
\item weekday evenings, from 5 p.m. to 10 p.m.,
\item weekends and holidays, from 9 a.m. to 10 p.m.,
\item nights, from 10 p.m. to 9 a.m.
\end{itemize}

The holidays are Thanksgiving and the day after, December 24, 25, and 31, January 1, and Martin Luther King Jr. Day.
Each interval between pings belongs to the period in which it starts. Every populated tract has at least 20 devices with one hour of assigned time in a period (minimums of 24, 20, 23, and 23 in the four periods). For each period, the relational strengths average
the devices' shares of their time in that period over the devices with at least one hour of it, and we refit the
benchmarks to that period. The intervals come from 1,000 replicates of the spatial block bootstrap of Table~\ref{S2:tab:H}, with 40
clusters, in which we refit the benchmarks and the gravity model with distance to the period in every replicate. For
all hours, the intervals come from the same replicates, and for the measures that Table~\ref{S2:tab:H} reports, they are those of
Table~\ref{S2:tab:H}.

Time away from home is less segregated during working hours than in the evenings and on weekends. Its excess over the benchmarks grows from working hours
to weekends. The difference in the log odds ratio of the gravity model with distance between working hours and weekends
is not statistically significant at the 5\% level. Each period rests on fewer and partly different devices. For the
29,517 devices with at least one hour of assigned time in every period, the gap away from home is 1.72 percentage
points during working hours, 1.93 in the evenings and on weekends, and 1.90 at night. The differences from working hours are
nearly the same as for all devices (lower panel of Table~\ref{S2:tab:T}, row for the devices observed in every period).

The study period includes Thanksgiving, Christmas, and New Year, when routines differ. Without the weeks of November 19 to 25 and of December 22 to January 1, each period keeps 87\% to 96\% of its devices (middle panel of Table~\ref{S2:tab:T}). The gap away from home is then 0.21 percentage points larger on weekends than during working hours and 0.23 points larger in the evenings, and both intervals exclude zero (lower panel). The excess over the benchmarks still grows from working hours to weekends, by 0.12 points over the gravity benchmark and 0.11 over the margin-preserving benchmark, but neither growth is statistically significant at the 5\% level. These intervals come from a separate run of 1,000 replicates with the same clusters. For all days, this run gives intervals of the gaps, the excesses, and their differences within 0.05 points of those above.

\begin{table}[htbp]
\centering\footnotesize
\caption{The main measures by period of the day and week.
Working hours: weekdays 9 a.m. to 5 p.m. Weekday evenings: 5 p.m. to 10 p.m. Weekends: weekends and holidays, 9 a.m. to 10 p.m. Nights: 10 p.m. to 9 a.m. Spatial-bootstrap 95\% intervals below the estimates, with the benchmarks and the gravity model with distance refitted to each period (lower panel, row for the devices observed in every period: 200 replicates). Gaps, excesses, and departures in percentage points. Lower panel: differences between periods, with spatial-bootstrap 95\% intervals. Without the holiday weeks (middle panel and last rows): November 19 to 25, 2018, and December 22, 2018, to January 1, 2019, left out, with intervals from a separate run of 1,000 replicates.}\label{S2:tab:T}
\setlength{\tabcolsep}{3pt}
\begin{tabular}{|>{\raggedright\arraybackslash}p{2.1in}|*{5}{>{\centering\arraybackslash}p{0.78in}|}}
\hline
\textbf{Measure} & \textbf{All hours} & \textbf{Working hours} & \textbf{Weekday evenings} & \textbf{Weekends} & \textbf{Nights} \\ \hline
Devices & 75,314 & 48,327 & 42,305 & 44,162 & 51,904 \\
\hline
Time in the home tract, mean over tracts (\%) & 43.5 & 37.9 & 47.7 & 46.9 & 50.0 \\
\hline
Away from home, enclave tracts (\%) & 28.0 & 28.6 & 28.3 & 28.0 & 27.8 \\
\hline
Away from home, mixed tracts (\%) & 24.8 & 25.5 & 24.8 & 24.7 & 24.4 \\
\hline
Away from home, native tracts (\%) & 20.5 & 21.7 & 20.4 & 20.0 & 20.1 \\
\hline
Enclave minus native, away from home & 7.46 & 6.83 & 7.86 & 8.06 & 7.69 \\
 & {\scriptsize (5.61, 9.39)} & {\scriptsize (4.94, 8.68)} & {\scriptsize (5.92, 9.77)} & {\scriptsize (6.10, 9.89)} & {\scriptsize (5.58, 9.40)} \\
\hline
County gap, away from home & 1.86 & 1.73 & 1.95 & 1.98 & 1.89 \\
 & {\scriptsize (1.25, 2.52)} & {\scriptsize (1.10, 2.36)} & {\scriptsize (1.29, 2.62)} & {\scriptsize (1.30, 2.63)} & {\scriptsize (1.25, 2.50)} \\
\hline
County gap, all time & 4.13 & 3.79 & 4.38 & 4.33 & 4.47 \\
\hline
Excess over the gravity benchmark & 0.45 & 0.41 & 0.48 & 0.56 & 0.47 \\
 & {\scriptsize (0.18, 0.62)} & {\scriptsize (0.13, 0.56)} & {\scriptsize (0.18, 0.69)} & {\scriptsize (0.25, 0.77)} & {\scriptsize (0.20, 0.64)} \\
\hline
Excess over the margin-preserving benchmark & 0.48 & 0.45 & 0.54 & 0.58 & 0.49 \\
 & {\scriptsize (0.23, 0.62)} & {\scriptsize (0.19, 0.60)} & {\scriptsize (0.28, 0.69)} & {\scriptsize (0.29, 0.76)} & {\scriptsize (0.22, 0.62)} \\
\hline
Trips out minus gravity benchmark, enclave tracts & 0.32 & 0.41 & 0.44 & 0.57 & 0.53 \\
\hline
Trips out minus gravity benchmark, native tracts & $-$1.61 & $-$1.33 & $-$1.68 & $-$1.90 & $-$1.54 \\
\hline
$\psi^{\text{grav}}_{\text{EN}}$, gravity model with distance & 0.48 & 0.51 & 0.54 & 0.66 & 0.48 \\
 & {\scriptsize (0.17, 0.86)} & {\scriptsize (0.24, 0.94)} & {\scriptsize (0.26, 0.92)} & {\scriptsize (0.36, 1.00)} & {\scriptsize (0.22, 0.88)} \\
\hline
\end{tabular}

\smallskip
\begin{tabular}{|>{\raggedright\arraybackslash}p{2.1in}|*{4}{>{\centering\arraybackslash}p{0.98in}|}}
\hline
\textbf{Without the holiday weeks} & \textbf{Working hours} & \textbf{Weekday evenings} & \textbf{Weekends} & \textbf{Nights} \\ \hline
Devices & 46,436 & 40,787 & 38,559 & 48,992 \\ \hline
County gap, away from home & 1.73\newline {\scriptsize (1.14, 2.36)} & 1.96\newline {\scriptsize (1.34, 2.67)} & 1.94\newline {\scriptsize (1.32, 2.61)} & 1.91\newline {\scriptsize (1.31, 2.55)} \\ \hline
Excess over the gravity benchmark & 0.40\newline {\scriptsize (0.14, 0.56)} & 0.49\newline {\scriptsize (0.21, 0.69)} & 0.53\newline {\scriptsize (0.24, 0.73)} & 0.49\newline {\scriptsize (0.23, 0.65)} \\ \hline
Excess over the margin-preserving benchmark & 0.45\newline {\scriptsize (0.20, 0.60)} & 0.55\newline {\scriptsize (0.28, 0.70)} & 0.56\newline {\scriptsize (0.29, 0.73)} & 0.50\newline {\scriptsize (0.24, 0.63)} \\ \hline
$\psi^{\text{grav}}_{\text{EN}}$, gravity model with distance & 0.49\newline {\scriptsize (0.22, 0.90)} & 0.55\newline {\scriptsize (0.24, 0.92)} & 0.64\newline {\scriptsize (0.32, 1.00)} & 0.51\newline {\scriptsize (0.22, 0.91)} \\ \hline
\end{tabular}

\smallskip
\begin{tabular}{|>{\raggedright\arraybackslash}p{2.1in}|*{4}{>{\centering\arraybackslash}p{0.98in}|}}
\hline
\textbf{Difference} & \textbf{Evenings minus working hours} & \textbf{Weekends minus working hours} & \textbf{Nights minus working hours} & \textbf{Weekends minus evenings} \\ \hline
Gap away from home & 0.22\newline {\scriptsize (0.10, 0.36)} & 0.25\newline {\scriptsize (0.08, 0.40)} & 0.16\newline {\scriptsize (0.00, 0.31)} & 0.03\newline {\scriptsize ($-$0.07, 0.11)} \\ \hline
Excess over the gravity benchmark & 0.08\newline {\scriptsize ($-$0.03, 0.21)} & 0.15\newline {\scriptsize (0.02, 0.29)} & 0.07\newline {\scriptsize ($-$0.04, 0.18)} & 0.08\newline {\scriptsize ($-$0.03, 0.17)} \\ \hline
Excess over the margin-preserving benchmark & 0.09\newline {\scriptsize ($-$0.01, 0.18)} & 0.13\newline {\scriptsize (0.02, 0.24)} & 0.04\newline {\scriptsize ($-$0.08, 0.13)} & 0.04\newline {\scriptsize ($-$0.05, 0.13)} \\ \hline
Enclave minus native, away from home & 1.03\newline {\scriptsize (0.53, 1.59)} & 1.23\newline {\scriptsize (0.60, 1.74)} & 0.86\newline {\scriptsize (0.20, 1.38)} & 0.20\newline {\scriptsize ($-$0.26, 0.57)} \\ \hline
Gap away from home, devices observed in every period & 0.21\newline {\scriptsize (0.06, 0.36)} & 0.21\newline {\scriptsize (0.02, 0.39)} & 0.19\newline {\scriptsize ($-$0.01, 0.37)} & 0.00\newline {\scriptsize ($-$0.07, 0.07)} \\ \hline
$\psi^{\text{grav}}_{\text{EN}}$ & 0.03\newline {\scriptsize ($-$0.18, 0.20)} & 0.15\newline {\scriptsize ($-$0.10, 0.31)} & $-$0.03\newline {\scriptsize ($-$0.19, 0.14)} & 0.12\newline {\scriptsize ($-$0.05, 0.29)} \\ \hline
Gap away from home, without the holiday weeks & 0.23\newline {\scriptsize (0.10, 0.38)} & 0.21\newline {\scriptsize (0.03, 0.37)} & 0.18\newline {\scriptsize ($-$0.00, 0.33)} & $-$0.02\newline {\scriptsize ($-$0.13, 0.08)} \\ \hline
Excess over the gravity benchmark, without the holiday weeks & 0.09\newline {\scriptsize ($-$0.02, 0.23)} & 0.12\newline {\scriptsize ($-$0.02, 0.27)} & 0.09\newline {\scriptsize ($-$0.03, 0.19)} & 0.03\newline {\scriptsize ($-$0.07, 0.13)} \\ \hline
Excess over the margin-preserving benchmark, without the holiday weeks & 0.10\newline {\scriptsize ($-$0.00, 0.19)} & 0.11\newline {\scriptsize ($-$0.01, 0.23)} & 0.05\newline {\scriptsize ($-$0.07, 0.14)} & 0.02\newline {\scriptsize ($-$0.07, 0.10)} \\ \hline
$\psi^{\text{grav}}_{\text{EN}}$, without the holiday weeks & 0.06\newline {\scriptsize ($-$0.16, 0.22)} & 0.14\newline {\scriptsize ($-$0.12, 0.31)} & 0.01\newline {\scriptsize ($-$0.15, 0.20)} & 0.08\newline {\scriptsize ($-$0.11, 0.22)} \\ \hline
\end{tabular}
\end{table}

\FloatBarrier

\FloatBarrier
\subsubsection{People born in the same country}\label{S2:sec:people-born-in-the-same-country}

\noindent Co-national isolation measures whether people born in the same country live and spend time in the same
places. For people born in a given country, it is the share of residents born in that country in the tracts where they
live, divided by that country's share of the county population. A value of 1 means no concentration. In Table~\ref{S2:tab:U}, we give
it for the 15 most common countries of birth, by residence, in the activity spaces of their tracts, and away from home,
observed and under two benchmarks. Together, these 15 countries are the birthplaces of 71\% of the 507,576 foreign-born residents of the county.

Sampling error in the ACS estimates inflates co-national isolation by residence, more for small groups, whose counts by tract have large margins of error. We correct it as we correct the residential gap. With $\pi^{c}_j$ the share of the residents of tract $j$ born in the country, $r_j$ the number of residents, and $f^{c}_j = r_j \pi^{c}_j$ the number born there, the isolation by residence is $\sum_j f^{c}_j \pi^{c}_j / \sum_j f^{c}_j$. Because the expected square of an estimated share exceeds the square of the share by its sampling variance $v_j$, we subtract $\sum_j r_j v_j / \sum_j f^{c}_j$, with $v_j$ from the ACS formula for the standard error of a proportion. In activity space, home tract included, the same error enters through the time in the home tract, and we subtract $\sum_j r_j \theta_{j,j} v_j / \sum_j f^{c}_j$. Away from home, no correction is needed, because the shares of different tracts are estimated independently. The correction assumes that the errors of different tracts are independent.

Corrected, co-national isolation by residence ranges from 1.25 (Canada) to 11.09 (Somalia) times the county share, and in activity space from 1.18 to 6.42. It still falls from residence to activity space for every country, to between 58\% and 94\% of its corrected value by residence (Table~\ref{S2:tab:U}).

\begin{table}[htbp]
\centering\small
\caption{Co-national isolation relative to the county share: by residence, in activity space (home tract included), away from home, and under the inverse-distance and gravity benchmarks for time away from home. Corrected: with the sampling error of the ACS estimates removed. Residents: county residents born in the country (ACS).}\label{S2:tab:U}
\setlength{\tabcolsep}{4pt}
\begin{tabular}{lrrrrrrrr}
\toprule
 & & \multicolumn{2}{c}{Residence} & \multicolumn{2}{c}{Activity space} & & \multicolumn{2}{c}{Benchmarks} \\
\cmidrule(lr){3-4}\cmidrule(lr){5-6}\cmidrule(lr){8-9}
Country of birth & Residents & Estimate & Corrected & Estimate & Corrected & Away & Inverse distance & Gravity \\ \midrule
Somalia & 7,115 & 14.13 & 11.09 & 7.65 & 6.42 & 2.91 & 2.04 & 2.93 \\
Ethiopia & 14,182 & 6.95 & 5.28 & 4.14 & 3.46 & 2.20 & 1.38 & 1.80 \\
Ukraine & 12,595 & 4.38 & 3.00 & 2.85 & 2.22 & 1.50 & 1.45 & 1.64 \\
India & 60,992 & 4.24 & 4.01 & 2.87 & 2.78 & 2.11 & 1.44 & 2.00 \\
Hong Kong & 7,235 & 3.69 & 2.04 & 2.26 & 1.58 & 1.32 & 1.16 & 1.23 \\
Vietnam & 34,309 & 3.24 & 2.81 & 2.21 & 2.02 & 1.47 & 1.36 & 1.41 \\
Russia & 8,578 & 3.03 & 1.47 & 1.90 & 1.26 & 1.18 & 1.07 & 1.15 \\
Taiwan & 11,134 & 2.93 & 1.96 & 2.05 & 1.65 & 1.42 & 1.19 & 1.35 \\
China & 55,602 & 2.70 & 2.47 & 1.91 & 1.82 & 1.46 & 1.21 & 1.40 \\
Japan & 10,022 & 2.64 & 1.65 & 1.81 & 1.42 & 1.35 & 1.11 & 1.30 \\
Korea & 21,345 & 2.62 & 2.08 & 1.83 & 1.60 & 1.34 & 1.11 & 1.25 \\
Mexico & 56,512 & 2.60 & 2.25 & 1.95 & 1.79 & 1.44 & 1.20 & 1.36 \\
Philippines & 31,980 & 2.43 & 1.94 & 1.80 & 1.59 & 1.31 & 1.20 & 1.22 \\
United Kingdom & 10,576 & 2.36 & 1.53 & 1.68 & 1.32 & 1.13 & 1.09 & 1.12 \\
Canada & 19,107 & 1.66 & 1.25 & 1.36 & 1.18 & 1.11 & 1.10 & 1.16 \\
\bottomrule
\end{tabular}
\end{table}

\begin{figure}[htbp]
\centering\includegraphics{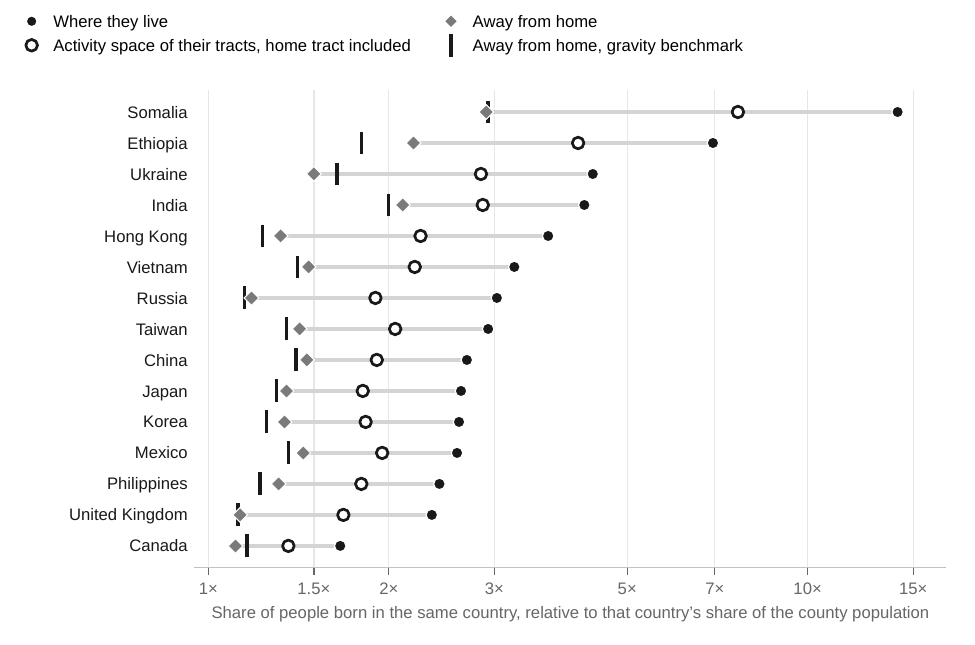}
\caption{\textbf{Co-national isolation of the 15 most common countries of birth.}
Share of people born in the same country, relative to that country's share of the county population (logarithmic scale). Filled circles: the tracts where people born there live. Open circles: the places where the residents of those tracts spend their time, home tract included. Diamonds and ticks: their places away from home, observed and under the gravity benchmark. Weighted by the number of people born in the country in each home tract.}\label{S2:fig:G}
\end{figure}

Fig~\ref{S2:fig:G} shows the uncorrected values. For every country, isolation is lower in the activity spaces of their tracts than by residence, and lower still away
from home. Away from home, it is close to what the gravity benchmark predicts, except for people born in Ethiopia, for
whom it is higher.

\FloatBarrier
\subsubsection{Ties to countries of origin}\label{S2:sec:ties-to-countries-of-origin}

\noindent Enclaves are thought to keep their residents tied to their countries of origin. We measure such ties with
Meta's Social Connectedness Index (SCI) of Facebook friendships as of January 2026. The
index measures how likely Facebook users in one area are to be friends with users in another, relative to the number of
users in each~\cite{bailey_social_2018}. A tract's index to a country averages that of its ZIP code areas, weighted by the workers living in
each part of the tract. We matched 107 countries of birth in the ACS to the index, which omits mainland China, Hong
Kong, Macau, Iran, Cuba, and Syria.

We relate a tract's log index to a country to the percentage of its residents born there. We compute rank correlations
across tracts for each of the 15 largest origin countries in the index, and we pool the countries in a panel regression
with tract and country fixed effects. We cluster its standard errors by country, by ZIP code area, which many tracts
share, or two-way by both~\cite{cameron_robust_2011}. A tract's overall ties to King County's immigrant origins average its index over
countries, weighted by the county's distribution of countries of birth.

\begin{figure}[htbp]
\centering\includegraphics{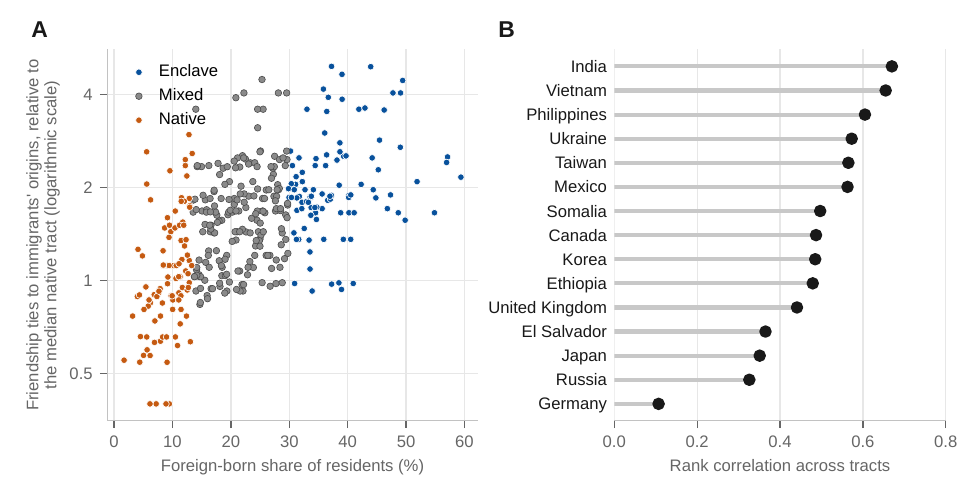}
\caption{\textbf{Facebook friendship ties to residents' countries of origin.}
A: Each tract's Social Connectedness Index to the origin countries of King County's immigrants (weighted by the county's countries of birth), relative to the median native tract, against its foreign-born share. B: Rank correlation across tracts between the index to a country and the share of residents born there, for the 15 most common countries of birth that the index covers. The index omits mainland China, Hong Kong, Macau, Iran, Cuba, and Syria. Friendships as of January 2026.}\label{S2:fig:H}
\end{figure}

Tracts with more immigrants from a country have more Facebook friendship ties to that country (Fig~\ref{S2:fig:H}). In the panel
regression, each additional percentage point of residents born in a country goes with a 22\% higher index to that
country, statistically significant at the 5\% level under each way of clustering.

Enclave tracts have 1.97 times the index of native tracts to the origins of King County's immigrants, and 0.76 times
their index to the US. They have 4.1 times the foreign-born share of native tracts, however. Their higher index reflects
their larger immigrant share, not more ties per immigrant, so the data do not show that immigrants in enclave tracts
have more ties to their countries of origin than immigrants elsewhere. Friendship ties measured in 2026 may reflect
migration and residential moves since 2019.

\FloatBarrier
\subsubsection{Activity spaces of individual residents}\label{S2:sec:activity-spaces-of-individual-residents}

\noindent The measures for tracts give all residents of a tract the same activity space. In this section, we describe
the activity space of each resident. Following Wu et al.~\cite{wu_estimation_2025}, we compute each device's individual proportional time in
the cells of a 250 m grid, from Eq~(\ref{eq:cpt}) with the same gap threshold. The level-$\gamma$ activity space
of device $i$, its individual activity space $\mathcal{A}_{i,\gamma}$, is the smallest set of cells in which it spends at least $\gamma$\% of its
assigned time. The full activity space (level 100) holds every cell with assigned time. We call the level-50 activity
space the \textit{core activity space}, rather than the home activity space of Wu et al., because app pings record time
at home poorly. We use the data collected from the 73,145 devices with at least one hour of assigned time in the cells of the populated tracts.

The number of cells in an activity space measures how widely a person's routine spreads~\cite{wu_estimation_2025,williams_measures_2015}. Following Wu et al., we
model it with a log-linear model at the levels 50, 55, \ldots, 95. The covariates are the type of the home tract, a
natural cubic spline in the level, their interactions, and the standardized logarithms of the density at home and of
the device's hours of assigned time. We estimate the model by generalized estimating equations~\cite{liang_longitudinal_1986}, with standard
errors clustered by home tract. Unlike Wu et al., we use an independence working correlation and adjust for the hours.
The rate ratio at a level compares the expected activity spaces of residents of enclave or mixed tracts and of native
tracts with equal hours and density at home.

A person's exposure to the foreign-born over an activity space is the time-weighted foreign-born share of the places in it,

\begin{equation*}
S_i(\gamma) = \frac{\sum_{c \in \mathcal{A}_{i,\gamma}} \sum_{k} \mu_{i,c,k}\, \pi_k}{\sum_{c \in \mathcal{A}_{i,\gamma}} \mu_{i,c}},
\end{equation*}

where $\mu_{i,c}$ is the individual proportional time of device $i$ in cell $c$ and $\mu_{i,c,k}$ is the part of it
spent in tract $k$. As in the main text, $\pi_k$ is the foreign-born share of tract $k$. For each person, we compare the exposure in the core
with the exposures in the full activity space and in its cells outside the core. We average these paired differences
by type of home tract, with standard errors clustered by home tract. Unlike the measures for tracts, these measures do
not assume that the residents of a tract share an activity space, and every resident counts equally.

\begin{figure}[htbp]
\centering\includegraphics{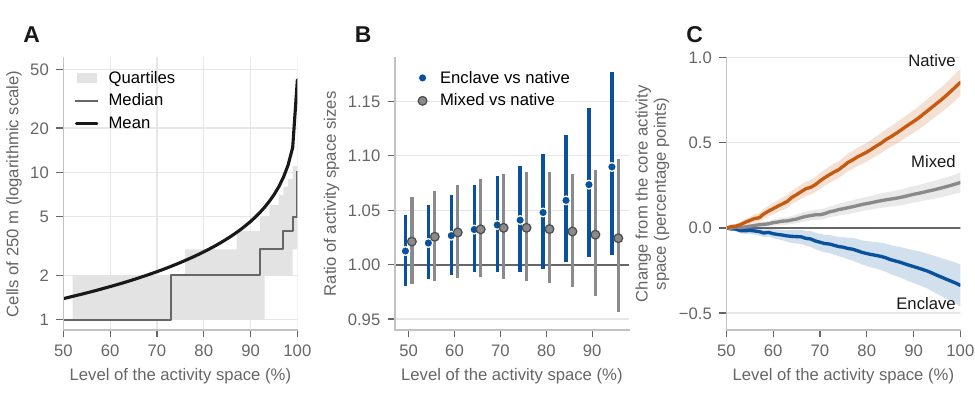}
\caption{\textbf{Activity spaces of individual residents.}
A: Number of 250 m cells in the activity space by its level, the share of a device's assigned time that it holds (mean, median, and quartiles over 73,145 devices). The core activity space is level 50. B: Size of the activity spaces of residents of enclave and mixed tracts relative to residents of native tracts with the same hours of assigned time and home density (log-linear model). C: Mean change in exposure to the foreign-born, $S_i(\gamma)$, from the core activity space to each level, by type of home tract. Intervals in B and bands in C: 95\% confidence intervals, clustered by home tract.}\label{S2:fig:I}
\end{figure}

Individual activity spaces are compact (Fig~\ref{S2:fig:I} and Table~\ref{S2:tab:V}). For three quarters of the devices of every type, the core
activity space is a single cell. It reaches into the estimated home tract for only about half of the devices, which
suggests that time at home is under-recorded and that some estimated homes are wrong.

Residents of enclave tracts do not have smaller activity spaces than residents of native tracts. With equal hours and
density at home, their core activity spaces have the same size (a rate ratio of 1.01), and at level 95 they are slightly
larger (1.09, Fig~\ref{S2:fig:I}, panel B, and Table~\ref{S2:tab:W}). Because most cores are a single cell, the core leaves little room for
differences in size. Taken together, the differences between types of home tract are not statistically significant at
the 5\% level (robust Wald test, $p = 0.25$). Activity spaces grow with the hours of assigned time, and their
association with the density of the home tract is not statistically significant at the 5\% level ($p = 0.41$).

Individual activity spaces remain strongly segregated, and exposure to the foreign-born changes little as they extend
beyond the core (Fig~\ref{S2:fig:I}, panel C, and Table~\ref{S2:tab:V}). By the foreign-born share of their home tracts, residents of enclave and
native tracts differ by 28.1 percentage points, and outside their core activity spaces by 9.1 points (95\% confidence
interval 8.1 to 10.2). For the devices whose night-time tract is their estimated home tract, the difference outside the core is 11.8 points (10.8 to 12.8), and with the night-time tract as home, 10.2 points (9.3 to 11.2). The difference is smaller in the core than at home mostly because of devices whose core lies
away from their estimated home. For the devices whose core reaches their home tract, the core is nearly as segregated
as residence: the difference is 25.8 points (24.2 to 27.3), against 28.0 by home tract.

Residents of enclave tracts have no smaller activity spaces, so these data do not show the limited mobility proposed as a source of segregation in enclaves. They do not rule it out either. Cell counts measure the spread of time, not the distance traveled, and positioning error may add cells to activity spaces in dense central areas. These comparisons hold for the devices whose homes we check against their night-time tracts (Table~\ref{S2:tab:W}). The agreement of these measures with the
measures for tracts is partly built in, because both rest on the same devices.

\begin{table}[htbp]
\centering
\caption{\textbf{Activity spaces and exposure to the foreign-born of individual residents, by type of home tract.}
Devices with at least one hour of assigned time in the cells of populated tracts. Core activity space: the smallest set of 250 m cells that holds half of a device's assigned time. Full activity space: all of its cells. Foreign-born share: time-weighted mean over the tracts where time was spent, $S_i(\gamma)$, or that of the estimated home tract. Differences: means of paired differences, in percentage points, with 95\% confidence intervals clustered by home tract. Devices more exposed in the core than overall: share of devices whose core activity space is more foreign-born than their full activity space. Rows for the area outside the core activity space use only the devices with time there (18,943, 35,532, 13,624, and 68,099, by column).}\label{S2:tab:V}
\small
\begin{tabular}{lrrrr}
\toprule
 & \textbf{Enclave} & \textbf{Mixed} & \textbf{Native} & \textbf{All} \\ \midrule
Devices & 20,362 & 38,156 & 14,627 & 73,145 \\
Hours of assigned time in these cells, median & 9.0 & 8.5 & 8.7 & 8.7 \\
Cells in the full activity space, median & 10 & 9 & 9 & 10 \\
Core activity space of one cell (\%) & 76 & 76 & 77 & 76 \\
Core activity space reaches the home tract (\%) & 46 & 49 & 55 & 49 \\ \midrule
\multicolumn{5}{l}{\textit{Foreign-born share (\%)}} \\
Home tract & 37.9 & 21.6 & 9.7 & 23.8 \\
Core activity space & 31.0 & 22.7 & 15.2 & 23.6 \\
Full activity space & 30.7 & 23.0 & 16.1 & 23.8 \\
Outside the core activity space & 28.9 & 24.1 & 19.8 & 24.6 \\ \midrule
\multicolumn{5}{l}{\textit{Core activity space minus}} \\
\quad full activity space & $0.34$ & $-0.27$ & $-0.86$ & $-0.22$ \\
 & {\scriptsize ($0.21$, $0.46$)} & {\scriptsize ($-0.33$, $-0.21$)} & {\scriptsize ($-0.93$, $-0.78$)} & {\scriptsize ($-0.27$, $-0.16$)} \\
\quad outside the core activity space & $1.94$ & $-1.38$ & $-4.49$ & $-1.08$ \\
 & {\scriptsize ($1.33$, $2.56$)} & {\scriptsize ($-1.64$, $-1.13$)} & {\scriptsize ($-4.88$, $-4.09$)} & {\scriptsize ($-1.36$, $-0.79$)} \\
Devices more exposed in the core than overall (\%) & 53 & 39 & 25 & 40 \\
\bottomrule
\end{tabular}
\end{table}

We repeat the comparison of the sizes of individual activity spaces described above in several sensitivity analyses. Table~\ref{S2:tab:W} gives
rate ratios at levels 50, 75, and 95. A rate ratio compares
residents of enclave or mixed tracts with residents of native tracts who have the same hours of assigned time and
density at home. A ratio above 1 means larger activity spaces. The rows of Table~\ref{S2:tab:W} are

\begin{itemize}
\item the main model, with standard errors clustered by device or by home tract,
\item the model without the hours of assigned time, or with a separate slope for them at each level, because the hours
may depend on phone use, and so on mobility itself,
\item the model of the number of cells beyond the first, since every activity space has at least one,
\item the main model for the devices whose core activity space reaches their home tract,
\item the main model for the devices whose night-time tract is their estimated home tract (agree), and for the devices observed at night, with their night-time tract as home (see Section~\ref{S2:sec:estimated-homes-and-night-time-tracts}).
\end{itemize}

Except in the first row, we cluster the standard errors by home tract. In no row are the activity spaces of residents
of enclave tracts smaller than those of residents of native tracts. With the night-time tract as home, they are larger at level 95 (rate ratio 1.19, 95\% confidence interval 1.03 to 1.38).

\begin{table}[htbp]
\centering\small
\caption{Rate ratios of the size of individual activity spaces at levels 50, 75, and 95: residents of enclave and of mixed tracts against residents of native tracts, with 95\% confidence intervals in parentheses.}\label{S2:tab:W}
\setlength{\tabcolsep}{4pt}
\begin{tabular}{lcccccc}
\toprule
 & \multicolumn{3}{c}{Enclave against native} & \multicolumn{3}{c}{Mixed against native} \\
Specification & 50 & 75 & 95 & 50 & 75 & 95 \\ \midrule
Main model, clustered by device & 1.01 & 1.04 & 1.09 & 1.02 & 1.03 & 1.02 \\
 & {\scriptsize (0.99, 1.03)} & {\scriptsize (1.00, 1.08)} & {\scriptsize (1.03, 1.15)} & {\scriptsize (1.00, 1.04)} & {\scriptsize (1.00, 1.07)} & {\scriptsize (0.98, 1.08)} \\ \addlinespace
Main model, clustered by home tract & 1.01 & 1.04 & 1.09 & 1.02 & 1.03 & 1.02 \\
 & {\scriptsize (0.98, 1.05)} & {\scriptsize (0.99, 1.09)} & {\scriptsize (1.01, 1.18)} & {\scriptsize (0.98, 1.06)} & {\scriptsize (0.98, 1.09)} & {\scriptsize (0.96, 1.10)} \\ \addlinespace
Without hours of assigned time & 1.03 & 1.06 & 1.11 & 1.03 & 1.04 & 1.03 \\
 & {\scriptsize (1.00, 1.06)} & {\scriptsize (1.01, 1.11)} & {\scriptsize (1.02, 1.20)} & {\scriptsize (1.00, 1.06)} & {\scriptsize (1.00, 1.09)} & {\scriptsize (0.96, 1.11)} \\ \addlinespace
Separate hours slope at each level & 1.02 & 1.04 & 1.08 & 1.02 & 1.03 & 1.03 \\
 & {\scriptsize (0.99, 1.04)} & {\scriptsize (1.00, 1.09)} & {\scriptsize (1.01, 1.17)} & {\scriptsize (0.99, 1.04)} & {\scriptsize (0.99, 1.08)} & {\scriptsize (0.97, 1.10)} \\ \addlinespace
Cells beyond the first & 1.07 & 1.07 & 1.10 & 1.08 & 1.06 & 1.03 \\
 & {\scriptsize (0.97, 1.17)} & {\scriptsize (0.99, 1.16)} & {\scriptsize (1.01, 1.20)} & {\scriptsize (0.97, 1.21)} & {\scriptsize (0.98, 1.15)} & {\scriptsize (0.95, 1.11)} \\ \addlinespace
Core reaches the home tract & 1.06 & 1.11 & 1.18 & 1.05 & 1.08 & 1.07 \\
 & {\scriptsize (1.01, 1.12)} & {\scriptsize (1.03, 1.20)} & {\scriptsize (1.06, 1.30)} & {\scriptsize (0.99, 1.11)} & {\scriptsize (1.00, 1.16)} & {\scriptsize (0.99, 1.16)} \\ \addlinespace
Agree devices (23,829) & 1.01 & 1.03 & 1.11 & 1.02 & 1.02 & 1.03 \\
 & {\scriptsize (0.97, 1.06)} & {\scriptsize (0.94, 1.12)} & {\scriptsize (0.98, 1.24)} & {\scriptsize (0.97, 1.06)} & {\scriptsize (0.94, 1.11)} & {\scriptsize (0.94, 1.13)} \\ \addlinespace
Night-time home (51,653) & 1.07 & 1.11 & 1.19 & 1.03 & 1.05 & 1.12 \\
 & {\scriptsize (0.98, 1.17)} & {\scriptsize (0.98, 1.27)} & {\scriptsize (1.03, 1.38)} & {\scriptsize (0.98, 1.08)} & {\scriptsize (0.98, 1.13)} & {\scriptsize (1.03, 1.22)} \\ \addlinespace
\bottomrule
\end{tabular}
\end{table}

\FloatBarrier
\subsubsection{List of sensitivity analyses}\label{S2:sec:list-of-sensitivity-analyses}

{\footnotesize
\setlength{\tabcolsep}{3.5pt}
\begin{longtable}{|>{\raggedright\arraybackslash}p{0.95in}|>{\raggedright\arraybackslash}p{1.05in}|>{\raggedright\arraybackslash}p{1.8in}|>{\raggedright\arraybackslash}p{1.35in}|>{\raggedright\arraybackslash}p{0.95in}|}
\caption{Sensitivity analyses. Main setting: the choice behind the estimates of the main text. Each analysis repeats an analysis of the main text after replacing one choice with an alternative.}\label{S2:tab:X}\\
\hline
\textbf{Choice} & \textbf{Main setting} & \textbf{Alternatives} & \textbf{Reason} & \textbf{Reported in} \\ \hline
\endfirsthead
\hline
\textbf{Choice} & \textbf{Main setting} & \textbf{Alternatives} & \textbf{Reason} & \textbf{Reported in} \\ \hline
\endhead
\multicolumn{5}{|l|}{\textbf{Time spent in places and relational strengths}} \\ \hline
Gap threshold & 60 minutes & 20, 30, and 120 minutes, and no threshold & Wu et al.~\cite{wu_estimation_2025} use 30 minutes, and the threshold may discard time at home at night, when fewer pings are recorded & Appendix~\ref{app:S1}, Table~\ref{S1:tab:F}, and Appendix~\ref{app:S2}, Table~\ref{S2:tab:C} \\ \hline
Time between pings in different tracts & Discarded & Split at the midpoint, given to the first or to the second tract, and a ping moved to the tract of its two neighbors & These transitions hold 15.7\% of the time & Appendix~\ref{app:S2}, Table~\ref{S2:tab:B} \\ \hline
Minimum assigned time & 1 hour & 5, 10, and 25 hours & Devices observed briefly have noisy shares of time & Appendix~\ref{app:S2}, Table~\ref{S2:tab:C} \\ \hline
Weight of residents & Average of residents' shares & Time pooled over the residents of a tract, the group estimator of Wu et al., which keeps all 130,352 devices with any assigned time & More weight for the residents observed longest & Appendix~\ref{app:S2}, Table~\ref{S2:tab:C} \\ \hline
Time in the home tract & Included in the relational strengths & The same share at home in every tract, for the measure over all time & Pings record time at home poorly & Appendix~\ref{app:S2}, Table~\ref{S2:tab:D} \\ \hline
Home & SafeGraph's estimated home & Devices whose night-time tract is their estimated home tract, and night-time tracts as homes & Some estimated homes may be wrong & Appendix~\ref{app:S2}, Table~\ref{S2:tab:A} \\ \hline
Mobility data & SafeGraph pings, November 2018 to January 2019 & Advan visits, all of 2019 and January 2019 & Tests our processing of the pings and the season of our study period & Appendix~\ref{app:S2}, Tables~\ref{S2:tab:G} and \ref{S2:tab:Q} \\ \hline
\multicolumn{5}{|l|}{\textbf{Tracts}} \\ \hline
Tract types & Quartiles of the foreign-born share & Deciles, and the difference between foreign-born shares in place of types & The cut-offs are a choice & Appendix~\ref{app:S2}, Tables~\ref{S2:tab:G}, \ref{S2:tab:H}, and \ref{S2:tab:P} \\ \hline
Spatial units & 397 tracts & 200 to 20 units of merged neighboring tracts & Measures depend on the size of the units & Appendix~\ref{app:S2}, Table~\ref{S2:tab:R} \\ \hline
\multicolumn{5}{|l|}{\textbf{Network regression}} \\ \hline
Censoring floor & $10^{-6}$, 29\% of pairs censored & $10^{-7}$, $10^{-5}$, and $10^{-4}$ (22\% to 60\% censored), a floor for each origin, a row-rank likelihood, which uses only the order of the relational strengths within each origin, and a Tweedie mixed model on the original scale & The value of the floor is a choice & Appendix~\ref{app:S1}, Tables~\ref{S1:tab:E}, \ref{S1:tab:F}, and \ref{S1:tab:K} \\ \hline
Dependence among tracts & Sender and receiver effects & Multiplicative effects of rank 1 and 2, fixed effects for origin and destination tracts, and a conditional autoregressive prior & Dependence among three or more tracts and among neighboring tracts & Appendix~\ref{app:S1}, Tables~\ref{S1:tab:F}, \ref{S1:tab:H}, \ref{S1:tab:I}, and \ref{S1:tab:J} \\ \hline
Priors & Prior of $\boldsymbol{\beta}$ with less information than one pair & Stronger and weaker priors of $\boldsymbol{\beta}$ and $\Sigma$ & Estimates may depend on the priors & Appendix~\ref{app:S1}, Table~\ref{S1:tab:F} \\ \hline
Distance & Log of the straight-line distance between tract centers & Spline in log distance, and centers of population with lake and ferry crossings & Barriers such as Lake Washington & Appendix~\ref{app:S1}, Table~\ref{S1:tab:F} \\ \hline
Differences between tracts & Characteristics of the destination & Absolute differences in log income and log density added & Differences between the two tracts may matter & Appendix~\ref{app:S1}, Table~\ref{S1:tab:F} \\ \hline
\multicolumn{5}{|l|}{\textbf{Gravity models and benchmarks}} \\ \hline
Pairs & All ordered pairs & Pairs within 15 km, and enclave tracts east of Lake Washington (the Eastside) apart & Whether the association holds among nearby tracts and for higher-income enclave tracts & Appendix~\ref{app:S2}, Tables~\ref{S2:tab:H} and \ref{S2:tab:I} \\ \hline
Distance & Spline in the log of the straight-line distance & Centers of population with lake and ferry crossings, and distances along roads & Barriers such as Lake Washington & Appendix~\ref{app:S2}, Tables~\ref{S2:tab:H} and \ref{S2:tab:J} \\ \hline
Benchmark & Gravity benchmark & Without jobs, distance alone, decline with distance by density of the origin, distance-based with exponents 0.5 to 3, margin-preserving, augmented & The right benchmark is not known & Appendix~\ref{app:S2}, Tables~\ref{S2:tab:H}, \ref{S2:tab:K}, \ref{S2:tab:L}, and \ref{S2:tab:N} \\ \hline
Spatial clusters & 40 clusters, 1,000 replicates & 20 and 80 clusters, 500 replicates each & Intervals may depend on the size of the clusters & Appendix~\ref{app:S2}, Table~\ref{S2:tab:H} \\ \hline
\multicolumn{5}{|l|}{\textbf{Other analyses}} \\ \hline
Periods of the day & Devices with an hour of assigned time in the period & Devices with an hour in every period, and without the weeks of Thanksgiving and from Christmas to New Year & Different devices in each period, and holidays & Appendix~\ref{app:S2}, Table~\ref{S2:tab:T} \\ \hline
Individual activity spaces & Log-linear model over levels 50 to 95, estimated homes & Without the hours of assigned time or with a slope for them at each level, cells beyond the first, devices whose core activity space reaches the home tract, and homes checked against night-time tracts & Hours may reflect phone use, and homes may be wrong & Appendix~\ref{app:S2}, Table~\ref{S2:tab:W} \\ \hline
Census estimates & Published estimates of the ACS & Foreign-born and total populations redrawn from their margins of error, with the types of tracts held fixed or reassigned, and the residential gap corrected for sampling error & Sampling error of the estimates inflates measures of segregation & Appendix~\ref{app:S2}, Table~\ref{S2:tab:F} \\ \hline
Origins & All populated tracts & Without the tracts near the county line as origins, and without the downtown tract with the highest coverage & Time outside the county is not counted & Appendix~\ref{app:S2}, Tables~\ref{S2:tab:A} and \ref{S2:tab:J} \\ \hline
Residents of a tract & The same destinations for all residents of a tract & Foreign-born residents visiting places more or less foreign-born than their native-born neighbors & Nativity of device owners is not observed & Appendix~\ref{app:S2}, Section~\ref{S2:sec:different-destinations-within-a-tract} \\ \hline
\end{longtable}}

\end{document}